\newif\ifabstract
\abstracttrue
\newif\iffull
\ifabstract \fullfalse \else \fulltrue \fi

\documentclass[11pt]{article}
\usepackage{amsfonts}
\usepackage{amssymb}
\usepackage{amstext}
\usepackage{amsmath}
\usepackage{xspace}
\usepackage{ntheorem}
\usepackage{graphicx}
\usepackage{url}
\usepackage{graphics}
\usepackage{colordvi}
\usepackage{hyperref}
\usepackage{subfigure}
\usepackage{xcolor}
\usepackage{soul}
\definecolor{hlpink}{rgb}{1.0,0.70,0.70}
\definecolor{hlyellow}{rgb}{1.0,0.95,0.55}
\definecolor{hlorange}{rgb}{1.0,0.82,0.55}

\definecolor{hlmagenta}{rgb}{1.0,0.75,0.95}
\definecolor{hlcyan}{rgb}{0.70,0.95,1.0}

\usepackage{tikz}
\usepackage{cleveref}
\usepackage{textalpha}
\usepackage{aliascnt}
\usepackage{enumitem}

\advance \oddsidemargin by -0.8in
\newcommand{\myparskip}{3pt}
\parskip \myparskip

\newcommand{\DS}{\mathsf{DS}}

\renewcommand{\H}{{\mathbf{H}}}

\newcommand{\ceil}[1]{\ensuremath{\left\lceil#1\right\rceil}}
\newcommand{\floor}[1]{\ensuremath{\left\lfloor#1\right\rfloor}}

\newcommand{\set}[1]{\left\{ #1 \right\}}

\newcommand{\iset}{{\mathcal{I}}}
\newcommand{\pset}{{\mathcal{P}}}

\newcommand{\bset}{{\mathcal{B}}}
\newcommand{\aset}{{\mathcal{A}}}
\newcommand{\cset}{{\mathcal{C}}}
\newcommand{\fset}{{\mathcal{F}}}

\newcommand{\be}{\begin{enumerate}}
\newcommand{\ee}{\end{enumerate}}
\newcommand{\bd}{\begin{description}}
\newcommand{\ed}{\end{description}}
\newcommand{\bi}{\begin{itemize}}
\newcommand{\ei}{\end{itemize}}

\newtheorem{theorem}{Theorem}[section]

\newaliascnt{assumption}{theorem}

\aliascntresetthe{assumption}

\newaliascnt{lemma}{theorem}
\newtheorem{lemma}[lemma]{Lemma}
\aliascntresetthe{lemma}

\newaliascnt{observation}{theorem}
\newtheorem{observation}[observation]{Observation}
\aliascntresetthe{observation}

\newaliascnt{corollary}{theorem}
\newtheorem{corollary}[corollary]{Corollary}
\aliascntresetthe{corollary}

\newaliascnt{claim}{theorem}
\newtheorem{claim}[claim]{Claim}
\aliascntresetthe{claim}

\newaliascnt{definition}{theorem}
\newtheorem{definition}[definition]{Definition}
\aliascntresetthe{definition}

\crefname{theorem}{theorem}{theorems}
\Crefname{theorem}{Theorem}{Theorems}

\crefname{assumption}{assumption}{assumptions}
\Crefname{assumption}{Assumption}{Assumptions}

\crefname{lemma}{lemma}{lemmas}
\Crefname{lemma}{Lemma}{Lemmas}

\crefname{observation}{observation}{observations}
\Crefname{observation}{Observation}{Observations}

\crefname{corollary}{corollary}{corollaries}
\Crefname{corollary}{Corollary}{Corollaries}

\crefname{claim}{claim}{claims}
\Crefname{claim}{Claim}{Claims}

\newenvironment{proof}{\par \smallskip{\bf Proof:}}{\hfill\stopproof}
\def\stopproof{\square}
\def\square{\vbox{\hrule height.2pt\hbox{\vrule width.2pt height5pt \kern5pt
\vrule width.2pt} \hrule height.2pt}}

\newenvironment{proofof}[1]{\noindent{\bf Proof of #1.}}%
        {\hfill\stopproof}

\newenvironment{prog}[1]{
\begin{minipage}{5.8 in}
\begin{center}
{\sc #1}
\end{center}
}
{
\end{minipage}
}
\usepackage{framed}
\usepackage[framemethod=tikz]{mdframed}

\renewcommand{\phi}{\varphi}

\newcommand{\poly}{\operatorname{poly}}

\newenvironment{properties}[2][0]
{
\begin{enumerate} \setcounter{enumi}{#1}}{\end{enumerate}}

\usepackage[T1]{fontenc}
\usepackage{lmodern,microtype}

\hypersetup{hidelinks,
  pdftitle={Maximum Matching in General Graphs in Almost-Linear Time: An Exposition of an OpenAI Result},
  pdfauthor={Julia Chuzhoy, Sanjeev Khanna, Junkai Song}}
  
\usetikzlibrary{arrows.meta,positioning}
\newcommand{\items}{\mathcal A}

\newcommand{\deficit}{\operatorname{def}}

\definecolor{proposedcolor}{rgb}{0.04,0.20,0.62}
\definecolor{originalcolor}{rgb}{0.62,0.22,0.08}

\newtheorem*{unnumbereddefinition}{Definition}
\newcommand{\procpc}{\ensuremath{\mathsf{ProcFreeOrCut}}\xspace}
\newcommand{\proccleanup}{\ensuremath{\mathsf{ProcCleanup}}\xspace}
\newcommand{\load}{\operatorname{load}}
\newcommand{\gap}{\operatorname{gap}}
\newcommand{\debt}{\operatorname{debt}}
\newcommand{\slack}{\operatorname{slack}}
\newcommand{\npeel}{N_{\mathrm{peel}}}
\newcommand{\npurge}{N_{\mathrm{purge}}}
\newcommand{\ngain}{N_{\mathrm{gain}}}

\title{Maximum Matching in General Graphs in Almost-Linear Time: An Exposition of an OpenAI Result}
\author{Julia Chuzhoy\thanks{Toyota Technological Institute at Chicago, IL, USA. Email: {\tt cjulia@ttic.edu}. Supported in part by NSF award CCF-2402283 and NSF HDR TRIPODS award 2216899.}  \and Sanjeev Khanna\thanks{Courant Institute, New York University, New York, NY, USA. Email: {\tt sanjeev.khanna@nyu.edu}. Supported in part by NSF award CCF-2625203 and AFOSR award FA9550-25-1-0107. } \and Junkai Song\thanks{Courant Institute, New York University, New York, NY, USA. Email: \texttt{junkaisong@nyu.edu}. Supported in part by NSF award CCF-2625203.}}

\begin{document}
\hypersetup{pageanchor=false}
\pagenumbering{gobble}
\maketitle
\begin{abstract}
The maximum matching problem in general graphs has long resisted the flow-based methods that brought bipartite
matching to almost-linear time. In October 2026, OpenAI released a manuscript, produced by an internal model, that describes a
randomized algorithm for the problem with running time $(n+m)^{1+o(1)}$, where $n$ and $m$ are the numbers of vertices
and edges. We give a self-contained exposition of this algorithm, with complete proofs of its correctness and running
time, all rewritten and checked by the authors. Along the way, we simplify several components of the algorithm and of
its analysis, and we obtain a deterministic algorithm with the same running time.

The algorithm brings flow methods to matching in general graphs through a bipartite graph that it builds as it runs.
One side consists of \emph{bins}: odd vertex sets that induce factor-critical subgraphs and therefore, like
contracted blossoms, behave as single vertices. The other side consists of \emph{items}: vertices matched to
distinct bins. The algorithm's invariant is a strict form of Hall's condition in this graph, and under it every edge of the input graph
that joins two bins poses a maximum-flow question with two possible answers: a flow, with which the edge augments the matching,
or a minimum cut that identifies bins and items to be merged into one larger bin. The odd sets that keep flow
methods from applying to general graphs directly are thus themselves found as minimum cuts. For efficiency, a
quantitative strengthening of the condition, restored after every step, keeps the merged sets small and the flow
paths short. It is certified by a fractional matching of items to bins, which is itself a flow, and maintaining this
certificate as the graph changes is where the tools of almost-linear time flow algorithms are used.

\end{abstract}
\newpage
\tableofcontents
\clearpage
\pagenumbering{arabic}
\hypersetup{pageanchor=true}

\makeatletter
\DeclareRobustCommand{\Hacc}[1]{{\csname\cf@encoding\string\H\endcsname{#1}}}
\makeatother

\section{Introduction}

Given an undirected graph $G=(V,E)$ with $n$ vertices and $m$ edges, a \emph{matching} is a set of edges, no two of
which share an endpoint, and the \emph{maximum matching problem} asks for a matching of maximum cardinality.
It is one of the most fundamental problems in combinatorial optimization, and it has been a central problem in nearly every new model of computation, including the parallel, distributed, online, streaming, dynamic, query, and massively parallel models, where its complexity is often among the first tests of a model's power. In the classical sequential setting, its algorithmic study has followed two quite different routes, depending on whether the graph is bipartite.

In bipartite graphs, maximum matching is a special case of maximum flow; in polyhedral terms, its linear-programming
relaxation, given by the degree constraints alone, already has integral vertices. Bipartite matching has therefore
benefited from each advance in flow algorithms, most recently from algorithms that combine continuous optimization with
dynamic graph data structures and run in almost-linear time~\cite{CKL+22,vdBCK+23}.

In general graphs, this structure is lost. Because of odd cycles, Edmonds' description of the matching
polytope~\cite{Edm65a} also requires exponentially many odd-set constraints, which, by a theorem of
Rothvo\ss~\cite{Rot17}, cannot be replaced by a compact extended formulation, and it is not clear how to apply
flow-based methods directly. The fastest algorithms for sparse general graphs have instead been combinatorial.
Edmonds' blossom algorithm~\cite{Edm65b} searches for augmenting paths, whose absence certifies, by a theorem of
Berge~\cite{Ber57}, that a matching is maximum, and, whenever an edge closes an odd cycle with its search tree,
contracts this cycle, called a blossom, into a single vertex; subsequent work culminated in the $O(m\sqrt n)$-time
algorithm of Micali and Vazirani~\cite{MV80}. For sparse graphs, this bound then stood for more than four decades. It
was matched by other routes, notably through weighted matching~\cite{GT91,Gab17} and through the skew-symmetric flows
of Goldberg and Karzanov~\cite{GK04}, and a complete proof that the Micali--Vazirani algorithm is correct took decades
to develop~\cite{Vaz94,Vaz24}; yet no polynomial improvement was found, even as bipartite matching advanced to
almost-linear time.

Algebraic methods offer a complementary approach, connecting exact maximum matching to fast matrix multiplication. The
randomized algorithms of Mucha and Sankowski~\cite{MS04} and Harvey~\cite{Har09} run in $O_\delta(n^{\omega+\delta})$
time for every fixed $\delta>0$, where $\omega$ is the exponent of matrix multiplication. Since
$\omega\le 9/4$ over every field (\cite{OpeMMUpper26} over the complex numbers;~\cite{ABZ26} in general), these algorithms run in $O_\delta(n^{9/4+\delta})$ time.\footnote{A matching lower bound, which would give $\omega=9/4$, has recently been claimed~\cite{OpeMMExact26}.}
This improves on the combinatorial bound $O(m\sqrt n)$ only when $m>n^{7/4+\delta}$; on sparser graphs the
combinatorial bound remains better, and neither approach gives almost-linear time across all graph densities.

In October 2026, OpenAI released a manuscript on maximum matching~\cite{Ope26} whose algorithm runs in time almost linear
in the input size for every graph density. Given a simple undirected graph by adjacency lists, its randomized algorithm
computes a maximum matching in $(n+m)^{1+o(1)}$ time with success probability at least $2/3$, and this running-time bound
holds on every computation path in the word-RAM model.\footnote{The manuscript gives the same guarantees for finding an
$f$-factor, a spanning subgraph with prescribed vertex degrees, or deciding that none exists. For classical factor
theorems and reductions to matching, see~\cite{Tut52,Tut54,Gab83}.} 
The manuscript is one of a collection produced by an internal OpenAI model.
The release described these manuscripts as research outputs at varying stages of verification.

We give a self-contained exposition of this algorithm, with complete proofs of its correctness and running time, all
rewritten and checked by the authors. The only results that it uses as black boxes, apart from standard algorithms and data structures, are the deterministic maximum-flow algorithm of van den Brand, Chen, Kyng, Liu, Peng, Probst Gutenberg, Sachdeva, and Sidford~\cite{vdBCK+23} and the deterministic data structure of Kyng, Meierhans, Probst Gutenberg, and Sulser~\cite{KMPS26} for maintaining approximate min-ratio cycles. Along the way, we simplify several components of the algorithm and its analysis,
organize the presentation so that its main ideas are accessible to a broad audience, and obtain a deterministic
algorithm with the same running-time bound.

\begin{theorem}\label{thm:main}
There is a deterministic algorithm that, given an undirected graph $G$ with $n$ vertices and $m$ edges, computes a
maximum matching in $G$ in $(n+m)^{1+o(1)}$ time.
\end{theorem}

After the OpenAI release, a manuscript by Liu~\cite{Liu26}, posted on November 19, 2026, also states a deterministic
almost-linear-time bound for maximum matching in general graphs.\footnote{The Hexagon record for version~1 labels the
manuscript as primarily AI-generated.}

The rest of this introduction has three parts: \Cref{subsec:overview} gives an informal overview of the algorithm
and of the main ideas behind its correctness and efficiency, \Cref{subsec:prior-work} places the result in the
context of prior work, and \Cref{subsec:weighted-note} is a brief note on weighted matching.

\subsection{Overview of the algorithm}
\label{subsec:overview}

\paragraph{Bins, items, and Hall's condition.}
Perhaps the most striking feature of the algorithm is that it bridges the two routes described at the beginning of
this section. Flow methods do not apply to general graphs directly, but the algorithm applies them to a bipartite
graph built around \emph{bins}, odd sets of vertices that take the place of the contracted blossoms of Edmonds'
algorithm. A bin is a vertex set inducing a factor-critical subgraph: removing any one of its vertices leaves a
subgraph with a perfect matching. A single vertex forms a bin, and so does the vertex set of every blossom; like a
contracted blossom, a bin behaves as a single vertex: the matching either enters it once from outside, or leaves
exactly one of its vertices exposed (any one we choose). The algorithm maintains a structure consisting of disjoint
bins and \emph{items}, vertices outside the bins that are always matched, each to a different bin; a bin to which no
item is matched is \emph{free}. Initially, every exposed vertex forms a bin by itself, and there are no items. Items
appear as the structure grows: when an edge joins a bin to a matched vertex outside the structure, we may add that
vertex as an item and its partner in the matching as a new single-vertex bin. Bins and items play the roles of the
outer and inner vertices of Edmonds' search forest.\footnote{In a standard variant of Edmonds' algorithm, alternating
trees are grown from all exposed vertices simultaneously. A vertex of this forest is \emph{outer} if its path to the
root has even length and \emph{inner} otherwise; contracted blossoms are outer. Each inner vertex is matched to its
unique child, which is outer, and switching the matching along the tree path from the root exposes any outer vertex.
In the correspondence, bins with no matched item play the role of the roots, and matched vertices outside the
structure play the role of vertices outside the forest.} Unlike the forest, however, the structure retains every edge
between items and bins, so items and bins form a bipartite graph, and the edges matching items to bins form a matching
of this graph that covers every item.

This is where Hall's theorem enters. Let us say that a set of bins \emph{captures} an
item if all bins adjacent to the item lie in the set. By Hall's theorem, a matching covering all items exists exactly
when no set of bins captures more items than it has bins, so this condition holds throughout. The invariant maintained by the algorithm is
its strict form: every non-empty set of bins outnumbers the items it captures. By max-flow min-cut duality, this
invariant says precisely that any single bin can be freed by reassigning items along an alternating path,
with all items remaining matched, and hence that every vertex of every bin can be exposed without shrinking the
matching.

\paragraph{A simple algorithm.}
This sets up the main step. When an edge of $G$ joins two bins, each of the two bins can be freed on its own, and the
question is whether both can be freed at once: this is precisely a \emph{maximum-flow} question in a network derived
from the bipartite graph and its matching. If they can, both endpoints of the edge can be exposed simultaneously, and
adding the edge augments the matching. If they cannot, the \emph{minimum cut} with the smallest source side exhibits a set of bins, containing both,
on which the invariant is tight, and these bins, together with the items they capture, induce a factor-critical
subgraph: a new, \emph{larger bin}. For such an edge, a maximum flow thus yields an augmentation, and otherwise a
minimum cut yields an odd set: the very structures that keep flow methods from applying to general graphs are found by
a flow computation. The new bins generalize blossoms, since a single merge may absorb many bins and need not come from
any one odd cycle.

The invariant holds again after each step, in its equivalent form that every bin can be freed. Growth adds a bin that
can be freed through the bin from which it was reached. The invariant is tight on a merged set, so the set has a
single exit, namely its one bin that is free or matched to an item that the set does not capture. The new bin inherits
this exit, so it can be freed, and every path to a free bin that ran through the merged set now runs through the new
bin. An augmentation uses up two free bins and may leave other bins unable to be freed. The bins that can no longer be
freed capture exactly their own items, and they leave the structure together with these items, as do the two bins
joined by the new matching edge. The departing vertices are perfectly matched among themselves, since each departing
bin is matched internally except at one vertex, which is matched to the bin's item or along the new edge; so every
vertex outside the structure is still matched. The bins that remain can all be freed, and the invariant is restored.

When the structure can no longer augment, merge, or grow, it certifies its own
optimality. At that point, every edge leaving a bin ends at an item. In any matching, each item can be matched into at
most one bin, and every other bin, being odd with all its outside edges ending at items, contains an exposed vertex. The
current matching leaves exactly one vertex exposed in each bin without an item, and none elsewhere, so no matching
leaves fewer vertices exposed: the items form a Tutte--Berge barrier certifying that the matching is maximum. This
already yields a surprisingly simple polynomial-time algorithm for maximum matching in general graphs that proceeds by
augmentations; we analyze it first, in Sections~\ref{sec: combinatorial DS}--\ref{sec: inefficient}. It keeps no search forest, and its correctness proof uses each bin only
through its factor-criticality, so the nested structure of blossoms never enters the analysis: what remains is Hall's
theorem, the max-flow min-cut theorem, and the barrier at termination.

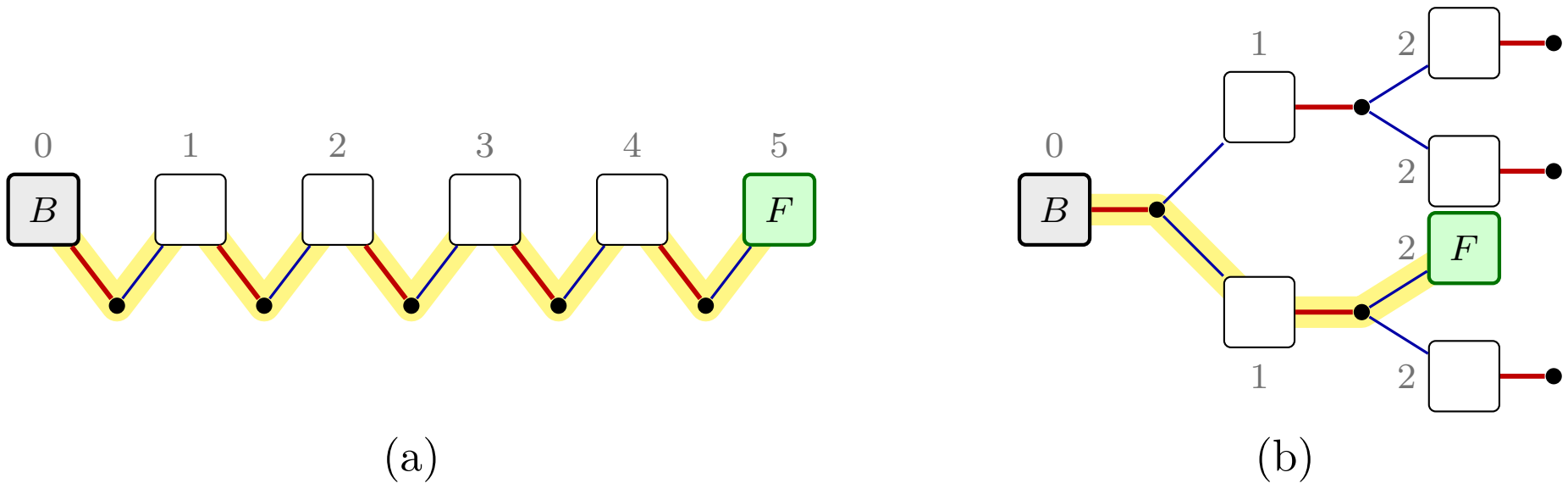
\begin{figure}[t]
\centering
\begin{tikzpicture}[
  bin/.style={draw, fill=white, rounded corners=1.5pt, minimum size=5.5mm, inner sep=0pt, font=\scriptsize},
  freebin/.style={bin, fill=green!18, draw=green!45!black, thick},
  startbin/.style={bin, fill=black!8, thick},
  item/.style={circle, fill=black, inner sep=0pt, minimum size=3.6pt},
  m/.style={red!75!black, line width=1.1pt},
  o/.style={blue!65!black, line width=0.6pt},
  lab/.style={font=\scriptsize, text=black!55},
  hl/.style={line width=7pt, yellow!60, line cap=round, line join=round}
]
\draw[hl] (0,0) -- (0.575,-0.75) -- (1.15,0) -- (1.725,-0.75) -- (2.3,0) -- (2.875,-0.75) -- (3.45,0)
  -- (4.025,-0.75) -- (4.6,0) -- (5.175,-0.75) -- (5.75,0);
\node[startbin] (a0) at (0,0) {$B$};
\foreach \i in {1,...,4} { \node[bin] (a\i) at (1.15*\i,0) {}; }
\node[freebin] (a5) at (5.75,0) {$F$};
\foreach \i in {0,...,4} {
  \pgfmathtruncatemacro{\j}{\i+1}
  \node[item] (u\i) at ({1.15*\i+0.575},-0.75) {};
  \draw[m] (u\i) -- (a\i);
  \draw[o] (u\i) -- (a\j);
}
\foreach \i in {0,...,5} { \node[lab] at (1.15*\i,0.5) {\i}; }
\node at (2.875,-1.95) {\small (a)};
\begin{scope}[xshift=7.9cm]
\draw[hl] (0,0) -- (0.8,0) -- (1.6,-0.8) -- (2.4,-0.8) -- (3.2,-0.3);
\node[startbin] (b) at (0,0) {$B$};
\node[item] (v0) at (0.8,0) {};
\node[bin] (c1) at (1.6,0.8) {};
\node[bin] (c2) at (1.6,-0.8) {};
\node[item] (v1) at (2.4,0.8) {};
\node[item] (v2) at (2.4,-0.8) {};
\node[bin] (d1) at (3.2,1.3) {};
\node[bin] (d2) at (3.2,0.3) {};
\node[freebin] (f) at (3.2,-0.3) {$F$};
\node[bin] (d4) at (3.2,-1.3) {};
\foreach \d/\y in {d1/1.3,d2/0.3,d4/-1.3} { \node[item] (w\d) at (3.9,\y) {}; \draw[m] (\d) -- (w\d); }
\draw[m] (b) -- (v0);
\draw[o] (v0) -- (c1); \draw[o] (v0) -- (c2);
\draw[m] (c1) -- (v1); \draw[m] (c2) -- (v2);
\draw[o] (v1) -- (d1); \draw[o] (v1) -- (d2);
\draw[o] (v2) -- (f);  \draw[o] (v2) -- (d4);
\node[lab] at (0,0.5) {0};
\node[lab] at (1.6,1.3) {1}; \node[lab] at (1.6,-1.3) {1};
\foreach \y in {1.3,0.3,-0.3,-1.3} { \node[lab] at (2.75,\y) {2}; }
\node at (1.8,-1.95) {\small (b)};
\end{scope}
\end{tikzpicture}
\caption{Alternating search from a bin $B$. Boxes are bins and dots are items; red edges join items to the bins they
are matched to, and blue edges are the other edges between items and bins. The number next to each bin is the step at
which the search reaches it. (a)~A chain of bins meets the invariant with nothing to spare: every set of bins reached by
the search has surplus one, so each step reaches only one new bin, and freeing $B$ requires shifting every item toward
the free bin $F$. (b)~Under the quantitative condition, the number of bins reached grows by a factor of at least
$1+1/\beta$ per step (drawn schematically). Shifting the items on the highlighted path, each to the next bin, frees
$B$.}
\label{fig:expansion}
\end{figure}

\paragraph{A quantitative Hall condition.}
A direct implementation of this algorithm, however, is not efficient. The invariant guarantees that every bin can be
freed, but not that it can be freed cheaply. A long chain of bins, each sharing an item with the next, meets the invariant with nothing to spare (Figure~\ref{fig:expansion}(a)); freeing the bin at one end then requires reassigning every item along the chain,
and a merge may absorb the entire chain. The remedy is to make Hall's condition quantitative. The
\emph{surplus} of a set of bins is the number of its bins left unused when each item it captures is matched to one of
them, that is, the number of its bins minus the number of items it captures; each bin counts once, regardless of how many vertices
it contains. The invariant only requires every surplus to be at least one. The quantitative condition requires the
surplus to grow with the size of the set: giving each bin $B$ the weight $w_B=(|B|+1)/2$, roughly half its number of
vertices, every set $X$ of bins must have surplus at least $w(X)/\beta$, where $w(X)$ is the total weight of $X$ and
$\beta$ is a parameter that plays the role of the work budget per augmentation. In particular, a set of bins with
surplus one, which is what a merge combines, has total weight at most $\beta$.

Beyond keeping merges small, the quantitative condition ensures that every bin can be freed along a short alternating path. Consider an alternating search from a bin $B$: let $X_k$ be the set
of bins reachable from $B$ through at most $k$ items, where each step moves from a bin to its item and then to every bin
adjacent to that item. If no bin of $X_k$ is free, the $|X_k|$ items of these bins are captured by $X_{k+1}$, so the
surplus of $X_{k+1}$ is at most $|X_{k+1}|-|X_k|$, the number of newly reached bins. Under the invariant alone, this
guarantees only one new bin per step, as in a long chain. Under the quantitative condition, the surplus of $X_{k+1}$ is
at least $|X_{k+1}|/\beta$, since every bin has weight at least one, so each step multiplies the number of bins reached
by at least $1+1/\beta$ (Figure~\ref{fig:expansion}(b)). As there are at most $n$ bins, a free bin $F$ is reached within
$O(\beta\log n)$ steps, and moving each item on the path from $B$ to $F$ to the next bin on the path frees $B$. This argument shows only that a short path exists, not how to find one efficiently.

\paragraph{Rounds and the budget.}
The quantitative condition limits how small $\beta$ can be. The set of all bins captures every item, so its surplus is
the number of free bins, and the condition says that $\beta$ is at least the total weight of the bins divided by this
number. The total weight may be linear in $n$, and every augmentation uses up two free bins; so $\beta$ has to grow as
the matching approaches a maximum one, and no fixed $\beta$ works all the way. The algorithm therefore works in
rounds, on graphs of maximum degree~$3$, to which the general case reduces. A round is given a parameter $\Delta$, and
it sets $\beta=\lceil cn\sqrt{\log n}/\Delta\rceil$ for a suitable constant $c$. If the current matching is at least
$\Delta$ edges short of a maximum one, the round performs $\lfloor n/(4\beta)\rfloor=\Theta(\Delta/\sqrt{\log n})$
augmentations and then stops. (When $\Delta=O(\sqrt{\log n})$, it instead searches for $\Delta$ augmenting paths, one
at a time.) A round takes $n^{1+o(1)}$ time (\Cref{thm: main technical}), which amounts to $\beta\cdot n^{o(1)}$ time
for each of these augmentations. Rounds are repeated, and $\Delta$ is halved whenever a round gains too little, which
shows that the matching is less than $\Delta$ edges short; $n^{o(1)}$ rounds yield a maximum matching. The task is
thus to meet this budget, which has to cover the search in the main step and the work of restoring the quantitative
condition after every step.

\paragraph{The ledger.}
The algorithm maintains a \emph{ledger} (\Cref{sec: ledger definition}), which serves two purposes: it certifies the
quantitative condition, and it organizes the search in the main step, which makes this search cheap. A ledger is a
fractional matching in which each item sends one unit, split among its adjacent bins, and each bin $B$ receives at
most $1-w_B/\beta$, rather than the usual capacity of one. Since no bin receives a negative amount, this forces every
bin to have weight at most $\beta$. First, a ledger certifies the condition: the items captured by a set $X$ of bins
send all their units into $X$, which receives at most $|X|-w(X)/\beta$ in total, so $X$ captures at most
$|X|-w(X)/\beta$ items and its surplus is at least $w(X)/\beta$. Conversely, the quantitative condition is exactly
Hall's condition for fractional matching with these reduced capacities, so by the max-flow min-cut theorem a ledger
exists whenever the condition holds; a ledger is thus the flow that certifies the quantitative condition, just as a
matching of the items certifies Hall's condition. Second, a ledger organizes the search. Its positive values can be
kept on the edges of a forest: shifting values around a cycle of such edges, alternately up and down, changes no
item's total and no bin's load, and can be continued until some value drops to zero, eliminating the cycle. The forest
defines a matching of the items in which the root of every tree is a free bin, so a bin is freed by making it the root
of its tree. With this, the search in the main step visits only $O(\beta)$ bins and items, whether it ends in an
augmentation or in a merge.

\paragraph{Maintaining the ledger.}
Keeping a ledger valid as the structure evolves, the subject of
Sections~\ref{sec:ledger-maintenance}--\ref{sec:ipm-implementation}, is where most of the technical work lies, and
where the connection to flows runs deepest. Merges preserve a ledger, but the other steps do not: a new item must send
its unit into bins that may have little spare capacity, and when bins leave the structure after an augmentation, the
items that sent units to them must send those units elsewhere. The algorithm therefore maintains a hierarchy of
ledgers. The ledger that organizes the search is valid whenever a step is taken. Each of the others has smaller
capacities, which it may exceed by amounts that it records as debts, and its total debt is bounded. A ledger that is
allowed more debt is repaired less often, at a higher cost per repair, and the cost of all repairs can be amortized. A
repair may find a set of bins whose surplus is too small for its weight. This set is then removed from the structure,
together with the items matched to its bins, at a cost charged to augmentations; the exposed vertices removed with it,
at most $\Delta/2$ in a round, are given up until the round ends. The structure may grow only at a bin at which the
ledger that is allowed the most debt meets its requirement with room to spare. When no edge joins two bins, a
continuous optimization step rebalances this ledger to make such room at a bin from which the structure can grow; this
can fail only if the matching was less than $\Delta$ edges short of a maximum one when the round began, and the round
then ends. A ledger is itself a flow, and the repairs and the rebalancing are built on the dynamic min-ratio cycle
data structures behind almost-linear time flow algorithms~\cite{CKL+22,BLS23,CKL+24,KMPS26}. The machinery that made bipartite
matching fast thus finds its way, through the bipartite structure of bins and items, into general matching.

\subsection{Prior work}
\label{subsec:prior-work}

We give a brief account of sequential exact algorithms for maximum matching and of the structural ideas behind them.
The monographs of Lov\'asz and Plummer~\cite{LP86} and Schrijver~\cite{Sch03} give comprehensive treatments, and Plummer~\cite{Plu92} and
Schrijver~\cite{Sch05} survey the early history. Running times are stated for simple graphs from which the isolated
vertices have been removed, and $\tilde O$ hides polylogarithmic factors. Table~\ref{tab:general-bounds} lists
selected bounds for general graphs.

\paragraph{Structural foundations.}
Petersen~\cite{Pet91} proved in 1891 that every bridgeless cubic graph has a perfect matching. K\Hacc{o}nig proved
that every regular bipartite graph of positive degree has a perfect matching~\cite{Kon16}, and later that the maximum
matching size in a bipartite graph equals the minimum vertex-cover size~\cite{Kon31}; Egerv\'ary~\cite{Ege31} obtained
a weighted generalization. Hall's theorem~\cite{Hal35} characterizes when one side of a bipartite graph can be matched
completely. For general graphs, Tutte's theorem~\cite{Tut47} gives a criterion for a perfect matching in terms of odd
components, and Berge's extension~\cite{Ber58} gives the maximum matching size as
$\min_{U\subseteq V}\frac12\bigl(n+|U|-\operatorname{odd}(G-U)\bigr)$, where $\operatorname{odd}(H)$ counts the odd
components of $H$; a set $U$ that attains the minimum is called a \emph{barrier}. The Gallai--Edmonds
theorem~\cite{Gal64,Edm65b} further describes the structure shared by all maximum matchings.

\paragraph{From existence to algorithms.}
Berge~\cite{Ber57} supplied the basic optimality criterion for cardinality matching: a matching is maximum if and only
if it has no augmenting path. In bipartite graphs, such a path can be found by an ordinary graph search, equivalently
by the augmenting-path method of Ford and Fulkerson for the associated flow network~\cite{FF57}, which gives $O(nm)$
time. In general graphs, an alternating search can reach a vertex with either parity. Edmonds~\cite{Edm65b} resolved
this difficulty by contracting the blossoms encountered during the search, which preserves the existence of an
augmenting path. His algorithm established polynomial-time solvability and helped articulate polynomial running time
as a criterion for efficiency~\cite{Edm65b,Cob65}. 
The original $O(n^4)$ bound was improved to $O(nm)$ by Kameda and Munro~\cite{KM74}.
Gabow~\cite{Gab76} and Lawler~\cite{Law76} gave $O(n^3)$ implementations of Edmonds' algorithm,
and Gabow's implementation runs in $O(nm)$ time with the specialized disjoint-set union of
Gabow and Tarjan~\cite{GT85}.

\paragraph{The shortest-augmenting-path bound.}
For bipartite matching, Hopcroft and Karp~\cite{HK73} and, independently, Karzanov~\cite{Kar73} obtained $O(m\sqrt n)$
time: each phase augments along a maximal collection of vertex-disjoint shortest augmenting paths in $O(m)$ time, and
$O(\sqrt n)$ phases suffice. This is closely related to Dinic's blocking-flow method~\cite{Din70}, whose $O(m\sqrt n)$
bound applies to the unit networks that arise from bipartite matching~\cite{Kar73,ET75}. Dense-graph improvements
followed from Alt, Blum, Mehlhorn, and Paul~\cite{ABMP91} and Feder and Motwani~\cite{FM95}. For regular bipartite
graphs, Cole, Ost, and Schirra~\cite{COS01} gave an $O(m)$-time perfect-matching algorithm; with random access to
adjacency arrays, Goel, Kapralov, and Khanna~\cite{GKK13} achieved $O(n\log n)$ time in expectation and with high
probability, which can be sublinear in the input size.

Extending the phase method to general graphs requires handling the interaction of shortest alternating paths with
nested blossoms. Even and Kariv~\cite{EK75} obtained $O(n^{5/2})$ time, and Micali and Vazirani~\cite{MV80} achieved
$O(m\sqrt n)$. The proof history illustrates the difficulty: Peterson and Loui~\cite{PL88} gave an exposition,
Vazirani~\cite{Vaz94} developed a structural approach to correctness, and his complete proof appeared in journal form
in 2024~\cite{Vaz24}. Other approaches to the same bound use the weighted scaling of Gabow and Tarjan~\cite{GT91}, the
skew-symmetric flows of Goldberg and Karzanov~\cite{GK04}, or Gabow's dual variables from weighted
matching~\cite{Gab17}; see also Mehlhorn and Nobahari~\cite{MN26}. Blum~\cite{Blu90,Blu15} proposed a formulation that
uses reachability in an auxiliary directed graph, and Izumi, Kitamura, and Yamaguchi~\cite{IKY25} recently developed a
structure theorem that avoids a detailed analysis of blossoms and obtained an $O(m\sqrt n\log n)$-time algorithm.

\begin{table}[t]
\centering\small
\renewcommand{\arraystretch}{1.1}
\begin{tabular}{@{}lll@{}}
\hline
Year & Algorithm & Running time\\
\hline
1965 & Edmonds~\cite{Edm65b} & $O(n^4)$\\
1974--1985 & Faster implementations~\cite{KM74,Gab76,Law76,GT85} & $O(n^3)$ and $O(nm)$ \\
1975 & Even--Kariv~\cite{EK75} & $O(n^{5/2})$\\
1980 & Micali--Vazirani~\cite{MV80} & $O(m\sqrt n)$\\
1991--2017 & Other routes to the same bound~\cite{GT91,GK04,Gab17} & $O(m\sqrt n)$\\
2004, 2009 & Mucha--Sankowski~\cite{MS04}; Harvey~\cite{Har09} & $O_\delta(n^{\omega+\delta})$, randomized\\
2026 & OpenAI~\cite{Ope26} & $(n+m)^{1+o(1)}$, randomized\\
2026 & Li--Li--Zhang~\cite{LLZ26} & $n^{2+o(1)}$, randomized\\
2026 & This paper & $(n+m)^{1+o(1)}$, deterministic\\
\hline
\end{tabular}
\caption{Selected bounds for maximum cardinality matching in general graphs.}
\label{tab:general-bounds}
\end{table}

\paragraph{Algebraic and parallel methods.}
Tutte~\cite{Tut47} associated with a graph a skew-symmetric matrix of indeterminates that is nonsingular exactly when
the graph has a perfect matching. Lov\'asz~\cite{Lov79} used random substitution to obtain an efficient algebraic
test, Rabin and Vazirani~\cite{RV89} developed a faster construction of a matching through matrix inversion, and Mucha
and Sankowski~\cite{MS04} achieved $O_\delta(n^{\omega+\delta})$ time; Harvey~\cite{Har09} gave a simpler algorithm
with the same bound.  Algebraic methods also led to randomized NC algorithms~\cite{KUW86,MVV87} and to the
deterministic quasi-NC algorithms of Fenner, Gurjar, and Thierauf~\cite{FGT16} for bipartite
graphs and of Svensson and Tarnawski~\cite{ST17} for general graphs. In a work posted in
June 2026, Chatterjee, Ghosh, Gurjar, Raj, and Thierauf~\cite{CGGRT26} obtained a
deterministic NC algorithm for bipartite matching.

\paragraph{Weighted matching.}
For real weights, $O(nm+n^2\log n)$ time is achieved in bipartite graphs by the Hungarian method of Kuhn~\cite{Kuh55}
and Munkres~\cite{Mun57} with the Fibonacci heaps of Fredman and Tarjan~\cite{FT87}, and in general graphs by Gabow's
implementation~\cite{Gab18} of Edmonds' algorithm~\cite{Edm65a}. For integer weights of magnitude at most $N$, the
scaling algorithms of Gabow and Tarjan~\cite{GT89} for bipartite graphs and of Duan, Pettie, and Su~\cite{DPS18} for
general graphs take $O(m\sqrt n\log(nN))$ time, which matches the classical cardinality bound up to a logarithmic
factor.

\paragraph{Flow algorithms and the bipartite case.}
Interior-point methods, fast Laplacian solvers, and dynamic graph data structures transformed the complexity of flow
problems~\cite{ST04,DS08,CKL+22}. M{\k a}dry~\cite{Mad13} obtained an $\tilde O(m^{10/7})$-time algorithm for
bipartite matching, breaking the sparse-graph bound after four decades. Kathuria, Liu, and Sidford~\cite{KLS20} then
obtained $m^{4/3+o(1)}$ time, and van den Brand, Lee, Nanongkai, Peng, Saranurak, Sidford, Song, and
Wang~\cite{vdBLN+20} obtained randomized $\tilde O(m+n^{3/2})$ time; see also~\cite{LS14,vdBLL+21}. Chen, Kyng, Liu,
Peng, Probst Gutenberg, and Sachdeva~\cite{CKL+22} obtained almost-linear time for maximum flow and minimum-cost flow,
and \cite{vdBCK+23} derandomized this result. 
When the capacities and costs are polynomially bounded integers, these algorithms run in
$m^{1+o(1)}$ time, and they solve weighted bipartite matching with polynomially bounded integer
weights within the same bound. These methods do not transfer directly to general graphs: as noted above, the matching
polytope has no polynomial-size extended formulation~\cite{Rot17}.

\paragraph{Recent combinatorial algorithms.}
A parallel line of work sought fast algorithms that use augmenting paths and other combinatorial operations. Chuzhoy
and Khanna obtained $\tilde O(m^{1/3}n^{5/3})$ time~\cite{CK24a} and then randomized $n^{2+o(1)}$ time~\cite{CK24b}
for bipartite matching. Bernstein, Blikstad, Saranurak, and Tu~\cite{BBST24} gave a randomized
combinatorial maximum-flow algorithm that runs in $n^{2+o(1)}\log U$ time for integral capacities at most $U$.
Subsequently, Bernstein, Blikstad, Li, Saranurak, and Tu~\cite{BBL+25} simplified the approach of~\cite{BBST24} and improved the randomized running time to $\tilde O(n^2\log U)$. In the same work, for the special case of bipartite matching, the authors give a 
deterministic $\tilde O(n^2)$ time algorithm.
In a work posted in October 2026, Li, Li, and Zhang~\cite{LLZ26} obtained a randomized combinatorial
$n^{2+o(1)}$-time algorithm for general matching through skew-symmetric flows~\cite{Tut67,GK04}. 

\subsection{A note on weighted matching}
\label{subsec:weighted-note}

In December 2026, after many sessions of interaction with the authors, OpenAI’s GPT-6.3 Astra produced a manuscript\footnote{\url{https://github.com/dsgsjk/weighted-matching}} that describes an algorithm for maximum-weight matching in general graphs with polynomially bounded integer
weights, with a stated running time of $(n+m)^{1+o(1)}$. We have not yet verified the
manuscript. We are actively working through it, and our goal is a separate paper that gives a complete and
verified exposition of this algorithm, as the present paper does for cardinality matching.

\section{The Main Technical Theorem}

We start with the notation and the conventions that are used throughout the paper. We then state our main technical result, \Cref{thm: main technical}, and derive \Cref{thm:main} from it.

For a graph $G$, we denote by $\nu(G)$ the cardinality of a maximum matching in $G$. Let $M$ be a matching in $G$. A vertex of $G$ is \emph{matched} by $M$ if it is an endpoint of an edge of $M$, and it is \emph{exposed} otherwise. An \emph{alternating path} in $G$ is a simple path whose edges alternate between edges of $M$ and edges of $E(G)\setminus M$. It is an \emph{augmenting path} if its endpoints are distinct exposed vertices.

All logarithms are to the base $2$, and we use the $\tilde O(\cdot)$ notation to hide factors that are polylogarithmic in the size of the graph. A \emph{cut} in a directed graph $N$ is a partition $(J,J')$ of its vertices; we denote by $E_N(J,J')$ the set of all edges of $N$ that are directed from $J$ to $J'$, and we refer to their total capacity as the \emph{value}, or the \emph{capacity}, of the cut.

Let $G$ be an $n$-vertex graph, and let $M$ be a matching in $G$. The \emph{deficit} of $M$ is $\deficit(M)=\nu(G)-|M|$.

\begin{theorem}\label{thm: main technical}There is a deterministic algorithm that, given an $n$-vertex graph $G$ of maximum degree at most $3$, a matching $M$ in $G$, and an integer $\Delta$ with $0<\Delta\leq n/2-|M|$, computes a matching $M'$ in $G$, such that, if $\deficit(M)\geq\Delta$, then
\[
  |M'|\geq |M|+\frac{\Delta}{n^{o(1)}}.
\]
The running time of the algorithm is $n^{1+o(1)}$.
\end{theorem}

Assuming \Cref{thm: main technical}, we now complete the proof of the main theorem.

\begin{proofof}{\Cref{thm:main}}
We first delete all self-loops and isolated vertices from the input graph and retain only one edge between every pair of vertices. This takes time linear in the size of the input graph and does not change the cardinality of a maximum matching. Let $G$ be the resulting graph, and let $n$ and $m$ denote the numbers of its vertices and edges, respectively. Since $G$ has no isolated vertices, we have $n\leq 2m$. 

\emph{Degree reduction.} We use a standard construction (see, e.g.,~\cite{DK92}) to obtain a graph $\hat G$ of maximum degree at most $3$. For every vertex $v\in V(G)$, let $d_v\geq 1$ denote its degree in $G$. Graph $\hat G$ contains, for every vertex $v\in V(G)$, a path $P_v$ on $2d_v-1$ new vertices, denoted by $a^v_1,\ldots,a^v_{2d_v-1}$ in their order along the path. We call a vertex $a^v_i$ \emph{odd} if $i$ is odd and \emph{even} otherwise. Thus, $P_v$ contains exactly $d_v$ odd vertices and $d_v-1$ even vertices. For every vertex $v\in V(G)$, we assign every edge of $G$ that is incident to $v$ to a distinct odd vertex of $P_v$. For every edge $e=(u,v)\in E(G)$, graph $\hat G$ contains an edge $\hat e$ connecting the odd vertices of $P_u$ and $P_v$ to which $e$ is assigned. We call these edges \emph{real} edges and the edges of the paths $P_v$ \emph{path} edges. Every odd vertex is incident to exactly one real edge and at most two path edges, while every even vertex is incident to two path edges only. Therefore, $\hat G$ has maximum degree at most $3$. The number of vertices of $\hat G$ is $\hat n=\sum_{v\in V(G)}(2d_v-1)=4m-n$, and $\hat G$ can be constructed in $O(m)$ time. We denote $b=\sum_{v\in V(G)}(d_v-1)=2m-n$.

\begin{claim}\label{claim: degree reduction}
	$\nu(\hat G)=\nu(G)+b$. Moreover, there is an algorithm that, given a matching $\hat M$ in $\hat G$, computes a matching $M$ in $G$ with $|M|\geq |\hat M|-b$ in $O(m)$ time.
\end{claim}
\begin{proof}
	Consider first a matching $M$ in $G$. We construct a matching $\hat M$ in $\hat G$ as follows. For every edge $e\in M$, we add the corresponding real edge $\hat e$ to $\hat M$. For every vertex $v\in V(G)$, if $v$ is matched by $M$, let $a$ be the odd vertex of $P_v$ to which the edge of $M$ incident to $v$ is assigned; otherwise let $a=a^v_1$. Deleting $a$ from $P_v$ leaves at most two paths, each with an even number of vertices. We add a perfect matching of each of these paths to $\hat M$, contributing a total of $d_v-1$ path edges. The resulting set $\hat M$ of edges is a matching in $\hat G$ of cardinality $|M|+b$, so $\nu(\hat G)\geq \nu(G)+b$.

	Consider now a matching $\hat M$ in $\hat G$. For every vertex $v\in V(G)$, let $r_v$ be the number of real edges of $\hat M$ incident to vertices of $P_v$. Every path edge of $P_v$ connects an even vertex to an odd vertex. Since $P_v$ contains $d_v-1$ even vertices, and since exactly $d_v-r_v$ odd vertices of $P_v$ are not incident to real edges of $\hat M$, the number of path edges of $P_v$ in $\hat M$ is at most $\min\set{d_v-1,d_v-r_v}=d_v-1-\max\set{0,r_v-1}$. Let $E'\subseteq E(G)$ be the set of edges $e$ with $\hat e\in \hat M$. Summing the above bound over all vertices, we obtain $|E'|\geq |\hat M|-b+\sum_{v}\max\set{0,r_v-1}$. We process the vertices of $G$ one by one. When a vertex $v$ is processed, if more than one edge that currently lies in $E'$ is incident to $v$, we delete all but one of these edges. Once all vertices are processed, the remaining edges form a matching $M\subseteq E'$ in $G$. Since at most $\max\set{0,r_v-1}$ edges are deleted when a vertex $v$ is processed, we have $|M|\geq |E'|-\sum_{v}\max\{0,r_v-1\}\geq |\hat M|-b$. In particular, $\nu(G)\geq \nu(\hat G)-b$. It is immediate to verify that the entire procedure can be implemented in $O(m)$ time.
\end{proof}

From \Cref{claim: degree reduction}, in order to compute a maximum matching in $G$, it suffices to compute a maximum matching in $\hat G$.

\emph{Computing a maximum matching in $\hat G$.} Let $\eta(\cdot)$ be a function with $\eta(\hat n)=\hat n^{o(1)}$, such that the algorithm from \Cref{thm: main technical}, when applied to the graph $\hat G$, a matching $\hat M$ in $\hat G$, and an integer $\Delta$, computes a matching of cardinality at least $|\hat M|+\Delta/\eta(\hat n)$ whenever $\deficit(\hat M)\geq \Delta$. We maintain a matching $\hat M$ in $\hat G$ and an integer $\Delta\geq 0$, initially setting $\hat M=\emptyset$ and $\Delta=\floor{\hat n/2}$. Note that initially $\deficit(\hat M)\leq \Delta$. As long as $\Delta\geq 1$, we perform iterations as follows. In every iteration, if $\Delta>\hat n/2-|\hat M|$, then, since $\nu(\hat G)\leq \hat n/2$, $\deficit(\hat M)<\Delta$ holds, and we replace $\Delta$ with $\floor{\Delta/2}$. Otherwise, we apply the algorithm from \Cref{thm: main technical} to graph $\hat G$, matching $\hat M$, and parameter $\Delta$, and denote by $M'$ the matching it computes. If $|M'|\geq |\hat M|+\Delta/\eta(\hat n)$, then we replace $\hat M$ with $M'$, and $\Delta$ remains unchanged. Otherwise, from \Cref{thm: main technical}, $\deficit(\hat M)<\Delta$ must hold, and we replace $\Delta$ with $\floor{\Delta/2}$. The algorithm terminates once $\Delta=0$ and returns the matching $\hat M$.

Observe that whenever the algorithm replaces $\Delta$ with $\floor{\Delta/2}$, $\deficit(\hat M)<\Delta$ holds. In particular, when the value $\Delta=1$ is replaced with $0$, $\deficit(\hat M)<1$ holds, so $\hat M$ is a maximum matching in $\hat G$. Fix any integer $\Delta'\geq 1$, and consider the iterations performed while $\Delta=\Delta'$. When the first such iteration starts, $\deficit(\hat M)\leq 2\Delta'$ holds. Indeed, either $\Delta'=\floor{\hat n/2}$ is the initial value, or the previous value of $\Delta$ was at most $2\Delta'+1$, and it was replaced because $\deficit(\hat M)$ was smaller than it. Each iteration that updates $\hat M$ decreases $\deficit(\hat M)$ by at least $\Delta'/\eta(\hat n)$, so there are at most $2\eta(\hat n)$ such iterations, and there is at most one additional iteration in which $\Delta$ is replaced. Since $\Delta$ attains $O(\log \hat n)$ distinct values, the total number of iterations is $O(\eta(\hat n)\cdot \log\hat n)=\hat n^{o(1)}$, and the running time of every iteration is $\hat n^{1+o(1)}$ from \Cref{thm: main technical}. Since $\hat n\leq 4m$, the total running time of the algorithm, including the time required to construct $\hat G$ and to transform the final matching $\hat M$ into a matching in $G$ via \Cref{claim: degree reduction}, is $m^{1+o(1)}$. Together with the time spent on the initial clean-up of the input graph, this gives the running time claimed in \Cref{thm:main}, and completes its proof.
\end{proofof}

From now on we focus on the proof of \Cref{thm: main technical}: we are given an $n$-vertex graph $G$ with maximum degree at most $3$, a matching $M$ in $G$, and an integer $\Delta$ with $0<\Delta\leq n/2-|M|$. Let $c$ be a sufficiently large absolute constant. If $\Delta\leq 8c\sqrt{\log n}$, we start with $M$ and repeatedly augment it until we have performed $\Delta$ augmentations or there is no augmenting path. Since $G$ has maximum degree $3$, each augmenting-path search takes $\tilde O(n)$ time using Gabow's implementation~\cite{Gab76} of Edmonds' blossom algorithm~\cite{Edm65b} with the blossoms maintained by a set-merging algorithm (\cite[Section~5]{Gab76}; see also~\cite{GT85}). At most $\Delta$ searches are successful, and the vertices that an unsuccessful search visits are ignored by all later searches~\cite[Section~4]{Gab76}, so the unsuccessful searches take $\tilde O(n)$ time in total. Therefore, the resulting matching is computed in time $\tilde O(n)$; if $\deficit(M)\geq\Delta$, then all $\Delta$ augmentations are performed, as required.

We assume from now on that $\Delta>8c\sqrt{\log n}$. The algorithm maintains a matching $M^*$ in $G$, that we refer to as the \emph{represented} matching, implicitly: only its cardinality is stored, but, at any time, $M^*$ can be computed from the current data structures in time $\tilde O(n)$. Initially, $M^*=M$, and then $M^*$ is gradually \emph{augmented}; a single augmentation increases the cardinality of $M^*$ by $1$ (by possibly both removing and inserting edges into $M^*$). 

We define the \emph{per-augmentation budget} by
\begin{equation}\label{eq:augmentation-budget}
  \beta=\ceil{\frac{cn\sqrt{\log n}}{\Delta}}.
\end{equation}
Since $\Delta>8c\sqrt{\log n}$, we have $\beta\leq n/4$ and hence $\floor{n/(4\beta)}\geq 1$. We return $M^*$ as soon as
\begin{equation}\label{eq:gain-target}
  |M^*|-|M| \geq \floor{\frac{n}{4\beta}}.
\end{equation}
By \eqref{eq:augmentation-budget}, this many augmentations reduce the deficit by $\Omega(\Delta/\sqrt{\log n})$, as required by \Cref{thm: main technical}. Since at most $\floor{n/(4\beta)}$ augmentations are performed, an algorithm that spends $\beta\cdot n^{o(1)}$ time per augmentation achieves the running time required by \Cref{thm: main technical}.

The algorithm maintains two data structures: a combinatorial one, and a numerical one that is called a \emph{ledger}. We start with the combinatorial data structure (\Cref{sec: combinatorial DS,sec: actions}), and then present, in \Cref{sec: inefficient}, an algorithm for \Cref{thm: main technical} that relies on this data structure alone. That algorithm is correct but too slow; it provides the intuition for the combinatorial data structure, motivates the ledger and its desired properties, and parts of its analysis are reused by the final algorithm. The ledger and the final algorithm are described in \Cref{sec: ledger definition,sec:ledger-maintenance}, and the proofs of their main technical ingredients appear in Sections~\ref{sec:ipm}--\ref{sec:ipm-implementation}.

\section{The Combinatorial Data Structure}
\label{sec: combinatorial DS}

\subsection{Bins and Items}

The central combinatorial object of the data structure is a bin; its definition relies on the following notion.
\begin{definition}[$v$-deficient $B$-matching]
Let $G$ be a graph, $B\subseteq V(G)$ an odd-cardinality vertex set, and let $v\in B$ be a vertex. A \emph{$v$-deficient $B$-matching} is a matching
$M\subseteq E(G[B])$ that matches every vertex of $B\setminus\{v\}$
and leaves $v$ exposed.
\end{definition}

\begin{definition}[Bin]\label{def: bin}
	A bin $B$ is a subset of vertices of $G$ of odd cardinality with the following property: for every vertex $v\in B$, there exists a $v$-deficient $B$-matching. The \emph{weight} of the bin $B$ is $w_B=\frac{|B|+1}{2}$. Note that the cardinality of a $v$-deficient $B$-matching for $v\in B$ is $w_B-1$.
\end{definition}

For every bin $B$ that the algorithm maintains, it also maintains a data structure $\DS(B)$ that, given a vertex $v\in B$, computes a $v$-deficient $B$-matching in time $\tilde O(|B|)$; it is described in \Cref{subsubsec: bin data structures}. We think of this data structure as part of the definition of the bin $B$.

\paragraph{Bins and Items.}
Throughout, the algorithm maintains a collection $\bset$ of disjoint bins; we denote by $S=\bigcup_{B\in \bset}B$ the collection of all vertices that lie in the bins. Additionally, it maintains a collection $I\subseteq V(G)\setminus S$ of vertices that we refer to as \emph{items}. For every item $u\in I$, the algorithm maintains an edge $e_u$ connecting $u$ to some vertex of $S$; we denote by $B_u\in \bset$ the bin containing the endpoint of $e_u$ that lies in $S$. The algorithm ensures that, for every pair $u,u'\in I$ of distinct items, $B_u\neq B_{u'}$. We say that a bin $B\in \bset$ is \emph{free} if it does not lie in the set $\set{B_u\mid u\in I}$.

\subsection{The Bin--Item Graph, the Reserve, and the Represented Matching}
Throughout the algorithm, we let $H$ be the bipartite multigraph with vertex set $\mathcal{B}\cup I$. For every item $u\in I$ and edge $(u,v)\in E(G)$ connecting $u$ to a vertex $v\in S$, there is an edge $(u,B)$ in $H$, where $B$ is the bin containing $v$. 
Equivalently, $H$ is obtained from $G[I\cup S]$ by contracting every bin $B$ into a supernode and deleting loops and edges connecting pairs of items or pairs of supernodes.
For convenience, we will not distinguish between the supernodes and their corresponding bins. In particular, for an item $u\in I$, we denote by $N_H(u)\subseteq \bset$ the collection of all bins $B$ with $(u,B)\in E(H)$.

The collection $\set{e_u\mid u\in I}$ of edges defines a matching in $H$, that we denote by $M_H$, and a bin $B$ is \emph{free} iff $B$ is exposed in $M_H$. Although $H$ may contain parallel edges, the degree of every item in $H$ is at most $3$.

\paragraph{The reserve and the discarded vertices.}
In addition to vertex sets $S$ and $I$, the algorithm maintains a set $R\subseteq V(G)\setminus (S\cup I)$ of \emph{reserve vertices}, and a perfect matching $M^R\subseteq E(G[R])$ between them. The remaining vertices of $G$, that lie in $D=V(G)\setminus (S\cup I\cup R)$, are called \emph{discarded vertices}. In the inefficient algorithm of \Cref{sec: inefficient}, $D=\emptyset$ always holds, so $(S,I,R)$ is a partition of $V(G)$, and $D$ can be ignored for now; in the final algorithm, vertices may join $D$ but never leave it, and $|D|\leq \Delta/2$ always holds. Over the course of the algorithm, vertices may move between the sets $S$, $I$ and $R$.
We call an edge of $G$ joining a vertex of $S$ to a vertex of $R$ a \emph{boundary edge}.

\paragraph{The represented matching.}
We now define the \emph{represented matching} $M^*$. Consider a bin $B\in \bset$. If $B$ is a free bin, then we let $r_B$ be any vertex of $B$. Otherwise, $B=B_u$ for a unique item $u$, and we let $r_B$ be the endpoint of $e_u$ that lies in $B$.
We denote by $M^B$ the $r_B$-deficient $B$-matching, of cardinality $w_B-1$, that is computed via $\DS(B)$.
We then let $M^S=\bigcup_{B\in\bset}M^B$, and we let the matching $M^*$ represented by the data structure be $M^*=M^S\cup M^R\cup \set{e_u\mid u\in I}$. The vertices exposed by $M^*$ are exactly the vertices $r_B$ of the free bins $B$ and the vertices of $D$, so their number is $|\bset|-|I|+|D|$. Since a maximum matching exposes $n-2\nu(G)$ vertices, we get
\begin{equation}\label{eq:deficit}
  \deficit(M^*)=\frac{|\bset|-|I|+|D|-(n-2\nu(G))}{2}.
\end{equation}

The right-hand side of Equation~\eqref{eq:deficit} does not depend on the specific matching $M_H$. Therefore, the algorithm may replace $M_H$, at any time, with any other matching in $H$, in which every item is matched, and update the edges $e_u$ of the items $u\in I$ accordingly: this may change the represented matching $M^*$, but not its cardinality. Moreover, the matching $M_H$ (equivalently, the edges $e_u$ for $u\in I$) need not be stored explicitly: the algorithm only accesses it through a \emph{matching oracle}, that, given a vertex $v\in V(H)$, returns the edge of $M_H$ incident to $v$, or reports that $v$ is unmatched, in $\tilde O(1)$ worst-case time.

\begin{figure}[htbp]
	\centering
	\begin{tikzpicture}[x=1cm,y=1cm,
	vertex/.style={circle,draw=black,fill=white,line width=.55pt,
		minimum size=7mm,inner sep=1pt},
	unmatched/.style={draw=blue!80!black,line width=.9pt},
	matched/.style={draw=red!85!black,line width=1.8pt},
	annotation/.style={font=\small,align=center}]
	\node[vertex] (r) at (-3.4,0) {$r$};
	\node[vertex] (s) at (-1.7,0) {$s$};
	\node[vertex] (b) at (0,0) {$b$};
	\node[vertex] (v1) at (.85,1.1) {$v_1$};
	\node[vertex] (v2) at (2.15,.7) {$v_2$};
	\node[vertex] (v3) at (2.15,-.7) {$v_3$};
	\node[vertex] (v4) at (.85,-1.1) {$v_4$};
	\draw[unmatched] (r)--(s);
	\draw[matched] (s)--(b);
	\draw[unmatched] (b)--(v1);
	\draw[matched] (v1)--(v2);
	\draw[unmatched] (v2)--(v3);
	\draw[matched] (v3)--(v4);
	\draw[unmatched] (v4)--(b);
	\node[annotation,below] at (-3.4,-.42) {exposed};
	\node[annotation,above] at (-1.7,.5) {stem};
	\node[annotation,below] at (0,-.42) {base};
	\node[annotation,right] at (2.75,0) {blossom\\(odd cycle)};
	\end{tikzpicture}
	\caption{A blossom with base $b$ and stem $(r,s,b)$, where $r$ is exposed.
		Red edges belong to $\hat M$; blue edges do not. Both cycle edges incident to
		$b$ are blue, while the stem enters $b$ through a red edge.}
	\label{fig:blossom-side-note}
\end{figure}
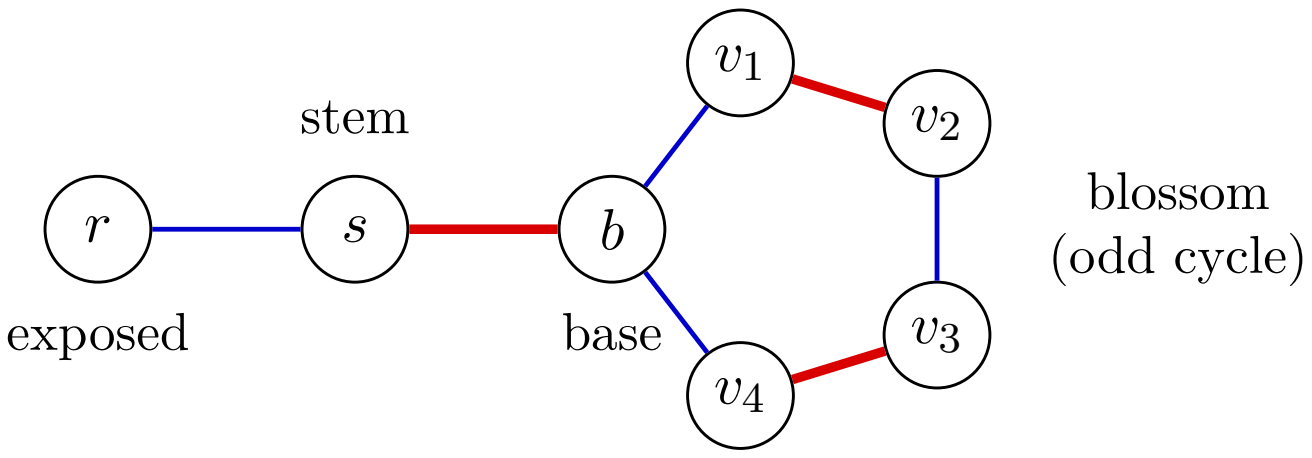

\paragraph{A side note: connection to blossoms.}
(This part only provides context, and is not required for understanding the paper.) Blossoms were defined in~\cite{Edm65b} and played a central role in many prior matching algorithms.
Given a matching $\hat M$ in a graph $G$, a \emph{blossom} is a cycle $C=(v_0,v_1,\ldots,v_k)$ where $k$ is an even integer (so the cycle contains an odd number of edges). Edges $(v_0,v_1)$ and $(v_0,v_k)$ are non-matching edges; for all $1\leq i\leq k$, exactly one edge of $C$ incident to $v_i$ is a matching edge. Vertex $v_0$ is \emph{the base of the blossom}, and there must be an alternating path $P$ (called the \emph{stem of the blossom}) connecting some exposed vertex $r$ to $v_0$, such that $V(P)\cap V(C)=\{v_0\}$ and either $P$ has no edges or its last edge lies in $\hat M$ (see Figure~\ref{fig:blossom-side-note}). 
A useful property of blossoms is the following. Let $\cset$ be a collection of disjoint blossoms, and let $G^{|\cset}$ be the graph obtained from $G$ by contracting every blossom into a single vertex; matching $\hat M$ naturally defines a matching $\hat M'$ in $G^{|\cset}$. Let $P$ be any alternating path in $G^{|\cset}$ (w.r.t. $\hat M'$). Then $P$ can be transformed into an alternating path in $G$ (w.r.t. $\hat M$), by replacing each contracted blossom on the path with an
appropriate alternating path inside it. If path $P$ is augmenting, then so is
the resulting path. Moreover, a collection $\pset$ of disjoint augmenting paths in $G^{|\cset}$ can be similarly transformed into a collection $\pset'$ of disjoint augmenting paths in $G$, of the same cardinality (see~\cite[Section~4]{Edm65b}). Many prior algorithms build on this property of blossoms.

It is easy to verify that, if $C$ is a blossom then $V(C)$ is a bin, but a bin does not necessarily induce a blossom. Nevertheless, bins
have the same property, provided that, for every bin $B$, $\hat M$ matches all but one vertex of $B$ internally (that is, it induces an $r_B$-deficient $B$-matching for some $r_B\in B$) --- a property that our represented matching $M^*$ guarantees. To see this, suppose that an alternating path $P$ in the
contracted graph enters a bin $B$ on a matching edge through a vertex $u$,
and leaves on a non-matching edge through a vertex $u'$. Let $M_B(u)=\hat M\cap E(G[B])$ be the current $u$-deficient $B$-matching and $M_B(u')$ any $u'$-deficient $B$-matching. If $u\neq u'$,
then the symmetric difference of $M_B(u)$ and $M_B(u')$ contains an alternating
path from $u$ to $u'$, starting with a non-matching edge and ending with a
matching edge entering $u'$. This path expands $P$ within $B$. If $u=u'$, no path internal to $B$ is needed.

\section{Hall Surplus and Two Main Actions}
\label{sec: actions}

The algorithm makes progress via two kinds of actions, each of which is performed for an edge of $G$ that leaves a bin. For an edge connecting two distinct bins, a \emph{bin-bin action} either augments the represented matching $M^*$, or merges several bins and items into a single larger bin. For an edge connecting a bin to the reserve, a \emph{bin-reserve action} moves two vertices from the reserve into $S\cup I$. Neither action decreases $|M^*|$, and we show in \Cref{sec: inefficient} that, if the actions are performed for as long as possible, then $M^*$ becomes a maximum matching. In this section we define the two actions, together with the \emph{Main Invariant}, that the algorithm maintains in order to make them possible: the invariant guarantees that every bin can be made free, and hence that every vertex of $S$ can be exposed, without changing $|M^*|$. We start with the Main Invariant, that is stated in terms of the \emph{Hall surplus} of a set of bins, and then describe the bin-bin action (\Cref{sec:bin-bin-action}) and the bin-reserve action (\Cref{subsec: bin-reserve}). Lastly, we describe the data structure that is associated with every bin (\Cref{subsubsec: bin data structures}), and use it in order to bound the running time of the bin-bin action (\Cref{subsec: bin-bin time}).

\subsection{Hall Surplus}
Let $X\subseteq \bset$ be a subset of the bins. The \emph{set of items captured by $X$} is 
$\items(X)=\set{u\in I :N_H(u)\subseteq X}$. The \emph{Hall surplus} of $X$ is
\[ h(X)=|X|-|\items(X)|.
\]

Since the bins $B_u$ of the items $u\in \items(X)$ are distinct and lie in $X$, $h(X)\geq 0$ always holds; in fact, from Hall's theorem, a matching in $H$ covering all items of $I$ exists if and only if $h(X)\geq 0$ holds for every subset $X\subseteq \bset$ of bins. The algorithm maintains a stronger property, that we refer to as the Main Invariant:

\begin{properties}{I}
	\item {\bf (Main Invariant:)} For every non-empty set $X\subseteq \bset$ of bins, $h(X)\geq 1$ holds.\label{inv: hall}\label{eq:hall}
\end{properties}

From Invariant~\ref{inv: hall}, for every item $u\in I$, $|N_H(u)|\geq 2$ must hold: otherwise, $N_H(u)=\set{B_u}$, so the set $X=\set{B_u}$ of bins captures $u$, and $h(X)<1$.

A non-empty set $X\subseteq \bset$ of bins with $h(X)=1$ is called \emph{tight}.

\paragraph{Hall Surplus and Cuts.}
We now relate Hall surplus and Invariant \ref{eq:hall} to cuts in a directed graph $N$, that is defined by $H$ and $M_H$, and that is used throughout the paper. We obtain $N$ from $H$ by directing every edge of $M_H$ from its bin to its item, and every other edge from its item to its bin, and by adding a sink $t$, together with an edge from every bin of $F$ to $t$, where $F$ denotes the collection of all free bins.
As before, we identify bins with their supernodes in $N$. All edge capacities in $N$ are unit.

We say that a bin $B$ is \emph{freeable} if there is a directed path $P$ in $N$ connecting $B$ to $t$. Deleting the last edge of $P$ gives an alternating path with respect to matching $M_H$, and reassigning the items along it makes bin $B$ free; a bin already in $F$ is freeable via its edge to $t$, without any reassignment. More generally, we say that the bins of a collection $Z$ are \emph{simultaneously freeable} if there is a collection $\pset$ of $|Z|$ directed paths in $N$ originating at distinct vertices of $Z$ and terminating at $t$, that are vertex-disjoint except for their common endpoint $t$; modifying the matching $M_H$ along these paths makes all bins in $Z$ free. We show in Appendix~\ref{app:hall-surplus} that the bins of $Z$ are simultaneously freeable if and only if some matching in $H$ that covers all items leaves every bin of $Z$ free; in particular, this property does not depend on the choice of the matching $M_H$. The next claim relates the Main Invariant and the Hall surplus to cuts in $N$; its routine proof is provided in Appendix~\ref{app:hall-surplus}.

\begin{claim}[Cuts, freeability, and tight sets]\label{clm:flow-cuts}
The directed graph $N$ has the following properties.
\begin{enumerate}
\item For every non-empty collection $X\subseteq \bset$ of bins, the value of a minimum cut $(J,J')$ in $N$ with {$t\in J'$ and} $\bset\cap J= X$ is $h(X)$, and the cut $(J,J')$ with $J=X\cup \aset(X)$, $J'=V(N)\setminus J$ attains this value;

	\item Invariant \ref{inv: hall} holds if and only if every bin $B\in \bset$ is freeable;

\item Assume that Invariant~\ref{inv: hall} holds, let $X\subseteq \bset$ be a non-empty subset of bins, and let $(J,J')$ be a cut in $N$ with {$t\in J'$ and} $X=J\cap \bset$ such that $|E_{N}(J,J')|=1$ and $|J|$ is minimized among all such cuts. Then $J=X\cup \items(X)$, and $X$ is a tight set (that is, $h(X)=1$).
\end{enumerate}
\end{claim}

\paragraph{Freeability of vertices of $S$.} From
Claim~\ref{clm:flow-cuts}, as long as the Main Invariant holds, we can make any bin $B\in \bset$ free, while keeping all items matched in $M_H$, and we can then expose any vertex $r$ of $B$ via an $r$-deficient $B$-matching. Therefore, at any time, for any vertex $r\in S$, there is a matching of cardinality $|M^*|$ in which $r$ is exposed; in other words, every vertex of $S$ is \emph{freeable}.

\subsection{The Bin-Bin Action}\label{sec:bin-bin-action}
A \emph{bin-bin edge} is an edge $(u,u')\in E(G)$ whose endpoints lie in two distinct bins, that we denote by $B$ and $B'$, respectively. Whenever the algorithm discovers such an edge, it performs a \emph{bin-bin action}, that starts by checking whether $B$ and $B'$ are simultaneously freeable. If so, we augment the current represented matching $M^*$, and move some vertices from $S\cup I$ into the reserve, adding a perfect matching between them to $M^R$. We call this action \emph{gain-and-purge}: gain for increasing $|M^*|$ by $1$, and purge for moving vertices into the reserve. Otherwise, we replace several existing bins, including $B$ and $B'$, together with some items, by a single new bin $B^*$; this action is called \emph{consolidation}. The check is performed by a procedure that we specify in \Cref{subsubsec: procedure}; the gain-and-purge and the consolidation are described in \Cref{subsubsec: gain and purge,subsubsec:consolidation}, and \Cref{subsubsec: bin-bin summary} summarizes the action. The data structure that is associated with every bin is described in \Cref{subsubsec: bin data structures}, and the running time of the action is analyzed in \Cref{subsec: bin-bin time}. For the check, we only provide a simple $O(n)$-time implementation here; an efficient one is provided in \Cref{subsec: efficient bin-bin}.

\subsubsection{Procedure $\procpc$}
\label{subsubsec: procedure}
The first step of the bin-bin action is performed by a procedure that we call $\procpc$, and that is only called when the Main Invariant holds. Given a pair $B,B'$ of distinct bins, and access to the matching oracle for the current matching $M_H$, the procedure must do one of the following:

\begin{itemize}
	\item either correctly establish that both $B$ and $B'$ are simultaneously freeable and modify the matching $M_H$ so that $B$ and $B'$ become free, while all items remain matched;
	
	\item or return a cut $(J,J')$ in $N$ with $B,B'\in J$, $t\in J'$, and $|E_N(J,J')|=1$, such that $|J|$ is minimized among all such cuts.
\end{itemize}

In the final efficient algorithm, in the latter case, the procedure may also modify the matching $M_H$, as long as all items remain matched, and the cut $(J,J')$ is defined with respect to the graph $N$ that corresponds to the matching $M_H$ at the end of the procedure.

\paragraph{A simple implementation.}
We now describe a simple algorithm for $\procpc$, whose running time is $O(n)$, and that is used by the inefficient algorithm. That algorithm stores the matching $M_H$ explicitly, so each query to the matching oracle takes $O(1)$ time; since the maximum vertex degree in $G$ is at most $3$, the graph $N$ has $O(n)$ vertices and edges. Let $N^+$ be the graph obtained from $N$ by adding a source $s$ and the edges $(s,B)$ and $(s,B')$. We compute a maximum flow $f$ from $s$ to $t$ in $N^+$, with unit capacities on all edges. Since the value of the flow is at most $2$, two iterations of the Ford-Fulkerson algorithm compute $f$ in time $O(n)$.

If the value of the flow $f$ is $2$, then we obtain two edge-disjoint paths, connecting $B$ and $B'$ to $t$. Every bin has exactly one outgoing edge in $N$, and every item has exactly one incoming edge. Therefore, these paths are vertex-disjoint except for the vertex $t$, and so $B$ and $B'$ are simultaneously freeable. We reassign the items along these two paths, in time $O(n)$, so that $B$ and $B'$ become free bins.

Assume now that the value of the flow  $f$ is less than $2$, so $B$ and $B'$ are not simultaneously freeable. Since the Main Invariant holds, from Claim~\ref{clm:flow-cuts}, each of the bins $B,B'$ has a path connecting it to $t$ in $N$, so the value of the flow $f$ is $1$. Let $J$ be the set of all vertices of $N$ that can be reached from $s$ in the residual flow network of $N^+$ and $f$, and let $J'=V(N)\setminus J$. It is well known that $(J\cup\{s\},J')$ is a minimum $s$-$t$ cut, and, moreover, for any other minimum $s$-$t$ cut $(\hat J,\hat J')$, $J\subseteq \hat J$ must hold. Observe that $B\in J$ must hold: otherwise, the edge $(s,B)$ is the only edge leaving the set $J\cup\{s\}$, so $B'\in J$ and no edge of $N$ leaves $J$, which is impossible, since $B'$ has a path connecting it to $t$ in $N$. For the same reason, $B'\in J$. We conclude that $(J,J')$ is a cut in $N$ with $B,B'\in J$, $t\in J'$, and $|E_N(J,J')|=1$. Moreover, $|J|$ is minimum among all such cuts: if $(K,K')$ is any such cut, then, letting $\hat J=K\cup\{s\}$ and $\hat J'=V(N^+)\setminus \hat J$, we obtain a minimum $s$-$t$ cut in $N^+$, so $J\subseteq K$. The procedure returns the cut $(J,J')$, and it does not modify the matching $M_H$ in this case.

\subsubsection{Gain-and-Purge}
\label{subsubsec: gain and purge}

If Procedure $\procpc$ establishes that the bins $B$ and $B'$ are simultaneously freeable, then it also modifies the matching $M_H$ so that both bins become free, and we perform a gain-and-purge. We compute, in time $\tilde O(|B|+|B'|)$, a $u$-deficient $B$-matching $M_B$, and a $u'$-deficient $B'$-matching $M_{B'}$, so that, letting $Z=B\cup B'$, the set $M^Z=M_B\cup M_{B'}\cup\set{(u,u')}$ of edges is a perfect matching over $Z$. We move the vertices of $Z$ into the reserve $R$, remove $B,B'$ from $\bset$, and add the edges of $M^Z$ to $M^R$, so $M^R$ remains a perfect matching over $R$. Since $B$ and $B'$ are free bins, $M_H$ remains a matching in the new graph $H$, in which every item is matched. This action decreases $|\bset|$ by $2$ and does not change $I$ or $D$, so, from Equation~\eqref{eq:deficit}, it increases $|M^*|$ by $1$.

This action may, however, violate the Main Invariant. In this case, the inefficient algorithm performs \emph{additional purging}, that we describe next: it moves some further vertices of $S\cup I$, along with a perfect matching between them, into $R$. The final efficient algorithm instead returns $M^*$ if \eqref{eq:gain-target} holds after the gain, and otherwise performs a sequence of ledger-fixing updates, that may lead to further purging.

\paragraph{Additional purging.} Suppose that the Main Invariant does not hold, and let $X\subseteq \bset$ be a maximum-cardinality set of bins with $h(X)=0$. Since the items of $\aset(X)$ are matched to distinct bins of $X$, and $|\aset(X)|=|X|$, every bin in $X$ is matched by $M_H$ to an item of $\aset(X)$.
For every bin $\hat B\in X$, we query the matching oracle at $\hat B$
to obtain the edge $(\hat B,y_{\hat B})\in M_H$ incident to $\hat B$,
where $y_{\hat B}\in\aset(X)$. Let $e_{y_{\hat B}}=(r_{\hat B},y_{\hat B})$
be the corresponding edge of $G$, where $r_{\hat B}\in\hat B$. We compute an $r_{\hat B}$-deficient $\hat B$-matching $M_{\hat B}$. Lastly, we let $\hat Z=\aset(X)\cup \left(\bigcup_{\hat B\in X}\hat B\right)$, and we let
$M^{\hat Z}=\bigcup_{\hat B\in X}\left(M_{\hat B}\cup\set{(r_{\hat B},y_{\hat B})}\right)$
be the corresponding perfect matching over the vertices of $\hat Z$. We move the vertices of $\hat Z$ into $R$, and we add the edges of $M^{\hat Z}$ to $M^R$.
We remove the bins of $X$ from $\bset$, the items of $\aset(X)$ from $I$, and their matching edges from $M_H$. This preserves the cardinality of $M^*$ and keeps every remaining item matched.

We claim that the Main Invariant holds after this purge. Indeed, assume otherwise, so there is a non-empty set $X'$ of bins with $h(X')=0$ after the purge. Let $\aset'(X')$ denote the set of items captured by $X'$ after the purge. It is easy to verify that, before the purge, $\aset(X\cup X')=\aset(X)\cup\aset'(X')$ and hence $h(X\cup X')=0$ held, contradicting the choice of $X$.

\paragraph{The cost of purging.} Intuitively, purging vertices into the reserve sets the algorithm back, since these vertices may later be peeled from the reserve again; we ``pay'' for this setback by the gain in the cardinality of the represented matching. The following observation will be useful for making the algorithm efficient. Let $A=\aset(X)$ be the set of items that the additional purge removes. Before the initial gain-and-purge, the set $X\cup\{B,B'\}$ of bins captured all items in $A$, and so, since $|A|=|X|$, $h(X\cup\{B,B'\})\leq 2$ held. The only vertices purged into the reserve are the vertices lying in the bins of $X\cup \set{B,B'}$, together with the items of $A$; since $|A|=|X|\leq\sum_{\hat B\in X}|\hat B|$, these items increase the number of purged vertices by at most a factor of two. We will ensure (see \Cref{claim: ledger}) that, for every subset $Y$ of bins, $\sum_{\hat B\in Y}|\hat B|\leq O(\sum_{\hat B\in Y}w_{\hat B})\leq O(\beta\cdot h(Y))$ (recall that $\beta$ is our per-augmentation budget), so that the total number of vertices purged into the reserve following a gain-and-purge operation, including the additional purging, is $O(\beta)$.

For our final efficient algorithm the key will be to ensure that the total number of vertices purged over all gains, counting repeated purges, is at most $\beta\cdot n^{o(1)}$ times the number of gains.

\subsubsection{Consolidation}\label{subsubsec:consolidation}
Assume now that $\procpc$ returned a cut $(J,J')$ in $N$ with $B,B'\in J$, $t\in J'$, and $|E_N(J,J')|=1$, such that $|J|$ is minimized among all such cuts; we denote by $X=J\cap\bset$. From Claim~\ref{clm:flow-cuts}, $h(X)=1$ and $J=X\cup\aset(X)$. Moreover, no proper subset $X'\subsetneq X$ containing both $B$ and $B'$ is tight: otherwise, $X'\cup\aset(X')$ would be a proper subset of $J$ defining another cut of capacity $1$, contradicting the minimality of $|J|$.

We denote by $A=\aset(X)$, and we let
\[
B^*=\left(\bigcup_{\hat B\in X}\hat B\right)\cup A.
\]

We perform a consolidation procedure, where the bins in $X$ and the items in $A$ are replaced by a single bin $B^*$.  We first show that $B^*$ is indeed a valid bin, and then describe how to update the remaining data structures.

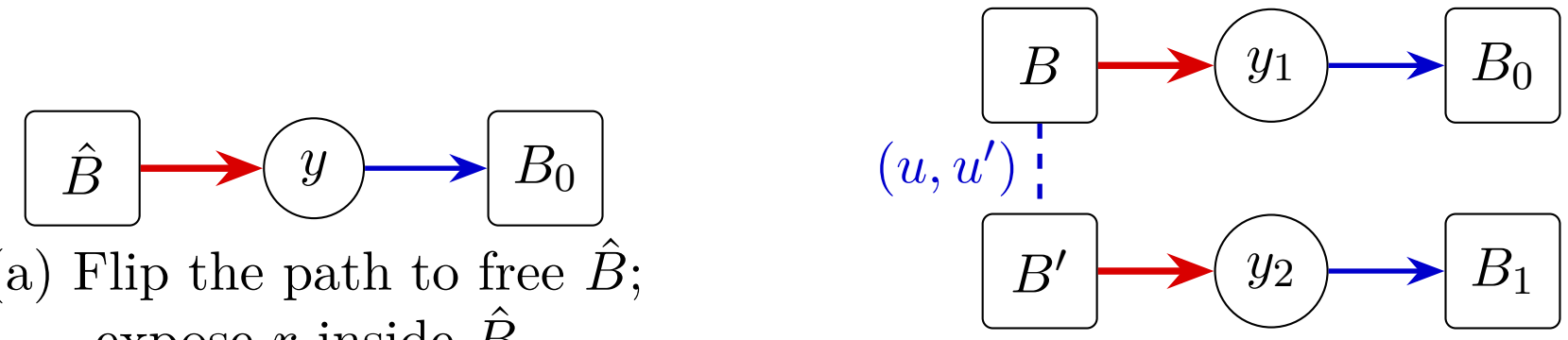
\begin{figure}[htbp]
\centering
\begin{tikzpicture}[x=.9cm,y=.9cm,>=Stealth,
 bin/.style={draw,rectangle,rounded corners=2pt,minimum size=8mm,fill=white},
 item/.style={draw,circle,minimum size=7mm,fill=white},
 matched/.style={->,red!85!black,line width=1.4pt},
 unmatched/.style={->,blue!80!black,line width=1pt}]
\begin{scope}
 \node[bin] (c) at (0,0) {$\hat B$};
 \node[item] (a) at (1.8,0) {$y$};
 \node[bin] (b0) at (3.6,0) {$B_0$};
 \draw[matched] (c)--(a);
 \draw[unmatched] (a)--(b0);
 \node[align=center] at (1.8,-1.05) {(a) Flip the path to free $\hat B$;\\expose $r$ inside $\hat B$.};
\end{scope}
\begin{scope}[xshift=6.7cm]
 \node[bin] (b) at (0,.8) {$B$};
 \node[item] (p) at (1.8,.8) {$y_1$};
 \node[bin] (r) at (3.6,.8) {$B_0$};
 \node[bin] (bp) at (0,-.8) {$B'$};
 \node[item] (q) at (1.8,-.8) {$y_2$};
 \node[bin] (by) at (3.6,-.8) {$B_1$};
 \draw[matched] (b)--(p);
 \draw[unmatched] (p)--(r);
 \draw[matched] (bp)--(q);
 \draw[unmatched] (q)--(by);
 \draw[blue!80!black,dashed,line width=1pt] (b)--node[left] {$(u,u')$}(bp);
 \node[align=center] at (1.8,-1.85) {(b) Delete item $r$, free $B,B'$,\\and use the edge $(u,u')$.};
\end{scope}
\end{tikzpicture}
\caption{Constructing a deficient matching in $B^*$. Boxes represent bins and circles represent items. The diagrams show short examples of the alternating paths; the actual paths may be longer or have no edges. Red edges belong to $M_0$ and blue edges do not. In (a), $B_0$ is initially free. In (b), $B_1$ denotes the bin previously assigned to the deleted item $r$, so both $B_0$ and $B_1$ are initially free. Flipping the two paths makes $B,B'$ free, allowing us to use $(u,u')$. Internal matchings in the bins then leave only $r$ exposed.}
\label{fig:consolidation-matchings}
\end{figure}

\begin{lemma}[Consolidation creates a bin]\label{lem:alternative}
Assume that the Main Invariant holds and that $B,B'$ are not simultaneously freeable. Let $X,A,B^*$ be defined as above. Then $B^*$ is a valid bin; in other words, $|B^*|$ is odd, and for every vertex $r\in B^*$ there is an $r$-deficient $B^*$-matching.
\end{lemma}
\begin{proof}
Since $h(X)=1$, we get that $|A|=|X|-1$. For every bin $\hat B\in X$, $|\hat B|=2w_{\hat B}-1$. Therefore,
\[
 |B^*|=|A|+\sum_{\hat B\in X}|\hat B|=2\sum_{\hat B\in X}w_{\hat B}-1.
\]
In particular, $|B^*|$ is odd.

Let $M_0\subseteq M_H$ be the set of matching edges connecting the bins of $X$ to items of $A$; since $A=\aset(X)$, $|M_0|=|A|$ and every item in $A$ is covered by $M_0$. Since $|A|=|X|-1$, exactly one bin of $X$ is unmatched by $M_0$; we denote this bin by $B_0$.

Observe that the unique edge of $E_N(J,J')$, that we denote by $e_0$, must leave $B_0$: if $B_0$ is assigned some item $y_0$, then $y_0\not\in A$ from the definition of $B_0$, so $e_0=(B_0,y_0)$; otherwise, $B_0$ is free, and $e_0=(B_0,t)$. For every bin $\hat B\in X$, a path connecting $\hat B$ to $t$ (that must exist due to the Main Invariant) must use $e_0$, so its prefix up to $B_0$ is a directed path from $\hat B$ to $B_0$, that only uses vertices of $J$. By reassigning items along this prefix, we can make $\hat B$ unmatched in $M_0$, while keeping all items of $A$ matched. Thus every bin of $X$ can be made free within the graph $H[X\cup A]$.

Consider now a vertex $r\in B^*$. We show how to construct an $r$-deficient $B^*$-matching, by considering two cases.

\emph{Case 1: $r$ lies in a bin $\hat B\in X$.}
We first modify $M_0$ so that $\hat B$ becomes free, as described above. We use an $r$-deficient matching inside $\hat B$. For every other bin $\hat B'\in X$, let $y\in A$ be the item assigned to it, and let $e_y=(y,z)$ be the corresponding original edge, where $z\in \hat B'$. We use a $z$-deficient matching inside $\hat B'$, together with $e_y$. The union of these matchings covers every vertex of $B^*$ except $r$.

\emph{Case 2: $r$ is an item of $A$.}
Let $B_1$ be the bin to which $r$ is assigned by $M_0$. After deleting $r$ and its matching edge, $B_0$ and $B_1$ are the two free bins in $X$ with respect to $M_0$. We use the following claim, that we prove after completing the proof of \Cref{lem:alternative}.

\begin{claim}\label{claim: free BB'} Let $N'=N[J\setminus\{r\}]$. Then there are two vertex-disjoint directed paths in $N'$, connecting the bins $B,B'$ to the bins $\{B_0,B_1\}$ (either path may consist of a single vertex).
\end{claim}
Reassigning the items along the two paths given by Claim \ref{claim: free BB'} modifies the matching $M_0$, so that all items in $A\setminus \{r\}$ remain assigned, and $B,B'$ become free bins.

 For each bin of $X\setminus\{B,B'\}$, we include its incident edge in the new matching $M_0$, together with an internal matching exposing the endpoint of that edge, as in Case 1. Lastly, we include a $u$-deficient $B$-matching, a $u'$-deficient $B'$-matching, and the original edge $(u,u')$. Together these edges match every vertex of $B^*$ except for $r$. The two cases are illustrated in Figure~\ref{fig:consolidation-matchings}.
\end{proof}

\begin{proofof}{Claim \ref{claim: free BB'}}
Let $N_r$ be obtained from $N'$ by adding the sink $t$ and unit-capacity edges $(B_0,t)$ and $(B_1,t)$. Equivalently, $N_r$ is obtained from $N$ by contracting all vertices of $J'\cup \set{r}$ into the sink $t$, and deleting loops and edges leaving $t$; the two new edges $(B_0,t)$ and $(B_1,t)$ represent the edges $e_0$ and $(B_1,r)$ of $N$. If the required paths do not exist, then from the max-flow min-cut theorem, there is a cut $(K,K')$ in $N_r$, with $B,B'\in K$, $t\in K'$, and $|E_{N_r}(K,K')|\leq 1$; this follows from the same arguments as in the analysis of the simple algorithm for $\procpc$ above, since every bin has exactly one outgoing edge in $N_r$, every item has exactly one incoming edge, and each of the bins $B$ and $B'$ has a path connecting it to $t$ in $N_r$.
The capacity of the cut $(K,V(N)\setminus K)$ in the original graph $N$ is the same as in $N_r$, so it is at most $1$; since $B$ has a path to $t$ in $N$, it is exactly $1$.
But $K\subseteq J\setminus\{r\}$, so this contradicts the choice of $J$.
\end{proofof}

\paragraph{The role of the Main Invariant.} The proof of \Cref{lem:alternative} crucially uses the freeability of every bin, that the Main Invariant guarantees: it ensures that every bin of $X$ can reach $B_0$, so that any vertex inside it can be exposed. This is why we maintain the Main Invariant at all times. The alternative of restoring it only when it is needed, by purging a maximum-cardinality set of bins whose Hall surplus is $0$, as in the additional purging, is problematic: unlike the purging that follows a gain, such a purging operation cannot be charged to a gain, and we do not have a good way to bound the total number of vertices that it may move into the reserve.

\paragraph{Updating the graph $H$, the matching $M_H$, and preservation of the Main Invariant.}
Recall that the items of $A$ are matched by $M_H$ to the bins of $X\setminus \set{B_0}$, and that $B_0$ is either free, or it is matched by $M_H$ to an item $y_0\not\in A$; we establish which of the two is the case by querying the matching oracle at $B_0$.

We replace the bins of $X$ with the new bin $B^*$, and remove the items of $A$ from $I$. The graph $H$ changes according to its definition: the vertices corresponding to $X\cup A$ are replaced by the supernode $B^*$, whose incident edges represent all edges of $G$ connecting some vertex of $B^*$ to a remaining item. In particular, an edge joining an item of $A$ to a remaining item now becomes a bin--item edge, even though it was not present in the old graph $H$. All other edges of $H$ remain unchanged. In order to update the matching $M_H$, we delete the edges incident to the items of $A$ and, if $B_0$ is not free, replace the edge $(B_0,y_0)$ with the edge $(B^*,y_0)$. The resulting matching covers all items of the new graph $H$.

Consolidation preserves the number of free bins: $B^*$ is free if and only if $B_0$ was free, and the status of every bin outside $X$ is unchanged. Therefore, the deficit of the represented matching $M^*$, and hence its cardinality, remains unchanged.

 We now prove that the consolidation preserves the Main Invariant. By Claim~\ref{clm:flow-cuts}, it is enough to show that every bin is freeable after the consolidation. The new graph $N$ can be obtained from the original graph $N$ by contracting the set $X\cup A$ of its vertices into a single vertex $B^*$ and possibly inserting some edges. Therefore, for every bin $\hat B$ of the original graph $N$, the path connecting $\hat B$ to $t$ in that graph gives a path in the new graph $N$, that connects $\hat B$ to $t$ if $\hat B\not\in X$, and connects $B^*$ to $t$ otherwise.

\subsubsection{Summary of the Bin-Bin Action}
\label{subsubsec: bin-bin summary}

We now summarize the bin-bin action, that is performed for a bin-bin edge $(u,u')$, with $u\in B$ and $u'\in B'$, when the Main Invariant holds. We start by executing $\procpc$ for the bins $B$ and $B'$.

\begin{itemize}
	\item If the procedure establishes that $B$ and $B'$ are simultaneously freeable, then we perform the gain-and-purge, as described in Section~\ref{subsubsec: gain and purge}, purging the vertices of $B\cup B'$ into the reserve. In the inefficient algorithm, if the Main Invariant does not hold after that, then we also perform the additional purging. In the final efficient algorithm, if \eqref{eq:gain-target} holds after the gain-and-purge, we return $M^*$. Otherwise, we perform the ledger-fixing updates, which may lead to further purging.

	\item Otherwise, the procedure returns a cut $(J,J')$ in $N$, and we perform the consolidation, as described in Sections~\ref{subsubsec:consolidation} and \ref{subsubsec: bin data structures}: we construct the data structure $\DS(B^*)$ of the new bin $B^*$, and we update the graph $H$. If $M_H$ is maintained explicitly, we also
update $M_H$ as described above. Otherwise, the algorithm implementing
the matching oracle for $M_H$, described in \Cref{subsec:matching-oracle}, performs this update.
\end{itemize}

Recall that the consolidation preserves the Main Invariant, and so does the gain-and-purge, provided that it is followed by the additional purging whenever the Main Invariant does not hold after it.

\subsection{The Bin-Reserve Action}
\label{subsec: bin-reserve}

Assume that the algorithm discovers a boundary edge: that is, an edge $(v,y)\in E(G)$ with $v\in S$ and $y\in R$. Let $B\in \mathcal{B}$ be the bin that contains $v$, and let $(y,z)$ be the edge of $M^R$ that is incident to $y$. A \emph{bin-reserve action via the boundary edge $(v,y)$} is performed as follows. We delete the vertices $y$ and $z$ from $R$, and we delete the edge $(y,z)$ from $M^R$, so $M^R$ remains a perfect matching over $R$. We then add $y$ to $I$, and we add a new singleton bin $B'=\{z\}$, together with its data structure, to $\mathcal{B}$; note that $B'$ is a valid bin, since the empty set of edges is a $z$-deficient $B'$-matching. Lastly, we set $e_y=(y,z)$ so that item $y$ is matched to the new bin $B'$.

Graph $H$ is updated according to its definition: it now contains the vertex $y$ and the supernode $B'$, together with their incident edges. In particular, $H$ now contains the edge $(y,B')$, that corresponds to the edge $(y,z)$ and lies in $M_H$, and the edge $(y,B)$, that corresponds to the edge $(v,y)$ and does not lie in $M_H$. If $M_H$ is maintained implicitly, the algorithm implementing the
matching oracle for $M_H$ updates $M_H$ by inserting the edge
$(y,B')$ corresponding to $(y,z)$. Note that the represented matching $M^*$ does not change: the edge $(y,z)$ is deleted from $M^R$ and becomes the edge $e_y$ of the new item $y$, and $M^{B'}=\emptyset$. We also refer to this action as \emph{peeling from the reserve via the edge $(v,y)$}, or as a \emph{peeling operation}, and we sometimes say that we peel $y$ and $z$, and that the edge $(v,y)$ is \emph{responsible} for this peeling operation.

\begin{lemma}\label{lem: bin-reserve}
	If the Main Invariant holds before a peeling operation, then it also holds after the action.
\end{lemma}

\begin{proof}
	From Claim~\ref{clm:flow-cuts}, it is enough to show that, after the peeling operation, every bin is freeable. The operation does not change the edge $e_u$ of any item $u\in I\setminus\{y\}$, and, since the new bin $B'$ is not free, it does not change the set $F$ of free bins. Therefore, the new graph $N$ can be obtained from the old graph $N$ by adding the vertices $y$ and $B'$, and some edges that are incident to these two vertices. Since the Main Invariant held before the operation, from Claim~\ref{clm:flow-cuts}, every bin that existed at that time had a directed path connecting it to $t$ in the old graph $N$, and this path remains in the new graph $N$.
	
	Consider now the new bin $B'$. The new graph $N$ contains the edge $(B',y)$, since the corresponding edge of $H$ lies in $M_H$, and it contains the edge $(y,B)$, since the corresponding edge of $H$ does not lie in $M_H$. By combining these two edges with the path that connected $B$ to $t$ before the operation, we obtain a path connecting $B'$ to $t$.
\end{proof}

Intuitively, the bin-reserve action is based on the observation that the vertex $z$ is freeable even before the action. Indeed, since $v\in S$ is freeable, there is a matching of cardinality $|M^*|$ in which $v$ is exposed. This matching is obtained from $M^*$ by reassigning some items and modifying the matchings inside some bins, so it contains all edges of $M^R$, including the edge $(y,z)$; replacing the edge $(y,z)$ with the edge $(v,y)$ in it gives a matching of the same cardinality in which $z$ is exposed. Although the peeling operation does not change the represented matching, it adds a new vertex to $S$, and so it may allow the algorithm to perform additional bin-bin actions.

In the final efficient algorithm, peeling will only be allowed via some of the boundary edges, that we call \emph{permitted}, but the algorithm will guarantee that, if $\deficit(M)\geq\Delta$, then, as long as the gain target in \eqref{eq:gain-target} has not been reached and there is no bin-bin edge, some boundary edge can be made permitted.

\subsection{Data Structure $\DS(B)$ Associated with a Bin $B$}
\label{subsubsec: bin data structures}

Recall that, for every bin $B\in \mathcal{B}$, the algorithm maintains a data structure $\DS(B)$ that, given a vertex $r\in B$, computes an $r$-deficient $B$-matching in time $\tilde O(|B|)$. We now describe this data structure, and complete the description of the consolidation action. We call a bin that consists of a single vertex a \emph{singleton bin}. We will ensure that every bin that the algorithm creates is either a singleton bin, or it is created by a consolidation action.

\paragraph{The data structure $\DS(B)$.}
The data structure $\DS(B)$ for a bin $B\in \bset$ stores the cardinality of the bin. If the bin is a singleton bin $\{r\}$, then it additionally stores the vertex $r$. Consider now a bin $B^*$ that is created by a consolidation action. We use the notation from Section~\ref{subsubsec:consolidation}, where all objects are considered just before the consolidation: $X$ is the set of bins and $A=\mathcal{A}(X)$ is the set of items captured by $X$; $J=X\cup A$; $M_0\subseteq M_H$ is the set of matching edges connecting the bins of $X$ to the items of $A$; $B_0$ is the unique bin of $X$ that is unmatched by $M_0$; and $(u,u')$ is the edge of $G$ for which the bin-bin action is performed, where $u\in B$, $u'\in B'$, and $B,B'\in X$. The data structure of $B^*$ additionally stores:

\begin{itemize}
	\item the set $A$ of items;
	\item a pointer to the data structure $\DS(\hat B)$ for every bin $\hat B\in X$, where one bin of $X$ of largest cardinality, that we denote by $B_{\max}$, is marked;
	\item the graph $N[J]$ and the bin $B_0$, where, for every edge of $N[J]$, we also store the corresponding edge of $G$; and
	\item the bins $B$, $B'$ and the edge $(u,u')$.
\end{itemize}

Note that, from the definition of the graph $N$, the edges of $M_0$ are exactly the edges of $N[J]$ that are directed from bins to items. The data structure of a bin is never modified after it is created.

For every bin $\hat B$ that is not a singleton bin, we denote by $X_{\hat B}$ and $A_{\hat B}$ the sets $X$ and $A$ from its data structure, and by $\hat B_{\max}$ the corresponding bin $B_{\max}$. We refer to the bins of $X_{\hat B}$ as the \emph{child bins} of $\hat B$. The bin $\hat B$ is the disjoint union of the set $A_{\hat B}$ and of its child bins; moreover, $|A_{\hat B}|=|X_{\hat B}|-1$, and, since $X_{\hat B}$ contains the two distinct bins $B$ and $B'$, $|X_{\hat B}|\geq 2$ holds.

We associate, with every bin $B^*$, a rooted tree $T_{B^*}$, whose nodes are bins. If $B^*$ is a singleton bin, then $T_{B^*}$ consists of a single node $B^*$. Otherwise, the root of $T_{B^*}$ is $B^*$, and the subtrees rooted at the children of the root are the trees $T_{\hat B}$ of the child bins $\hat B$ of $B^*$. Note that the leaves of $T_{B^*}$ are singleton bins, and that every non-leaf node of $T_{B^*}$ has at least two children.

\begin{claim}\label{claim: bin tree}
	For every bin $B^*$, the tree $T_{B^*}$ has $O(|B^*|)$ nodes, and the total size of the data structures of all bins in $T_{B^*}$ is $O(|B^*|)$. Moreover, the list of all vertices of $B^*$ can be computed in time $O(|B^*|)$.
\end{claim}

\begin{proof}
	It is easy to verify that every vertex of $B^*$ lies in exactly one of the following sets: the singleton bins that serve as the leaves of $T_{B^*}$, and the sets $A_{\hat B}$ of the non-leaf nodes $\hat B$ of $T_{B^*}$. Therefore, $T_{B^*}$ has at most $|B^*|$ leaves. Since every non-leaf node of $T_{B^*}$ has at least two children, $T_{B^*}$ has at most $2|B^*|$ nodes.
	
	Consider now a non-leaf node $\hat B$ of $T_{B^*}$. The graph that is stored in its data structure has $|X_{\hat B}|+|A_{\hat B}|\leq 2|X_{\hat B}|$ vertices, and, since every item is incident to at most $3$ edges of $H$, it has at most $3|A_{\hat B}|$ edges. Therefore, the size of the data structure of $\hat B$, excluding the data structures of its child bins, is $O(|X_{\hat B}|)$. Since every node of $T_{B^*}$ is a child bin of at most one node, $\sum_{\hat B}|X_{\hat B}|$, where the sum is over all non-leaf nodes $\hat B$ of $T_{B^*}$, is at most the number of nodes of $T_{B^*}$. We conclude that the total size of the data structures of all bins in $T_{B^*}$ is $O(|B^*|)$.
	
	Lastly, in order to compute the list of all vertices of $B^*$, we traverse the tree $T_{B^*}$, and we list the vertex that is stored at every leaf, and the items of $A_{\hat B}$ for every non-leaf node $\hat B$.
\end{proof}

\paragraph{Completing the consolidation action.}
Consider a consolidation action, in which a set $X$ of bins and the set $A=\mathcal{A}(X)$ of items are consolidated into a new bin $B^*$, given the cut $(J,J')$ from Section~\ref{subsubsec:consolidation}, so $X=J\cap \mathcal{B}$ and $A=J\cap I$. We start by constructing the data structure of $B^*$. In order to construct the graph $N[J]$, we inspect, for every item $y\in A$, the at most $3$ edges of $H$ that are incident to $y$; since $y\in \mathcal{A}(X)$, they all connect $y$ to bins of $X$. We query the matching oracle for $M_H$ at $y$, and, in $N[J]$, we direct the returned edge towards $y$ and every other edge
incident to $y$ towards its bin endpoint. The bin $B_0$ is the unique bin of $X$ that is not matched by $M_H$ to an item of $A$. Lastly, we compute $|B^*|=|A|+\sum_{\hat B\in X}|\hat B|$ and the bin $B_{\max}$ by inspecting the cardinalities that are stored in the data structures of the bins of $X$. Since $|A|=|X|-1$, constructing the data structure of $B^*$ takes time $\tilde O(|X|)$.

We now update the graph $H$. We let the vertex of $H$ that represented $B_{\max}$ represent the new bin $B^*$. For every bin $\hat B\in X\setminus\{B_{\max}\}$, we compute the list of its vertices using Claim~\ref{claim: bin tree}. Together with the items of $A$, these are precisely the vertices of $B^*\setminus B_{\max}$. For each such vertex, we record that it now lies in $B^*$ and inspect its incident edges in $G$ to update $H$. This suffices since every edge of $H$ joining $B_{\max}$ to an item outside $A$ already has the correct endpoints. Since $G$ has maximum degree three, updating $H$ takes time $\tilde O(|B^*\setminus B_{\max}|)$. If $M_H$ is maintained explicitly, we also update it, as described in Section~\ref{subsubsec:consolidation}, in time $\tilde O(|B^*\setminus B_{\max}|)$.

\paragraph{Computing a deficient matching.}
We now describe a recursive algorithm, that, given a bin $B^*$ and a vertex $r\in B^*$, computes an $r$-deficient $B^*$-matching $\hat M$, by starting with $\hat M=\emptyset$ and gradually adding edges to it. 

If $B^*$ is a singleton bin, then the algorithm terminates with $\hat M=\emptyset$. Assume now that $B^*$ was created by a consolidation action, and let $X$, $A$, $J$, $M_0$, $B_0$, $B$, $B'$, $(u,u')$ and $B_{\max}$ be as in the data structure of $B^*$. Recall that every item of $A$ is matched by $M_0$, and that $B_0$ is the only bin of $X$ that is unmatched by $M_0$. The algorithm does not modify the data structure of $B^*$: it works with a copy of the graph $N[J]$, that can be computed in time $O(|X|)$.

We start by establishing whether $r\in A$, and, if this is not the case, we identify the bin of $X$ that contains $r$. In order to do so, we inspect all items of $A$, and then, for every bin $\hat B\in X\setminus\{B_{\max}\}$, we compute the list of all vertices of $\hat B$ using Claim~\ref{claim: bin tree}. If $r$ is not found, then it must lie in $B_{\max}$. We then consider the same two cases as in the proof of Lemma~\ref{lem:alternative}.

\emph{Case 1: $r$ lies in a bin $\hat B\in X$.} We compute a directed path in $N[J]$ connecting $\hat B$ to $B_0$; such a path must exist, as shown in the proof of Lemma~\ref{lem:alternative}. By reassigning items along this path, we modify $M_0$, so that all items of $A$ remain matched, and $\hat B$ becomes the only unmatched bin of $X$. We apply the algorithm recursively to bin $\hat B$ and vertex $r$.

\emph{Case 2: $r$ is an item of $A$.} Let $B_1$ be the bin to which $r$ is assigned by $M_0$, and let $N'=N[J\setminus\{r\}]$. From Claim~\ref{claim: free BB'}, there are two vertex-disjoint directed paths in $N'$, connecting the bins $B,B'$ to the bins $\{B_0,B_1\}$. In order to compute such paths, we add to $N'$ a source $s$ with the edges $(s,B)$ and $(s,B')$, and a sink $t$ with the edges $(B_0,t)$ and $(B_1,t)$, and we perform two iterations of the Ford-Fulkerson algorithm in the resulting graph, in time $O(|X|)$. We obtain two edge-disjoint paths connecting $s$ to $t$. Since every bin has exactly one outgoing edge and every item has exactly one incoming edge in this graph, these two paths share no vertices other than $s$ and $t$, so deleting $s$ and $t$ from them gives the desired two paths in $N'$. We delete $r$ and its matching edge, and then reassign the items along the two paths. This modifies $M_0$, so that all items of $A\setminus\{r\}$ remain matched, and $B$ and $B'$ become the only unmatched bins of $X$. We select the edge $(u,u')$, and we apply the algorithm recursively to bin $B$ and vertex $u$, and to bin $B'$ and vertex $u'$.

In both cases, we then consider every bin $\hat B'\in X$ that is matched by the new matching $M_0$. Let $y$ be the item assigned to $\hat B'$, and let $(y,z)$ be the corresponding edge of $G$, where $z\in \hat B'$. We select the edge $(y,z)$, and we apply the algorithm recursively to bin $\hat B'$ and vertex $z$.

\begin{claim}\label{claim: deficient matching}
	Given a bin $B^*$ and a vertex $r\in B^*$, the above algorithm computes an $r$-deficient $B^*$-matching, in time $\tilde O(|B^*|)$.
\end{claim}

\begin{proof}
	The correctness of the algorithm follows by induction on $|B^*|$. If $B^*$ is a singleton bin, the claim is immediate. Otherwise, in each of the two cases, the edges that the algorithm selects, together with the deficient matchings that the recursive calls compute inside the bins of $X$, are exactly the edges of the $r$-deficient $B^*$-matching constructed in the proof of Lemma~\ref{lem:alternative}.
	
	We now bound the running time. The algorithm is applied exactly once to every node of $T_{B^*}$. When it is applied to a singleton bin, it takes $O(1)$ time. Consider now a non-leaf node $\hat B$ of $T_{B^*}$. From Claim~\ref{claim: bin tree}, the time required to establish whether the given vertex lies in $A_{\hat B}$, and, if this is not the case, to identify the child bin of $\hat B$ that contains it, is $O(|\hat B\setminus \hat B_{\max}|)$. Since the graph that is stored in the data structure of $\hat B$ has $O(|X_{\hat B}|)$ vertices and edges, the remaining time that the algorithm spends on $\hat B$, excluding the recursive calls, is $O(|X_{\hat B}|)$. From Claim~\ref{claim: bin tree}, $T_{B^*}$ has $O(|B^*|)$ nodes, and, since every node of $T_{B^*}$ is a child bin of at most one node, the sum of the values $|X_{\hat B}|$ over all non-leaf nodes $\hat B$ of $T_{B^*}$ is also $O(|B^*|)$. Therefore, the total running time of the algorithm is:
	\[O(|B^*|)+O\Big(\sum_{\hat B}|\hat B\setminus \hat B_{\max}|\Big),\]
	where the sum is over all non-leaf nodes $\hat B$ of $T_{B^*}$.
	
	Consider now a vertex $v\in B^*$, and let $\mathcal{C}_v$ be the collection of all non-leaf nodes $\hat B$ of $T_{B^*}$ with $v\in \hat B\setminus \hat B_{\max}$. It is now enough to show that $|\mathcal{C}_v|\leq 1+\log |B^*|$, since then $\sum_{\hat B}|\hat B\setminus \hat B_{\max}|=\sum_{v\in B^*}|\mathcal{C}_v|\leq O(|B^*|\log |B^*|)$. Consider any two distinct bins $\hat B,\hat B'\in \mathcal{C}_v$. Since both bins contain $v$, one of them is a descendant of the other in $T_{B^*}$; assume that $\hat B'$ is a descendant of $\hat B$. Then $\hat B'$ is contained in a child bin $\hat B''$ of $\hat B$ that contains $v$, so $\hat B''\neq \hat B_{\max}$. Since $\hat B''$ and $\hat B_{\max}$ are disjoint subsets of $\hat B$ and $|\hat B''|\leq |\hat B_{\max}|$, we get that $|\hat B'|\leq |\hat B''|\leq |\hat B|/2$. Therefore, if we order the bins of $\mathcal{C}_v$ in the decreasing order of their cardinalities, then the cardinality of every bin is at most half the cardinality of the preceding bin. Since the cardinality of every bin of $\mathcal{C}_v$ is between $1$ and $|B^*|$, we get that $|\mathcal{C}_v|\leq 1+\log |B^*|$.
\end{proof}

\subsection{Running Time of the Bin-Bin Action}
\label{subsec: bin-bin time}

We now analyze the running time of the bin-bin action, excluding the running time of $\procpc$, in terms of a parameter $q$. If the bin-bin action results in a consolidation, then $q=|B^*\setminus B_{\max}|$, where $B^*$ is the newly created bin and $B_{\max}$ is a bin of largest cardinality among the bins that are consolidated. Otherwise, $q$ is the total number of vertices that are purged into the reserve by the gain-and-purge, including the additional purging, if it is performed.

\begin{claim}\label{claim: bin-bin time}
	The running time of the bin-bin action, excluding the time required to execute $\procpc$, and the time required to compute the set of bins that the additional purging uses in case gain-and-purge is executed, is $\tilde O(q)$.
If $M_H$ is maintained implicitly, this bound includes the time spent
querying the matching oracle for $M_H$. We account for the time spent
updating the oracle when we describe its implementation.
\end{claim}

\begin{proof}
	Assume first that the bin-bin action results in a consolidation, in which a set $X$ of bins and the set $A=\aset(X)$ of items are consolidated into a new bin $B^*$. From the analysis in Section~\ref{subsubsec: bin data structures}, constructing $\DS(B^*)$ takes time $\tilde O(|X|)$, and the additional updates to $H$ and $M_H$ take time $\tilde O(|B^*\setminus B_{\max}|)$. Since $|X|\geq 2$ and all $|X|-1$ items of $A$ lie in $B^*\setminus B_{\max}$, the total running time is $\tilde O(q)$ in this case.

	Assume now that the bin-bin action results in a gain-and-purge. From Claim~\ref{claim: deficient matching}, the $u$-deficient $B$-matching and the $u'$-deficient $B'$-matching can be computed in time $\tilde O(|B|+|B'|)$. Moving the vertices of $B\cup B'$ into the reserve, and deleting the bins $B$ and $B'$ from $H$, together with their incident edges, takes time $O(|B|+|B'|)$, since the maximum vertex degree in $G$ is at most $3$. Lastly, if the additional purging is performed, and we are given the set $X$ of bins that are purged, then, for every bin $\hat B\in X$, we compute the item that is matched to $\hat B$ by $M_H$ and the corresponding deficient $\hat B$-matching, in time $\tilde O(|\hat B|)$, and we delete $\hat B$ and its matched item from $H$, together with their incident edges, in time $O(|\hat B|)$. Since all vertices of $B\cup B'$ and of the bins of $X$ are purged, the total running time is $\tilde O(q)$.
\end{proof}

\section{A Correct but Inefficient Algorithm}
\label{sec: inefficient}

In this section we present an algorithm that only uses the combinatorial data structure from Section~\ref{sec: combinatorial DS} and the bin-bin and bin-reserve actions from Section~\ref{sec: actions}. Run to completion, the algorithm computes a maximum matching in $G$, but it is much slower than Theorem~\ref{thm: main technical} requires. We use this algorithm in order to provide intuition for the final efficient algorithm, and to motivate the ledger data structure. Recall that, throughout this algorithm, $D=\emptyset$ holds, so $(S,I,R)$ is always a partition of $V(G)$.

\subsection{The Algorithm}

\paragraph{Initialization.}
Recall that we are given a matching $M$ in $G$. For every vertex $v$ that is exposed in $M$, we add a singleton bin $\{v\}$, together with its data structure, to $\mathcal{B}$. All remaining vertices of $G$ are added to the reserve $R$, and we set $M^R=M$ and $I=\emptyset$, so that $M^*=M$ holds. Since there are no items, for every non-empty set $X$ of bins, $h(X)=|X|\geq 1$, so the Main Invariant holds.

\paragraph{The algorithm.}
The algorithm consists of iterations. In every iteration, we execute the first of the following three steps that can be executed.

\begin{enumerate}
	\item If there is a bin-bin edge $(u,u')$, then we perform a bin-bin action for this edge. If this action is a gain-and-purge, and the Main Invariant does not hold after it, then we also perform the additional purging.
	\item If there is a boundary edge $(v,y)$, with $v\in S$ and $y\in R$, then we perform a bin-reserve action via this edge.
	\item Otherwise, the algorithm terminates, and returns the represented matching $M^*$.
\end{enumerate}

Recall that each of the following procedures preserves the Main Invariant: a consolidation; a bin-reserve action; and a gain-and-purge that is followed by the additional purging whenever the Main Invariant does not hold after it. Therefore, the Main Invariant holds at the beginning of every iteration. The algorithm uses the simple implementation of $\procpc$ from Section~\ref{subsubsec: procedure}, whose running time is $O(n)$.

\paragraph{Implementing additional purging.}
It remains to show how to compute the set of bins that the additional purging uses, that is, a maximum-cardinality set $X$ of bins with $h(X)=0$. The following claim, that does not require that the Main Invariant holds, shows that this is exactly the set of all bins that are not freeable.

\begin{claim}\label{claim: non-freeable bins}
	Let $X\subseteq \mathcal{B}$ be the set of all bins that are not freeable. If $X\neq \emptyset$, then $h(X)=0$, and every set $X'\subseteq \mathcal{B}$ of bins with $h(X')=0$ is contained in $X$.
\end{claim}

\begin{proof}
	Recall that a bin is freeable if and only if there is a directed path in $N$ connecting it to $t$. Let $J$ be the set of all vertices of $N$ from which there is no directed path to $t$ in $N$, and let $J'=V(N)\setminus J$. Then $(J,J')$ is a cut in $N$ with $t\in J'$, $\mathcal{B}\cap J=X$, and $E_N(J,J')=\emptyset$. Assume that $X\neq\emptyset$. From the first assertion of Claim~\ref{clm:flow-cuts}, $|E_N(J,J')|\geq h(X)$, so $h(X)\leq 0$. Recall that, since every item is matched by $M_H$, $h(X)\geq 0$ must hold, and so $h(X)=0$.
	
	Consider now a non-empty set $X'\subseteq \mathcal{B}$ of bins with $h(X')=0$. From the first assertion of Claim~\ref{clm:flow-cuts}, no edge of $N$ leaves the set $X'\cup \mathcal{A}(X')$. Since $t$ does not lie in this set, there is no directed path in $N$ connecting a vertex of this set to $t$, and so $X'\subseteq X$.
\end{proof}

After every gain-and-purge, we compute the set $X$ of all bins that are not freeable, by performing a single search that starts from $t$ and follows the edges of $N$ in the reverse direction; since $N$ has $O(n)$ vertices and edges, this takes $O(n)$ time. If $X=\emptyset$, then, from Claim~\ref{clm:flow-cuts}, the Main Invariant holds. Otherwise, from Claim~\ref{claim: non-freeable bins}, $X$ is the unique maximum-cardinality set of bins with $h(X)=0$, and we perform the additional purging using this set.
\subsection{Analysis}

\begin{theorem}\label{thm: inefficient}
	The algorithm terminates after $O(n^2)$ iterations, and the matching $M^*$ that it returns is a maximum matching in $G$.
\end{theorem}

\begin{proof}
	\emph{Number of iterations.} Recall that every gain-and-purge increases $|M^*|$ by $1$, while the additional purging, the consolidation, and the bin-reserve action do not change $|M^*|$. Therefore, a gain-and-purge is performed in at most $n/2$ iterations. Every other iteration, except for the one in which the algorithm terminates, performs either a consolidation or a bin-reserve action. In order to bound the number of such iterations, consider the quantity $|R|+|\mathcal{B}|$. Since the bins are non-empty, disjoint from each other, and disjoint from $R$, this quantity always lies between $0$ and $n$. A bin-reserve action deletes two vertices from $R$ and adds one bin to $\mathcal{B}$, while a consolidation does not change $R$, and replaces at least two bins with a single bin; in either case, the quantity decreases by at least $1$. Therefore, at most $n$ consecutive iterations may perform a consolidation or a bin-reserve action, and, since a gain-and-purge is performed in at most $n/2$ iterations, the total number of iterations is $O(n^2)$.
	
	\emph{$M^*$ is a maximum matching.} Consider the data structure when the algorithm terminates. Since neither of the first two steps can be executed, $G$ contains no bin-bin edges and no boundary edges. Since $D=\emptyset$, every edge of $G$ that connects a vertex of a bin to a vertex outside this bin must connect it to an item. Recall from Section~\ref{sec: combinatorial DS} that the number of vertices that are exposed in $M^*$ is $|\mathcal{B}|-|I|+|D|=|\mathcal{B}|-|I|$. It is therefore enough to show that every matching in $G$ leaves at least $|\mathcal{B}|-|I|$ vertices of $G$ exposed. Let $\hat M$ be any matching in $G$, and consider a bin $\hat B$, such that every vertex of $\hat B$ is matched by $\hat M$. Since $|\hat B|$ is odd, some edge of $\hat M$ connects a vertex of $\hat B$ to a vertex outside $\hat B$, that must be an item. Since $\hat M$ is a matching and the bins are disjoint, distinct bins are matched in this way to distinct items, so there are at most $|I|$ such bins. Each of the remaining bins, whose number is at least $|\mathcal{B}|-|I|$, contains a vertex that is exposed in $\hat M$, so at least $|\mathcal{B}|-|I|$ vertices of $G$ are exposed in $\hat M$.
\end{proof}

For the guarantee of Theorem~\ref{thm: main technical}, we return $M^*$ as soon as \eqref{eq:gain-target} holds, or once the algorithm terminates, in which case $M^*$ is a maximum matching. A bin-bin edge or a boundary edge, if one exists, can be found in time $O(n)$, by inspecting all edges of $G$. A bin-reserve action takes $O(1)$ time, since the maximum vertex degree in $G$ is at most $3$, and, from the above discussion and from \Cref{claim: bin-bin time}, a bin-bin action, including the additional purging, takes time $\tilde O(n)$. Therefore, every iteration can be executed in time $\tilde O(n)$, and the total running time of the algorithm is $\tilde O(n^3)$. More importantly, the above analysis only shows that the algorithm performs $O(n)$ iterations between consecutive gain-and-purge actions, so it may spend $\tilde O(n^2)$ time per augmentation of $M^*$, whereas our goal is to spend at most $\beta\cdot n^{o(1)}$ time per augmentation.

\paragraph{A side note: connection to the algorithm of Edmonds.}
(This part only provides context and intuition, and is not required for understanding the paper.) The above algorithm follows the same high-level approach as the algorithm of Edmonds~\cite{Edm65b}, a standard variant of which we now describe. It maintains a matching $\hat M$, a collection of disjoint blossoms that are contracted, and a forest in the contracted graph. Blossoms are defined recursively: a blossom found in the current contracted graph may contain vertices representing previously contracted blossoms, and contracting it creates a new supernode representing all original vertices in those blossoms and the other vertices of the new blossom. The roots of the forest trees are all vertices that are exposed in $\hat M$, and every path in the forest that starts at a tree root is an alternating path. We say that a vertex of the forest is \emph{even} or \emph{odd}, according to the parity of its distance from the root of its tree; a contracted blossom is always an even vertex. In every step, the algorithm considers an edge $e$ that connects an even vertex $a$ to another vertex $a'$. If $a'$ does not lie in the forest, then $a'$ and the vertex that is matched to it by $\hat M$ are added to the forest. If $a'$ is an even vertex of another tree, then the edge $e$, together with the paths connecting $a$ and $a'$ to the roots of their trees, forms an augmenting path. If $a'$ is an even vertex of the same tree as $a$, then the edge $e$ and the path connecting $a$ to $a'$ in the tree form a blossom, that is contracted. Lastly, if $a'$ is an odd vertex, then the edge $e$ is ignored.

In our algorithm, the bins correspond to the even vertices, the free bins correspond to the roots, the items correspond to the odd vertices, and the reserve contains the matched vertices that do not lie in the forest. The bin-reserve action corresponds to adding two new vertices to the forest, and the consolidation corresponds to contracting a blossom. The gain-and-purge, together with the additional purging that may follow it, corresponds to an augmentation and to the update of the data structure after it: the additional purging moves the vertices of the bins that are no longer freeable, together with their matched items, into the reserve, while all other bins and items remain. The main difference is that our algorithm does not maintain a forest: the graph $H$ contains all edges of $G$ that connect items to bins, and all these edges are used in order to decide whether two bins are simultaneously freeable. As a result, a consolidation need not correspond to contracting a single odd cycle in the current contracted graph.

\section{The Ledger}
\label{sec: ledger definition}
The algorithm from Section~\ref{sec: inefficient} is inefficient, for two main reasons. First, in the bin-bin action, it is possible that the two bins are simultaneously freeable, but freeing them requires long alternating paths in $H$. Moreover, computing these paths, or the cut that the consolidation uses, may require examining the entire graph $N$, so a single bin-bin action can take $\Omega(n)$ time. Second, a single gain-and-purge may move an arbitrarily large number of vertices into the reserve, and, as observed in Section~\ref{subsubsec: gain and purge}, this sets the algorithm back, since these vertices may later be peeled from the reserve again.

In this section we introduce the \emph{ledger}, the main tool that we use in order to overcome both difficulties. We define the ledger and establish its main properties in Section~\ref{subsec:ledger-uses}, and we use it in Section~\ref{subsec: efficient bin-bin} in order to implement the bin-bin action efficiently. Maintaining the ledger is the main technical challenge, and it is the subject of Section~\ref{sec:ledger-maintenance}.

Recall that the weight of a bin $B$ is $w_B=\frac{|B|+1}{2}$, so it is roughly proportional to the number of vertices in the bin. For a subset $X$ of bins, we denote
$w(X)=\sum_{B\in X}w_B$.

The main idea is to ensure that the graph $N$ has the following \emph{expansion property}. Recall that every non-free bin $B\in \bset$ has exactly one edge leaving it in $N$, that connects it to an item $u$ that is matched to it by $M_H$. Therefore, every path of length $2$ in $N$ that starts at $B$ leads, via the item $u$, to another bin. We require that, for every subset $X$ of non-free bins, if $X'$ consists of $X$ together with all bins that can be reached from a bin of $X$ by a path of length $2$ in $N$, then $w(X')\geq (1+1/\beta)w(X)$. Intuitively, this property ensures that short alternating paths exist: the total weight of the bins that can be reached from a non-free bin by paths of length at most $2j$ in $N$ grows by a factor of at least $(1+1/\beta)$ with every increase of $j$, until a free bin is reached; since the total weight of all bins is at most $n$, this happens for some $j\leq O(\beta\log n)$.

\subsection{The Ledger and Its Uses}\label{subsec:ledger-uses}
One of the main purposes of the ledger is to maintain a \emph{witness} for the expansion property described above.  For a vertex $v$ of $H$, denote by $\delta_H(v)$ the set of edges of $H$ incident to $v$.

\paragraph{Ledger definition and related notions.}
 The ledger assigns, to every edge $e\in E(H)$, a nonnegative value $x_e$, that is an integral multiple of $1/\beta$, such that the following property holds:

\begin{properties}{L}
	\item \label{ledger: inc to items} For every item $u\in I$, $\sum_{e\in \delta_H(u)}x_e=1$.

\end{properties}

If, for an edge $e=(u,B)\in E(H)$ with $u\in I$, $x_e>0$, we will sometimes say that $u$ sends $x_e$ flow units to $B$ via the edge.

Consider now a bin $B\in \bset$. We define the \emph{load of $B$} to be $\load(B)=\sum_{e\in \delta_H(B)}x_e$. If $\load(B)\leq 1$ holds for every bin $B$, then we can think of the ledger as defining a fractional matching in graph $H$, in which every item is completely matched. However, in order to ensure the desired expansion property, we will require that $\load(B)$ is significantly smaller than $1$. Specifically, we denote $\gap(B)=1-\load(B)$, and we require that the following property holds:

\begin{properties}[1]{L}
	\item \label{ledger: inc to bins strong} for every bin $B\in \bset$, $\gap(B)\geq w_B/\beta$.
	\end{properties}

Intuitively, the larger the bin, the bigger its gap is required to be.
For now, whenever we say a \emph{valid ledger}, we mean a ledger with Properties  \ref{ledger: inc to items}  and \ref{ledger: inc to bins strong}. 
We start with the following simple observation regarding a ledger.

\begin{observation}\label{obs:ledger-degree-weight}
Consider a valid ledger $\set{x_e}_{e\in E(H)}$ for the current bin-item graph $H$. Then for every item $u\in I$, there are at least two and at most three distinct bins $B$ to which $u$ sends positive flow. Moreover, for every bin $B\in \bset$, $w_B\leq\beta$ holds.
\end{observation}
\begin{proof}
	Recall that every vertex has degree at most $3$ in $G$, so an item $u$ may be incident to at most $3$ edges in $H$. From Property~\ref{ledger: inc to items}, $u$ sends a positive amount of flow to at least one bin. Assume for contradiction that there is exactly one such bin $B$. Then $u$ sends $1$ flow unit to $B$, so $\load(B)\geq 1$ and $\gap(B)\leq 0$, contradicting Property~\ref{ledger: inc to bins strong}, as $w_B>0$ must hold. Therefore, there are at least two and at most three distinct bins $B$, such that $u$ sends a positive amount of flow to $B$.
	
	Consider now some bin $B$. Since $\load(B)\geq 0$, $\gap(B)\leq 1$, and, from Property~\ref{ledger: inc to bins strong}, $w_B\leq\gap(B)\cdot \beta \leq \beta$.
\end{proof}

The next claim summarizes a central property of a valid ledger.

\begin{claim}\label{claim: ledger}
	Suppose a valid ledger exists for the current bin-item graph $H$. Then for every subset $X\subseteq \bset$ of bins, $w(X)\leq \beta\cdot h(X)$ holds, so in particular, if $X$ is a tight set, then $w(X)\leq \beta$. 
\end{claim}
\begin{proof}
Every item $u\in \aset(X)$ sends its entire flow unit to the bins of $X$, since all edges in $\delta_H(u)$ connect $u$ to bins in $X$. Therefore:
\[
 |\items(X)|\leq \sum_{B\in X}\load(B)=\sum_{B\in X}(1-\gap(B))\leq \sum_{B\in X}(1-w_B/\beta)
 = |X|-w(X)/\beta.
\]
Rearranging gives $w(X)\leq\beta(|X|-|\aset(X)|)=\beta\cdot h(X)$. If $X$ is tight, then $h(X)=1$ so $w(X)\leq \beta$.
\end{proof}

Note that, since $w(X)\geq 1$ for every non-empty set $X\subseteq \bset$ of bins, and since $h(X)$ is an integer, \Cref{claim: ledger} implies that $h(X)\geq 1$ for every such set; in other words, whenever a valid ledger exists for the current bin-item graph $H$, the Main Invariant holds.

Recall that, as observed in Section~\ref{subsubsec: gain and purge}, if a gain-and-purge operation purges the bins $B$ and $B'$, and the additional purging that follows it purges a set $X$ of bins, then $h(X\cup\set{B,B'})\leq 2$ held before the gain-and-purge operation. Therefore, if a valid ledger existed at that time, then, from \Cref{claim: ledger}, $w(X\cup\set{B,B'})\leq 2\beta$ held, and so the total number of vertices that may be purged as the result of a single gain-and-purge operation is $O(\beta)$. By \eqref{eq:gain-target}, there are at most $\floor{n/(4\beta)}$ gains. Thus the total number of vertices ever purged due to gain-and-purge operations is $O(n)$.

The following corollary of \Cref{claim: ledger} shows that a valid ledger indeed provides a witness for the expansion property of $N$ mentioned above.

\begin{corollary}\label{cor:ledger-expansion}
Suppose a valid ledger exists for the current bin-item graph. Let $X$ be a set of non-free bins, and let $X'$ consist of $X$ together with all bins  that can be reached from a bin of $X$ by a path of length $2$ in $N$. Then $w(X')\geq (1+1/\beta)w(X)$.
\end{corollary}

\begin{proof}
Let $A\subseteq I$ be the set of all items that are matched to the bins of $X$ by $M_H$. Since no bin of $X$ is free, $|A|=|X|$. From the definition of the graph $N$, for every item $u\in A$, every bin incident to $u$ in $H$ must lie in $X'$, so $A\subseteq \aset(X')$ must hold. Therefore:

\[h(X')=|X'|-|\aset(X')|\leq |X'|-|A|= |X'|-|X|=|X'\setminus X|.\] 

By applying \Cref{claim: ledger} to the set $X'$ of bins, we get that:
\[
 w(X)\leq w(X')\leq \beta\cdot h(X')\leq \beta\cdot |X'\setminus X|.
\]
Lastly, since the weight of every bin is at least $1$, $w(X'\setminus X)\geq |X'\setminus X|\geq w(X)/\beta$, and so $w(X')=w(X)+w(X'\setminus X)\geq (1+1/\beta)\cdot w(X)$.
\end{proof}

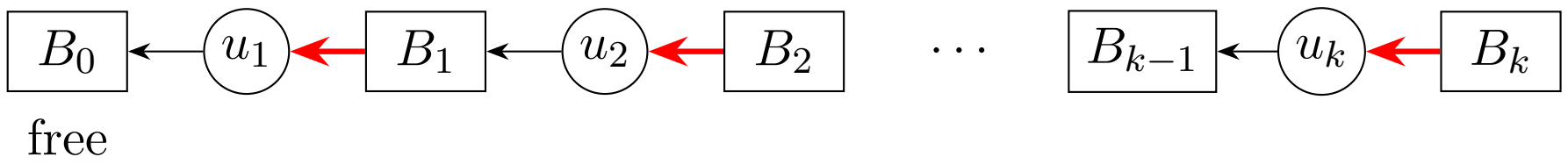
\begin{figure}[htbp]
\centering
\begin{tikzpicture}[x=1.35cm,y=1cm,>=Stealth,
  bin/.style={draw,rectangle,minimum width=9mm,minimum height=6mm},
  item/.style={draw,circle,inner sep=2pt}, match/.style={red,very thick,->}]
\node[bin] (b0) at (0,0) {$B_0$};
\node[item] (u1) at (1,0) {$u_1$}; \node[bin] (b1) at (2,0) {$B_1$};
\node[item] (u2) at (3,0) {$u_2$}; \node[bin] (b2) at (4,0) {$B_2$};
\node at (5,0) {$\cdots$}; \node[bin] (prev) at (6,0) {$B_{k-1}$};
\node[item] (uk) at (7,0) {$u_k$}; \node[bin] (bk) at (8,0) {$B_k$};
\draw[match] (b1)--(u1); \draw[->] (u1)--(b0);
\draw[match] (b2)--(u2); \draw[->] (u2)--(b1);
\draw[match] (bk)--(uk); \draw[->] (uk)--(prev);
\node[below=2pt of b0] {free};
\end{tikzpicture}
\caption{The chain after $k$ peeling operations. Red edges belong to $M_H$. From $B_i$ the two-edge path in $N$ leads to $B_{i-1}$, so the non-free bins together reach just one additional bin, $B_0$.}
\label{fig:peeling-chain}
\end{figure}

\paragraph{Peeling operations and the ledger.} Before we proceed, we would like to address one potential glaring issue. The purpose of the ledger is to ensure that the graph $N$ that is derived from the current bin-item graph has the expansion property summarized in Corollary \ref{cor:ledger-expansion}. However, following a sequence of peeling operations, this property may no longer hold. 
As an example, assume that the algorithm performs a peeling operation for an edge that connects the vertex of a free singleton bin $B_0$ to the reserve, creating a new item $u_1$ and a new singleton bin $B_1$. It then performs a peeling operation for an edge that connects the vertex of $B_1$ to the reserve, creating a new item $u_2$ and a new singleton bin $B_2$, and so on. Assume that, after $k>\beta$ such operations, for all $1\leq i\leq k$, the only neighbors of $u_i$ in $H$ are $B_{i-1}$ and $B_i$, and no other item is incident to the bins $B_0,\ldots,B_k$ in $H$; so these bins and the new items form a path in $H$, as shown in Figure~\ref{fig:peeling-chain}. Let $X=\set{B_0,\ldots,B_k}$. Then $\aset(X)=\set{u_1,\ldots,u_k}$, so $h(X)=1$, while $w(X)=k+1>\beta$; from \Cref{claim: ledger}, a valid ledger for this bin-item graph does not exist. Moreover, the expansion property does not hold for the set $\set{B_1,\ldots,B_k}$ of non-free bins: the only additional bin that can be reached from it by a path of length $2$ in $N$ is $B_0$, and $k+1<(1+1/\beta)\cdot k$. 

If a valid ledger for the current bin-item graph does not exist, then we will sometimes allow additional purging. However, in order to avoid an endless sequence of peeling and purging, and to bound the total number of vertices that are ever purged, we will restrict the peeling operations to \emph{permitted} ones, as described in Section~\ref{subsec: bin-reserve}. We ignore this issue for now, and discuss it in detail in Section~\ref{sec:ledger-maintenance}.

\paragraph{The forest $\fset$.} So far we only required that a valid ledger satisfies Properties \ref{ledger: inc to items} and \ref{ledger: inc to bins strong}. We now add an additional property:

\begin{properties}[2]{L}
	\item \label{ledger: forest} Let $\fset$ be a subgraph of $H$ that contains all vertices of $H$, and all edges $e\in E(H)$ with $x_e>0$. We allow $\fset$ to retain edges of value zero as well. We require that $\fset$ be a forest. The ledger maintains its trees, each rooted at a bin. The ledger supports the following operations, in worst-case time $\tilde O(1)$ each: 
	
	\begin{itemize}
		\item given a tree $T$ in the forest and a bin $B\in T$, re-root $T$ at $B$; and
		\item given a vertex $v$, compute the root of the tree that contains $v$, and, if $v$ is not the root, compute its parent and the edge joining it to its parent.
	\end{itemize}
\end{properties}

To see why Property~\ref{ledger: forest} can be enforced, consider a cycle of positive
edges. Since $H$ is bipartite, we can alternately subtract and add the same amount
around the cycle until some edge has value zero. This preserves the total flow sent by
every item and the load of every bin. Repeating this operation leaves a forest of
positive edges.

The data structure that maintains the forest $\fset$, and supports these operations, is described in Section~\ref{subsubsec: forest update step}.

From now on, whenever we say a \emph{valid ledger}, we mean a ledger with Properties~\ref{ledger: inc to items}, \ref{ledger: inc to bins strong} and~\ref{ledger: forest}.

\paragraph{The matching defined by the ledger.} Unlike the inefficient algorithm, the efficient algorithm does not maintain the matching $M_H$ in the bin-item graph explicitly. Instead, it is maintained implicitly: unless stated otherwise, whenever the ledger is valid, $M_H$ is the matching that is defined by the forest $\fset$ maintained by the ledger, as follows. Consider a tree $T\in \fset$, and recall that the root of $T$ is a bin. Consider now an item $u\in V(T)$. From \Cref{obs:ledger-degree-weight}, $u$ has at least two and at most three neighbors in $T$. Therefore, all leaves of $T$ are bins, and $u$ has either one or two child-vertices. Item $u$ then selects one edge of $T$ connecting it to its child-vertex; if $u$ has two child-vertices, then it selects the edge that appears first in some fixed ordering of the edges of $H$. We let $e_u$ be the edge of $G$ that corresponds to the selected edge. Since every bin has at most one parent, distinct items select edges that are incident to distinct bins, so the selected edges define a matching $M_H$ in $H$, in which every item is matched. Note that the root of every tree in $\fset$ is a free bin, and that every bin that is not a root is either free, or it is matched to its parent. When $M_H$ is defined by $\fset$ in this way, the matching oracle for
$M_H$ answers each query in $\tilde O(1)$ worst-case time using $O(1)$
forest operations; we describe its implementation in Section~\ref{subsubsec: forest update step}. Note also that, when a tree of $\fset$ is re-rooted, or when the ledger changes, the matching $M_H$ may change as well. Recall that the algorithm is allowed to replace $M_H$, at any time, with another matching in $H$, in which every item is matched.

We now show that a valid ledger allows us to perform the bin-bin action efficiently.

\subsection{Efficient Implementation of the Bin-Bin Action}
\label{subsec: efficient bin-bin}

The algorithm implementing the bin-bin action is described in Section~\ref{sec:bin-bin-action}, and it is summarized in Section~\ref{subsubsec: bin-bin summary}. The only part of this algorithm that we did not implement efficiently is $\procpc$. Recall that the procedure, given a pair $B,B'$ of distinct bins, must either establish that $B$ and $B'$ are simultaneously freeable, and modify the matching $M_H$ so that $B$ and $B'$ become free; or return a cut $(J,J')$ in $N$ with $B,B'\in J$, $t\in J'$, and $|E_N(J,J')|=1$, such that $|J|$ is minimized among all such cuts. In the latter case, the procedure may also modify $M_H$, and $N$ is the graph that corresponds to the matching $M_H$ at the end of the procedure. Recall also that we defined a parameter $q$: in case of consolidation, $q=|B^*\setminus B_{\max}|$, where $B^*$ is the newly created bin and $B_{\max}$ is a largest bin among those that are consolidated; in case of a gain-and-purge, $q$ is the total number of purged vertices. From \Cref{claim: bin-bin time}, the running time of the bin-bin action, excluding the running time of Procedure $\procpc$, is $\tilde O(q)$. The efficient algorithm does not perform the additional purging as part of the bin-bin action (further purging may only be performed by the subroutines that maintain the ledger, that are described in Section~\ref{sec:ledger-maintenance}); therefore, in case of a gain-and-purge, $q=|B|+|B'|$.

Assume now that the ledger is valid when the bin-bin action is performed, so, from \Cref{obs:ledger-degree-weight}, $|B|,|B'|\leq O(\beta)$.
We now describe an algorithm for implementing $\procpc$, that allows us to perform the bin-bin action in time $\tilde O(\beta)$ in case of a gain-and-purge, and in time $\tilde O(|B^*\setminus B_{\max}|)$ in case of a consolidation.

\subsubsection*{Implementation of $\procpc$}
 The algorithm for $\procpc$ uses the forest $\fset$ maintained by the
ledger and the matching oracle for $M_H$. At the start of the procedure,
$M_H$ is the matching defined by $\fset$. The procedure may modify the matching $M_H$ in two ways. When it re-roots a tree of $\fset$, the matching $M_H$ in that tree changes to the matching defined by the new root. When it explicitly reassigns an item, it replaces the edge of $M_H$ incident to that item by the edge used for the reassignment; the procedure explicitly reassigns items only when it has established that $B$ and $B'$ are simultaneously freeable. The algorithm that supports the matching oracle for $M_H$, that we describe in Section~\ref{subsubsec: forest update step}, implements these updates.

 If bins $B$ and $B'$ lie in different trees of $\fset$ (this can be checked in time $\tilde O(1)$ by querying the roots of their trees), then the algorithm establishes that $B$ and $B'$ are simultaneously freeable. It then re-roots the two trees so that $B$ and $B'$ become their roots, respectively, and therefore become free bins with respect to the new matching $M_H$. The procedure then returns. 

Assume now that $B$ and $B'$ lie in the same tree $T$ of $\fset$.
We re-root $T$ at $B$, so that $B$ is free. This modifies the matching $M_H$; from now on, $N$ denotes the graph that corresponds to the new matching. We want to free $B'$ while keeping $B$ free.

\paragraph{The component $K$.} 
Let $K$ be the maximal subtree of $T$ that is rooted at $B$ and contains no items whose degrees in $T$ are $3$; in other words, if we delete from $T$ all items whose degrees are $3$ in $T$, then $K$ is the unique connected component containing $B$. In particular, every item $u\in K$ has degree $2$ in $T$, and it is matched by $M_H$ to its unique child-bin. Therefore, every bin of $K$
except for $B$ is matched to its parent item in $K$.

Equivalently, $K$ is the tree of the forest $\hat\fset$ that contains $B$, where $\hat\fset$ is obtained from $\fset$ by deleting all edges that are incident to items whose degree in $\fset$ is $3$. The data structure that maintains the forest $\fset$ also maintains the forest $\hat\fset$, and it supports the following \emph{connectivity query} in $\tilde O(1)$ worst-case time: given a pair of bins, establish whether they lie in the same tree of $\hat\fset$, and, if so, return the root of that tree. In particular, we can check whether a given bin $\hat B$ lies in $K$ by performing a connectivity query for the bins $B$ and $\hat B$. The data structure also supports \emph{root queries}: given a vertex $v$, return the root of its tree in $\hat\fset$. Lastly, it lists the edges of $\fset$ that are incident to a given vertex in $\tilde O(1)$ worst-case time, plus $O(1)$ time per edge.

We first bound the size of $K$. 

\begin{observation}\label{obs: subtree weight} Let $Y$ be the set of bins
in any connected component $C$ of $T$ obtained by deleting the degree-three items. 
Then $|Y|\leq w(Y)\leq \beta$ must hold.
\end{observation}
\begin{proof} Every item in $C$ sends its entire unit of flow into $Y$, since every
edge of positive value belongs to $\fset$ and both of its forest neighbors
lie in $Y$. Moreover, since the degree of each such item in the forest is $2$, the number of such items is precisely $|Y|-1$. Therefore, the total load of the bins in $Y$ is at least $|Y|-1$, and:

\[\sum_{\hat B\in Y}\gap(\hat B)=|Y|-\sum_{\hat B\in Y}\load(\hat B)\leq 1. \]

On the other hand, from Property \ref{ledger: inc to bins strong}, for every bin $\hat B\in Y$, $\gap(\hat B)\geq w_{\hat B}/\beta$ must hold, so:

\[\sum_{\hat B\in Y}\gap(\hat B)\geq w(Y)/\beta .\]

By combining the two inequalities, we get that $|Y|\leq w(Y)\leq \beta$ must hold.
\end{proof}

In particular, the bins of $K$ have total weight at most $\beta$, and
$K$ contains at most $2\beta-1$ vertices of $H$.

\paragraph{Freeing a bin outside $K$.}
We can free any bin $\hat B$ outside $K$ while keeping all assignments
inside $K$ unchanged. If $\hat B$ belongs to a different tree of $\fset$,
we simply re-root that tree at $\hat B$. Otherwise, the path connecting $\hat B$ to $B$ in $T$ contains an item whose degree in $T$ is $3$; we traverse this path, starting from $\hat B$, until the first such item $u$ is reached. Let $\hat B'$ be the child of $u$ on the path, and let $\hat B''$ be its other child. We match
$u$ to $\hat B''$, which is either free or already matched to $u$. As a result, $\hat B'$ is free. Every item between $\hat B$ and $\hat B'$ has degree
$2$ and is matched to its child. Starting at $\hat B'$ and working back
towards $\hat B$, we reassign each such item to its parent, freeing
$\hat B$. All these reassignments take place outside $K$. The part of the path that we traverse is contained in a single tree of $\hat\fset$, so, from \Cref{obs: subtree weight}, it contains at most $\beta$ bins.

\begin{figure}[ht]
	\centering
	\begin{tikzpicture}[x=1cm,y=1cm,
	bin/.style={draw,rectangle,rounded corners=1pt,
		minimum width=8mm,minimum height=5mm,inner sep=2pt},
	item/.style={draw,circle,minimum size=4mm,inner sep=1pt},
	matched/.style={red,very thick}]
	
	\foreach \shift/\title/\k in {0/Before/0,7.6/After/7}{
		\begin{scope}[xshift=\shift cm]
		\node at (3,1) {\title};
		\node[bin] (i\k) at (0,0) {$B$};
		\node[item,label=above:$u$] (u\k) at (1.2,0) {};
		\node[bin] (a\k) at (2.4,0) {$\hat B'$};
		\node[item] (v\k) at (3.3,0) {};
		\node[bin] (c\k) at (4.2,0) {};
		\node[item] (z\k) at (5.1,0) {};
		\node[bin] (j\k) at (6,0) {$B'$};
		\node[bin] (b\k) at (1.2,-1) {$\hat B''$};
		
		\draw[dashed] (i\k)--(u\k);
		\draw (u\k)--(a\k)--(v\k)--(c\k)--(z\k)--(j\k);
		\draw (u\k)--(b\k);
		\end{scope}
	}
	
	\draw[matched] (u0)--(a0);
	\draw[matched] (v0)--(c0);
	\draw[matched] (z0)--(j0);
	
	\draw[matched] (u7)--(b7);
	\draw[matched] (v7)--(a7);
	\draw[matched] (z7)--(c7);
	\end{tikzpicture}
	\caption{The horizontal path is $P$, with the root $B$ on the left.
		The dashed segment represents the subpath from $B$ to $u$.
		Red edges belong to $M_H$ in each panel. The degree-three item $u$
		is reassigned from its child $\hat B'$ on $P$ to its other child
		$\hat B''$. Reassigning the items between $\hat B'$ and $B'$ to
		their parents then frees $B'$, while $B$ remains free.}
	\label{forest:fig:branch}
\end{figure}
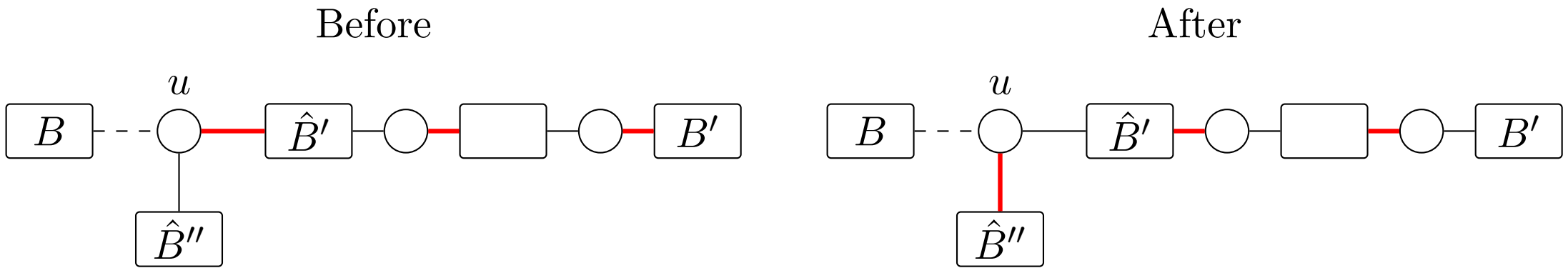

If $B'\not\in K$, which we check by performing a connectivity query for the bins $B$ and $B'$, then we free $B'$ in this way, and the procedure terminates.
Figure~\ref{forest:fig:branch} illustrates this case, with $P$ denoting
the path from $B'$ to $B$.

\paragraph{Searching for a marked item.}
It remains to consider the case $B'\in K$. We say that an item $u$ of $K$ is \emph{marked} if some edge of $H$ connects $u$ to a bin that lies outside $K$. Starting at $B'$, we perform a directed search in $N[V(K)\setminus\{B\}]$, and stop if we reach a marked item. At each vertex reached by the search, we query the matching oracle
for $M_H$. From a bin, the search follows the returned edge to its
item. From an item, it tries every other edge of $H$ leading to a bin
in $K$ other than $B$, including edges outside the forest. At each newly reached vertex we record the edge
by which it was first reached; we use these records in order to check whether a given vertex was already reached by the search.

We do not compute the set $V(K)$ of vertices, and we do not mark the items of $K$, in advance: if the procedure returns a cut, then the set $X$ of bins on its source side can be much smaller than $K$, and we need the running time of the procedure to depend only on $|X|$ in this case. Instead, whenever the search reaches a new item $u$, we inspect the at most three edges of $H$ that are incident to $u$, and, for each such edge $(u,\hat B)$, we check whether $\hat B\in K$, by performing a connectivity query for the bins $B$ and $\hat B$. If we find an edge $(u,\tilde B)$ with $\tilde B\not\in K$, then $u$ is a marked item, and the search terminates; otherwise, $u$ is not a marked item, and the search continues.

Suppose that the search reaches a marked item $u$, and let $(u,\tilde B)$ be the edge that we found, with $\tilde B\not\in K$. We use the procedure above in order to free $\tilde B$. The recorded path from $B'$ to $u$ lies entirely in $K$,
so all its matching edges are still in place. We append the edge $(u,\tilde B)$ to this path, and reassign the items along it, starting at the free end
$\tilde B$. This frees $B'$, and $B$ stays free since the search excluded it.

\paragraph{Returning a cut.}
Suppose that the search reaches no marked item. Let $J$ consist of $B$
and all vertices reached by the search, and let $X$ be the set of bins
in $J$. We return the cut $(J,V(N)\setminus J)$ and keep $T$ rooted at
$B$ for the consolidation.

To see why this is the required cut, consider the outgoing edges of $J$.
Every reached bin is matched and its matched item was reached. Every
reached item is unmarked, so all its neighbors in $H$ lie in $K$.
Thus each of its outgoing edges leads either to $B$ or to a bin reached
by the search. The only edge leaving $J$ is therefore $(B,t)$.
Moreover, consider any cut of value one with $B,B'$ on its source side
and $t$ on the other side. The edge $(B,t)$ already leaves its source
side, so no other edge can leave it. Since $B'$ is on the source side,
every vertex reached by our search must be there as well. Hence the
source side contains $J$.

The following claim summarizes the running time of the procedure.

\begin{claim}\label{claim: efficient procpc}
Procedure $\procpc$ either frees $B$ and $B'$ in time
$\tilde O(\beta)$ or returns the required cut in time
$\tilde O(|X|)$, where $X$ is the set of bins on its source side. Both bounds hold in the worst case.
\end{claim}
\begin{proof}
Recall that every query to the data structures that maintain the forests $\fset$ and $\hat\fset$ takes worst-case time $\tilde O(1)$, and so do re-rooting a tree of $\fset$, and recording the new matching edge of an item that is reassigned. Therefore, if $B$ and $B'$ lie in different trees of $\fset$, then the running time of the procedure is $\tilde O(1)$. Assume now that $B$ and $B'$ lie in the same tree $T$ of $\fset$. If $B'\not\in K$, then the procedure for freeing a bin outside $K$ visits at most $\beta$ bins, so its running time is $\tilde O(\beta)$.

Assume now that $B'\in K$. The search only visits vertices of $K$, and it spends $\tilde O(1)$ time on every vertex that it visits, since every item is incident to at most three edges of $H$. Assume first that the search finds a marked item. Since $K$ contains at most $2\beta-1$ vertices, the running time of the search is $\tilde O(\beta)$. Freeing the bin $\tilde B$, and reassigning the items along the recorded path, which is contained in $K$, takes $\tilde O(\beta)$ time as well. Lastly, if the search does not find a marked item, then the vertices that it visits are exactly the bins of $X\setminus\{B\}$ and the items that are matched to them. Therefore, the running time of the search, including the time required to list the vertices of $J$, is $\tilde O(|X|)$.
\end{proof}

By combining \Cref{claim: efficient procpc} with Claim~\ref{claim: bin-bin time}, we get that the running time of a gain-and-purge operation is $\tilde O(\beta)$. In case of a consolidation, $\procpc$ finds the cut in time $\tilde O(|X|)$. Since $(B,t)$ is the only edge leaving $J$, the only further update to the matching oracle for $M_H$ is to record that $B^*$ is free. This takes $\tilde O(1)$ time. Since $|X|\geq 2$, and all $|X|-1$ items of $\aset(X)$ lie in $B^*\setminus B_{\max}$, we get that $|X|\leq 2|B^*\setminus B_{\max}|$, and so, from \Cref{claim: bin-bin time}, the entire bin-bin action takes time $\tilde O(|B^*\setminus B_{\max}|)$ in this case.

\section{Maintaining a Ledger: the Multi-Level Approach}\label{sec:ledger-maintenance}

In Section~\ref{sec: ledger definition} we defined a valid ledger, and we showed that it allows us to perform the bin-bin action efficiently. We also saw that a sequence of peeling operations may lead to a bin-item graph for which no valid ledger exists. In this section we provide an algorithm that maintains a valid ledger throughout, at the cost of occasionally purging additional vertices, and of restricting the peeling operations to permitted ones. We then use this algorithm in order to complete the proof of \Cref{thm: main technical}.

We partition the algorithm into \emph{phases}. At the beginning of
a phase, the algorithm is given a valid ledger for the current bin-item
graph $H$, that satisfies Properties~\ref{ledger: inc to items},
\ref{ledger: inc to bins strong}, and~\ref{ledger: forest}. The algorithm performs a bin-bin action if one is available, and otherwise performs a permitted bin-reserve action if one can be made available; we refer to this action as the \emph{phase action}. If neither is possible, we return $M^*$. If, as the result of the action, $M^*$ becomes sufficiently large, so that Condition \eqref{eq:gain-target} holds, we terminate the algorithm and return $M^*$. Otherwise, the ledger must be updated so that
it becomes valid again, and the next phase begins.

The main technical challenge in the algorithm is to maintain the ledger efficiently. In order to do so, we follow a \emph{multi-level} approach that is common in dynamic algorithms.

Let $L=\ceil{\sqrt{\log n}}$. The algorithm maintains $L+1$ ledgers $\Lambda_0,\ldots,\Lambda_L$. For $0\leq i\leq L$, we call $\Lambda_i$ the \emph{level-$i$ ledger}.
Ledger $\Lambda_0$ is called the \emph{top ledger}, while ledger $\Lambda_L$ is the \emph{bottom ledger}. The bottom ledger will serve as the ledger that was defined in \Cref{sec: ledger definition}; from now on, we refer to the latter as the bottom ledger, to avoid confusion with the ledgers of other levels. The purpose of ledgers $\Lambda_0,\ldots,\Lambda_{L-1}$ is to support efficient updates of the bottom ledger. We denote the values $x_e$ that it maintains for $e\in E(H)$ by $x^L_e$, and the values $\load(B)$ and $\gap(B)$ for $B\in \bset$ by  $\load^L(B)$ and $\gap^L(B)$, respectively.

The top ledger, $\Lambda_0$, has an additional purpose: to ensure that the total number of vertices purged, over the course of the entire algorithm (and counting repetitions), is low. The top ledger restricts the bin-reserve actions to a subset of \emph{permitted} actions. If $G$ contains no bin-bin edge, then the top ledger is queried for a permitted bin-reserve action: it either returns a boundary edge $e$, such that the bin-reserve action via $e$ is permitted, or it returns ``FAIL''. In the former case, the algorithm executes the bin-reserve action via $e$. In the latter case, it terminates and returns $M^*$. We will show that, if the top ledger returns ``FAIL'' and $\deficit(M)\geq\Delta$, then $M^*$ already has sufficiently large cardinality to be a valid output for \Cref{thm: main technical}.

The remainder of this section is organized as follows. We start with the definition of the level-$i$ ledgers, their initialization, and a high-level view of the ledger update that is performed in every phase. This update consists of two steps: the accounting update, that is described in Section~\ref{subsec:ledger-accounting-update}, and the forest update, that is described in Section~\ref{subsubsec: forest update step}, together with the data structures for the ledgers of levels $1,\ldots,L$. Section~\ref{subsec:ledger-rebalancing-interface} states the guarantees of the data structure for the top ledger, and in Section~\ref{subsec:entire-ledger-algorithm} we combine all these ingredients, and analyze the running time of the algorithm. The proofs of three statements are deferred: the algorithm for the cleanup procedure (\Cref{thm: cleanup}) is provided in Section~\ref{sec:ledger-cleanup}, the data structure for the top ledger (\Cref{thm:ledger-rebalance}) in Section~\ref{sec:ledger-rebalance}, and the forest family data structure (\Cref{lem: forest data structure}) in Appendix~\ref{subsec:ledger-top-trees}. We now turn to formally define the level-$i$ ledger, for $0\leq i\leq L$.

\begin{definition}[Level-$i$ ledger]
	Let $0\leq i\leq L$ be an integer. The \emph{level-$i$ ledger} $\Lambda_i$ assigns a  value $x^i_e\geq 0$ to every edge $e\in E(H)$, and a value $\debt^i(B)\geq 0$, that we call the \emph{debt} of $B$, to every bin $B\in\bset$. We refer to the values $x^i_e$ for edges $e\in E(H)$ as the \emph{ledger values} of $\Lambda_i$. If $i\geq 1$, then all values $\set{x^i_e}_{e\in E(H)}$ and $\set{\debt^i(B)}_{B\in \bset}$  must be integral multiples of $1/\beta$. For every bin $B\in \bset$, we set $\load^i(B)=\sum_{e\in\delta_H(B)}x^i_e$ and $\gap^i(B)=1-\load^i(B)$. We also denote $\alpha_i=L-i+1$. The following properties must hold:
	\begin{properties}{P}
		\item\label{ledger:level-item}
		for every item $u\in I$, $\sum_{e\in\delta_H(u)}x^i_e=1$; and
		
		\item\label{ledger:level-bin}
		for every bin $B\in\bset$, $\gap^i(B)+\debt^i(B)\geq \alpha_i\cdot \frac{w_B}{\beta}$.
	\end{properties}
	
	We denote the total level-$i$ debt by $\Phi_i=\sum_{B\in \bset}\debt^i(B)$, and we use a threshold $\tau_i=\bigl(2(L-i)+1\bigr)\frac{\ceil{n^{1-i/L}}}{\beta}$. At the beginning of every phase, we additionally require the following property:
	
	\begin{properties}[2]{P}
		\item\label{ledger:threshold}
		$\Phi_i< \tau_i$ holds.
	\end{properties}
	
	Lastly, if $i\geq 1$, then we also require that the following holds:
	
	\begin{properties}[3]{P}
		\item\label{ledger:level-forest}
		the algorithm maintains a forest $\fset_i$ such that, at the beginning of every phase, $V(\fset_i)=V(H)$, $E(\fset_i)\subseteq E(H)$, every tree of $\fset_i$ is rooted at a bin, and every edge $e\in E(H)$ with $x^i_e>0$ belongs to $\fset_i$ (edges $e\in E(H)$ with $x^i_e=0$ may also lie in $\fset_i$).
	\end{properties}
\end{definition}

We now provide intuition for this definition. Observe first that Property \ref{ledger:level-item} is identical to Property \ref{ledger: inc to items} of the ledger that we defined in \Cref{sec: ledger definition}. For the bottom ledger ($i=L$), $\tau_L=\frac{1}{\beta}$, and, since all values $\debt^L(B)$ are integral multiples of $1/\beta$, Property  \ref{ledger:threshold} ensures that, at the beginning of every phase, $\debt^L(B)=0$ for every bin $B$. Therefore, for the bottom ledger, since $\alpha_L=1$, Property \ref{ledger:level-bin} ensures that Property~\ref{ledger: inc to bins strong} holds at the beginning of every phase.
The forest $\fset_L$ from Property \ref{ledger:level-forest} will serve the role of the forest $\fset$ from Property \ref{ledger: forest}, and, at the beginning of every phase, it defines the matching $M_H$, as described in Section~\ref{subsec:ledger-uses}. Therefore, $\Lambda_L$ essentially provides a valid ledger under the definition from  Section~\ref{subsec:ledger-uses}.

Consider now a level $0\leq i<L$, and compare Property~\ref{ledger:level-bin} for the level-$i$ ledger with Property~\ref{ledger: inc to bins strong} defined in  \Cref{subsec:ledger-uses}. There are two main differences between these properties. The first difference is that Property \ref{ledger:level-bin} allows bins to have ``debt''. We can think of these debts as an additive error for Property \ref{ledger: inc to bins strong} that the algorithm is allowed to accumulate. Property \ref{ledger:threshold} requires that, as $i$ increases, the bound $\tau_i$ on the total allowed accumulation $\Phi_i$ of the level-$i$ debt decreases. Therefore, ledgers $\Lambda_i$ with smaller indices $i$ are allowed to accumulate more debt (with the total debt at level $0$ allowed to be almost as high as $(2L+1)n/\beta$), while the bottom ledger $\Lambda_L$ must have zero debt at the beginning of every phase. The second difference is that, if we ignore the errors $\debt^i(B)$ for $B\in \bset$, the inequality in Property \ref{ledger:level-bin} becomes slightly stricter for smaller indices $i$: the coefficient $\alpha_i$ of $w_B/\beta$ on its right-hand side grows by $1$ as the level $i$ decreases. This property will allow us to use the level-$i$ ledger to ``fix'' the level-$(i+1)$ ledger once its total debt $\Phi_{i+1}$ becomes too high; this is done via a \emph{cleanup} procedure, that may purge additional vertices, and is described below.

Lastly, observe that Property \ref{ledger:level-forest} is only required for levels $1\leq i\leq L$; the top ledger $\Lambda_0$ only needs to satisfy Properties \ref{ledger:level-item}--\ref{ledger:threshold}. 
For convenience, for $0\leq i\leq L$, we say that a level-$i$ ledger is \emph{valid} if Properties
\ref{ledger:level-item}--\ref{ledger:threshold} hold for it. For $i>0$ we say that the ledger is \emph{perfect} if, additionally, Property \ref{ledger:level-forest} holds for it; a valid level-$0$ ledger is always perfect.

\paragraph{Additional intuition  and motivation for the top ledger.} 
Notice that in the top ledger $\Lambda_0$, the threshold is
$\tau_0=(2L+1)n/\beta$, while Property~\ref{ledger:level-bin} requires that,
for every bin $B\in\bset$,
\[
\gap^0(B)+\debt^0(B)\ge (L+1)\frac{w_B}{\beta}.
\]

Recall that $L=\ceil{\sqrt{\log n}}$ and
$\beta=\ceil{cn\sqrt{\log n}/\Delta}$, where $c$ is a sufficiently
large constant, so $(L+1)/\beta<1$. 
Recall also that the algorithm maintains a matching $M_H$ in graph $H$, in which every item is matched. Consider the following definition of the top ledger: for every edge $e\in E(H)$, we set $x_e^0=1$
if $e\in M_H$ and $x_e^0=0$ otherwise. Then for every $B$, if $B$ is matched, $\gap^0(B)=0$, and otherwise $\gap^0(B)=1$. By setting $\debt^0(B)=(L+1)w_B/\beta$ we can then ensure that Property~\ref{ledger:level-bin} holds, and, moreover, $\Phi_0\leq (L+1)n/\beta<\tau_0$. Thus the matching $M_H$, together with these debts, defines a valid level-$0$ ledger. In fact, when the total level-$1$ debt $\Phi_1$ reaches or exceeds the allowed threshold $\tau_1$, the cleanup procedure uses this level-$0$ ledger defined by $M_H$ as its starting point for recomputing $\Lambda_1$ with zero debt. At the same time, the most technically challenging part of the algorithm is maintaining the top ledger $\Lambda_0$. 

Why then do we still need to maintain the actual top ledger $\Lambda_0$?
Its purpose is to bound the total weight of the bins purged over the
course of the algorithm. Suppose we simply
defined the debt of each bin $B$ to be proportional to $w_B$ as above. Whenever a bin is purged, its debt disappears, and the same vertices could acquire fresh debt
when they are next peeled from the reserve and added to a new bin. Therefore, the total debt $\Phi_0$ always stays below the threshold $\tau_0$, regardless of how often those vertices were
purged. The main purpose of the level-$0$ ledger is to ensure that, when a permitted bin-reserve action is performed, the total level-$0$ debt $\Phi_0$ does not grow; in fact permitted bin-reserve actions are defined precisely to ensure this. At the same time, a purge that is performed during a cleanup reduces $\Phi_0$, while a gain may increase it. Careful accounting of the changes in $\Phi_0$ then allows us to bound the total number of vertices that are ever purged by the algorithm. We provide a precise analysis below, but for intuition it suffices to remember that the purpose of the top ledger is to rule out long sequences in which the algorithm peels vertices from the reserve, then purges them back into the reserve, and starts over with the same vertices, as could happen, for example, with the chain depicted in Figure~\ref{fig:peeling-chain}.

\subsubsection*{Initialization}
\label{subsubsec: ledger init}

At the beginning of the algorithm, $I=\emptyset$ and the graph $H$ has no edges. For all $0\leq i\leq L$, for every bin $B$, we set $\debt^i(B)=0$. It is easy to verify that this defines a valid ledger for every level $i$. Indeed, Property~\ref{ledger:level-item} holds since there are no items and Property~\ref{ledger:threshold} trivially holds since $\Phi_i=0$. Every bin $B$ is a singleton with $w_B=1$ and $\gap^i(B)=1$. Since $\beta\ge L+1$ (from Equation~\eqref{eq:augmentation-budget} and since $\Delta\le n/2$), Property~\ref{ledger:level-bin} holds at every level. Lastly, for every level $1\leq i\leq L$, we let $\fset_i$ be the forest that consists of isolated vertices, one for every bin, so Property~\ref{ledger:level-forest} holds as well.

\subsubsection*{Ledger Updates: High Level View}
For the description of the algorithm that updates the ledgers, it is convenient to separate maintaining valid ledgers (that is, ledgers with Properties~\ref{ledger:level-item}--\ref{ledger:threshold}), and ensuring the additional Property~\ref{ledger:level-forest} for levels $i>0$; the former is the most technically challenging task while the latter is relatively easy by using a top tree data structure. We will think of the ledger update, that is performed in every phase, as consisting of two steps. The first step, called \emph{accounting update}, restores Properties~\ref{ledger:level-item}--\ref{ledger:threshold} for all ledgers. The second step, called \emph{forest update}, is then responsible for restoring Property~\ref{ledger:level-forest},  for each $1\leq i\leq L$. 

For all $0\leq i\leq L$, we maintain a data structure $\DS_i$ for ledger $\Lambda_i$. During the phase action and the subsequent accounting update, we report to each $\DS_i$ all changes to $H$ and all explicit changes to the values $x_e^i$ for edges $e\in E(H)$. For $i>0$, the purpose of $\DS_i$ is to maintain the forest $\fset_i$. The purpose of $\DS_0$ is to find a permitted boundary edge when no bin-bin edge is available, after possibly modifying the values $x_e^0$; we define permitted edges, and state the guarantees of $\DS_0$, below.

In the forest update step, for $i>0$, $\DS_i$ may perform additional updates to values $x_e^i$ for $e\in E(H)$ in order to restore the forest $\fset_i$ so that Property~\ref{ledger:level-forest} holds, while all $x_e^i$ remain nonnegative integral multiples of $1/\beta$ and Properties~\ref{ledger:level-item}--\ref{ledger:threshold} continue to hold. During this step, the graph $H$, and the values $\debt^i(B),\load^i(B)$ and $\gap^i(B)$ for each $B\in \bset$ remain unchanged. Data structure $\DS_L$ additionally is responsible for implementing the matching oracle for $M_H$ throughout the phase, and the operations required by Property~\ref{ledger: forest} of the ledger defined in Section~\ref{subsec:ledger-uses}, as well as supporting connectivity queries required by the efficient implementation of the bin-bin action. The values $\set{x_e^i}_{e\in E(H)}$ are maintained by the data structure $\DS_i$ implicitly, and they are accessed via the following oracle.

\begin{unnumbereddefinition}[Ledger value oracle]
For $0\leq i\leq L$, data structure $\DS_i$ implements the \emph{ledger value oracle} for $\Lambda_i$. Given an edge $e$ of the current graph $H$, the oracle returns the current ledger value $x_e^i$; if $i\geq 1$, then the time required to respond to the query is $\tilde O(1)$. For $i\geq 1$, the oracle also supports the following queries.
\begin{itemize}
    \item Given a bin $B$, return $\load^i(B)$ and $\debt^i(B)$ in $\tilde O(1)$ time.
    \item List all bins $B$ with $\debt^i(B)>0$ in $\tilde O(1+k)$ time, where $k$ is the number of bins listed.
\end{itemize}
\end{unnumbereddefinition}

For a set $X\subseteq\bset$ of bins, we denote by $\load^i(X)=\sum_{B\in X}\load^i(B)$; by $\gap^i(X)=\sum_{B\in X}\gap^i(B)=|X|-\load^i(X)$; and by $\debt^i(X)=\sum_{B\in X}\debt^i(B)$. In particular, $\Phi_i=\debt^i(\bset)$.

\paragraph{Permitted edges and Procedure $\mathsf{ProcRebalance}$.} Let $\Lambda_0$ be a valid level-$0$ ledger. Consider a boundary edge $(v,y)$ with $v\in S$ and $y\in R$, and let $B$ be the bin containing $v$. We say that edge $(v,y)$ is \emph{permitted with respect to $\Lambda_0$} if $\gap^0(B)+\debt^0(B)\geq \alpha_0 w_B/\beta+(\alpha_0+2)/\beta$.

\begin{definition}[Procedure $\mathsf{ProcRebalance}$]
The procedure is only called at the beginning of a phase when no bin-bin edge is available and $|D|\leq\Delta/2$ holds.
The procedure may modify the values $x_e^0$ for edges $e\in E(H)$, but it may not modify level-$0$ debts $\debt^0(B)$ for bins $B\in \bset$. After the modification, $\Lambda_0$ must remain a valid ledger. The procedure then either returns a boundary edge that is permitted with respect to the resulting ledger $\Lambda_0$, or returns ``FAIL''. It may only return ``FAIL'' if either (i) $\deficit(M)<\Delta$; or (ii)
  $|M^*|\geq |M|+\floor{\frac{n}{4\beta}}$ holds.
\end{definition}

Data structure $\DS_0$ maintains the top ledger $\Lambda_0$, and it implements procedure $\mathsf{ProcRebalance}$. For technical reasons, $\DS_0$ requires all level-$0$ ledger values to be strictly positive. Therefore, in addition to the modifications that $\mathsf{ProcRebalance}$ performs, we allow $\DS_0$ to modify the values $x^0_e$ via \emph{perturbations}: whenever an edge $e$ is inserted into $H$ with an initial level-$0$ ledger value of $0$, data structure $\DS_0$ selects another edge $e'$ that is incident to the same item, and it moves a tiny amount from $e'$ to $e$. A perturbation affects neither Property~\ref{ledger:level-item} nor the debts of the bins, but it may slightly increase the load of one bin. We will ensure that Properties~\ref{ledger:level-item} and~\ref{ledger:level-bin} hold for the ledger $\Lambda_0$ that $\DS_0$ maintains regardless (see \Cref{thm:ledger-rebalance}).

\subsection{Accounting Update Step}\label{subsec:ledger-accounting-update}

We assume that, at the beginning of a given phase, we are given, for all $0\leq i\leq L$, a perfect ledger $\Lambda_i$. 
The accounting update step can be thought of as consisting of two substeps. First, we update the ledgers as the phase action (consolidation, gain-and-purge, or a bin-reserve action, that we also call a \emph{reserve peeling}) is executed, to ensure that Properties \ref{ledger:level-item} and \ref{ledger:level-bin}
 hold with respect to the resulting graph $H$ (that may change over the course of this step). It is, however, possible that, for some $1\leq i\leq L$, the accumulated level-$i$ debt becomes too high, and Property \ref{ledger:threshold} no longer holds. In this case, we perform an additional \emph{cleanup step} at the smallest level $j\geq 1$ for which $\Phi_j\geq\tau_j$. This step may purge additional vertices. At the end of the cleanup step, Properties \ref{ledger:level-item}--\ref{ledger:threshold} will hold with respect to the current graph $H$. This finishes the accounting update step. Throughout, we assume access to the matching oracle for $M_H$, that is implemented by $\DS_L$, and to the ledger value oracle for each $\Lambda_i$, for $0\leq i\leq L$, that is implemented by $\DS_i$.

We start by providing an algorithm for updating the ledgers following a phase action, and then provide the cleanup procedure.

\subsubsection{Updating the Ledgers Following a Phase Action}
\label{subsec:ledger-action-updates}

In this subsection we describe the first part of the accounting update step: namely, updating the ledgers following a phase action. In bounding the running time, we assume that the edge via which the action is performed is given. We count the time to produce the reports for $\DS_0$ here, while the time spent by $\DS_0$ itself is counted separately.
Recall that, for every level $0\leq i\leq L$, the algorithm must report to the data structure $\DS_i$ every change to $H$ and every explicit change to a value $x_e^i$. We use the following conventions. We report every insertion of a vertex or of an edge into $H$, and every deletion of a vertex or of an edge from $H$; such a report is sent to the data structure $\DS_i$ of every level $0\leq i\leq L$. We also report every explicit assignment of a value $x^i_e$ to an edge $e$, including a new assignment when $e$ is an edge that is just inserted into $H$.

Fix an index $0\le i\le L$. We now describe an update to the ledger $\Lambda_i$ after a single action by the algorithm performed at the beginning of a phase. For convenience, we denote the values $x_e^i$ for edges $e\in E(H)$ before and after the update by $x_e$ and $x'_e$, respectively. We use $\load(B),\gap(B),\debt(B)$ for the original level-$i$ load, gap and debt of a bin $B$, and $\load'(B),\gap'(B),\debt'(B)$ for their new values. For a set $X$ of bins, as before, we denote $\load(X)=\sum_{B\in X}\load(B)$, and we define $\load'(X),\gap(X),\gap'(X),\debt(X)$ and $\debt'(X)$ analogously. We also denote by $\Phi_i$ and $\Phi'_i$ the total level-$i$ debt before and after the update, respectively. We only need to update the ledger $\Lambda_i$ if the algorithm does not terminate immediately after the action. Recall that, at level $0$, data structure $\DS_0$ perturbs the value of every edge that is inserted into $H$ with value $0$. The description below ignores these perturbations; their effect on Property~\ref{ledger:level-bin} of $\Lambda_0$ is analyzed in Section~\ref{sec:ledger-rebalance}.

\paragraph{Bin-bin action.}
Assume first that the action is a consolidation, where a tight set $X$ of bins and the set $\aset(X)$ of its captured items are consolidated into a new bin $B^*$. Consider an edge $e=(u,B)$ in the original graph $H$ with $u\notin\aset(X)$. If $B\in X$, then $e$ is replaced by an edge $\hat e=(u,B^*)$ corresponding to the same edge of $G$, and we set $x'_{\hat e}=x_e$. Every other new edge $\hat e$ in $H$ corresponds to an edge of $G$ connecting an item of $I\setminus\aset(X)$ to an item of $\aset(X)$; we set $x'_{\hat e}=0$. The ledger values $x^i_{e'}$ of all other edges $e'$ remain unchanged. It is immediate to verify that, for every item $u\in I\setminus\aset(X)$, $\sum_{e\in \delta_H(u)}x_e^i$ remains unchanged after this update, and similarly, for every bin $\hat B\in \bset\setminus X$, $\load^i(\hat B)$, and hence $\gap^i(\hat B)$, remain unchanged; we set $\debt'(\hat B)=\debt(\hat B)$ for each such bin. We also set $\debt'(B^*)=\debt(X)$. Clearly, $\Phi_i$ remains unchanged and Properties \ref{ledger:level-item} and \ref{ledger:threshold} continue to hold. If the original values $x_e^i$ were all integral multiples of $1/\beta$ then they remain so. From our discussion, Property \ref{ledger:level-bin} continues to hold for every bin $\hat B\in \bset\setminus X$. We now show that it holds for $B^*$. Indeed, initially, the $|X|-1$ items of $\aset(X)$ sent all their flow to $X$, but they are now absorbed into the bin $B^*$. Therefore, $\load'(B^*)=\load(X)-(|X|-1)$ and $\gap'(B^*)=1-\load'(B^*)=|X|-\load(X)=\gap(X)$. Since $w_{B^*}=w(X)$, summing Property~\ref{ledger:level-bin} over all bins in $X$ gives
\[
  \gap'(B^*)+\debt'(B^*)=\gap(X)+\debt(X)
       \ge \alpha_i w(X)/\beta=\alpha_i w_{B^*}/\beta.
\]

We now describe the reports of changes to $H$ and to the ledgers. As in Section~\ref{subsubsec: bin data structures}, we denote by $B_{\max}$ the largest-cardinality bin in $X$, and we let the vertex of $H$ that represented $B_{\max}$ represent $B^*$. We use the same vertex for $B^*$ in each data structure $\DS_i$. Consider an edge $e=(u,B_{\max})$ of the original graph $H$ with $u\notin\aset(X)$. The edge $\hat e=(u,B^*)$ that replaces it is then represented in the data structures by the same edge, with the same endpoints and the same value, so no report is generated for it. Consider now an edge $e=(u,B)$ of the original graph $H$ with $u\notin\aset(X)$ and $B\in X\setminus\set{B_{\max}}$. Since an endpoint of this edge changes in the data structures, we read its value $x_e$, we report the deletion of $e$, and we then report the insertion of the edge $\hat e=(u,B^*)$, whose initial value is $x_e$. We also report the deletion of all edges that are incident to the items of $\aset(X)$, the deletion of the items of $\aset(X)$ and of the bins of $X\setminus\set{B_{\max}}$, and the insertion of every other new edge $\hat e$, whose value is $0$. In order to compute all these reports, it is sufficient to inspect the vertices of $B^*\setminus B_{\max}$, that include the items of $\aset(X)$, together with the edges of $G$ that are incident to them; using the data structures of the bins from Section~\ref{subsubsec: bin data structures}, this takes time $\tilde O(|B^*\setminus B_{\max}|)$. We do not scan the adjacency lists of the vertices of $B_{\max}$: inspecting them in every consolidation would not allow us to obtain the desired bound on the total running time.

Altogether, the time that is required to update the $i$th ledger in case of the consolidation is $\tilde O(|B^*\setminus B_{\max}|)$, the number of the reports it produces is $O(|B^*\setminus B_{\max}|)$, and $\Phi_i$ remains unchanged. The same inspection of all vertices in $B^*\setminus B_{\max}$ suffices in order to update $H$, and to update, for every vertex $v\in B^*\setminus B_{\max}$, the identity of the new bin the vertex belongs to. Finding the cut with $\procpc$ and constructing $\DS(B^*)$ take $\tilde O(|X|)$ time, by \Cref{claim: efficient procpc} and the analysis in Section~\ref{subsubsec: bin data structures}. Since $|B^*\setminus B_{\max}|\geq |X|-1$ and there are only $L+1=O(\sqrt{\log n})$ ledgers, the consolidation and the updates to all ledgers take $\tilde O(|B^*\setminus B_{\max}|)$ time.

Assume now that the action is a gain-and-purge, that is performed via a bin-bin edge connecting the bins $B$ and $B'$. Procedure $\procpc$ modified the matching $M_H$ so that $B$ and $B'$ became free. The action purges these two bins and deletes no item. Let $X=\{B,B'\}$. For each item $u$, let $e_u$ be its current matching edge in $H$, and let $q_u$ be the sum of the values $x_{\hat e}$ for all edges connecting $u$ to the bins in $X$. We set $x'_{e_u}=x_{e_u}+q_u$, and for every other remaining edge $\hat e\in \delta_H(u)$, we set $x'_{\hat e}=x_{\hat e}$. We increase the debt of the unique bin matched to $u$ by $q_u$. 
Altogether, it is immediate to verify that Properties \ref{ledger:level-item} and \ref{ledger:level-bin} continue to hold. If all values $x^i_e$ for $e\in E(H)$ were integral multiples of $1/\beta$ prior to the update then they remain so. Lastly, observe that $\sum_{u\in I} q_u=\load(X)=2-\gap(X)$, and, since the bins in $X$ are deleted from $\bset$, their debt no longer contributes to $\Phi'_i$. Therefore:

\[
  \Phi'_i-\Phi_i=2-\gap(X)-\debt(X)\le 2-\alpha_i w(X)/\beta\le 2 .
\]

(we used Property \ref{ledger:level-bin} for the bins in $X$ and the fact that $\alpha_i w(X)/\beta\geq0$).
To summarize, in case of a gain-and-purge, the value $\Phi_i$ may grow by at most $2$. We compute the sums $q_u$ by inspecting every edge $\hat e$ connecting a bin in $X$ to an item and reading its value $x_{\hat e}$ from the ledger value oracle before the edge is deleted.
For each item $u$ with $q_u>0$, we query the matching oracle for $M_H$
at $u$ to obtain $e_u$. For each such item $u$, we report the new value $x^i_{e_u}$ of the edge $e_u$ once, after all the deletions above have been reported. Thus, if $k$ edges are deleted from $H$,
the time required to update the $i$th ledger and produce its reports is $\tilde O(1+k)$, and the number of reports is $O(1+k)$. By \Cref{claim: bin-bin time}, computing the deficient matchings and purging $B$ and $B'$ takes $\tilde O(|B|+|B'|)$ time. By \Cref{obs:ledger-degree-weight}, $|B|+|B'|=O(\beta)$, and $k\leq 3(|B|+|B'|)$ since $G$ has maximum degree three. Including the time that Procedure $\procpc$ requires in order to free $B$ and $B'$, that is bounded in \Cref{claim: efficient procpc}, the gain-and-purge and the updates to all ledgers take $\tilde O(\beta)$ time.

\paragraph{Bin-reserve action.}
Consider a reserve peeling action for an edge $(v,y)$, where $v$ lies in a bin $B$ and $y\in R$. Let $z$ be the vertex matched to $y$ by $M^R$. The action creates an item $y$ and a singleton bin $B'=\set{z}$. For each edge of $G$ joining $y$ to a vertex of a bin $\hat B$, we insert an edge $(y,\hat B)$ into $H$. For each edge of $G$ joining $z$ to an item $u\neq y$, we insert an edge $(u,B')$ into $H$. We match $y$ to $B'$ in $M_H$ via the edge corresponding to $(y,z)$. Assume first that $i\geq 1$. We set $x'_{(y,B')}=1$; for every other edge $\hat e$ that was inserted into $H$, we set $x'_{\hat e}=0$. We report the insertion of the item $y$ and of the bin $B'$, then the insertion of the edges that are incident to them, and then the assignment of the ledger values $x^i_{\hat e}$ of all newly inserted edges. We set $\debt'(B')=\alpha_i/\beta$, and for every bin $\hat B\neq B'$, we set $\debt'(\hat B)=\debt(\hat B)$.
This ensures that $\Phi'_i-\Phi_i=\alpha_i/\beta$. Since $\gap'(B')=0$, it is easy to verify that Property \ref{ledger:level-bin} holds for $B'$, and it clearly continues to hold for all remaining bins. Altogether, in case of a reserve peeling action, for $i>0$, the value $\Phi_i$ may grow by at most $\alpha_i/\beta\leq O(\sqrt{\log n}/\beta)$. The number of reports produced by this action is $ O(1)$,  since $y$ and $z$ each have degree at most $3$ in $G$, and the time required to update the ledger and to produce the reports is $\tilde O(1)$.

Assume now that $i=0$. Recall that the reserve peeling action is only performed via a permitted edge; in other words, immediately before the action,
\begin{equation}\label{eq:level-zero-peeling}
  \gap(B)+\debt(B)\geq \frac{\alpha_0 w_B}{\beta}+\frac{\alpha_0+2}{\beta}.
\end{equation}
For the edge $e$ of $H$ corresponding to $(v,y)$, we set $x'_e=(\alpha_0+1)/\beta$, and for the new matching edge $e'=(y,B')$, we set $x'_{e'}=1-(\alpha_0+1)/\beta$. For every other edge $\hat e$ that was inserted into $H$, we set $x'_{\hat e}=0$.  We set $\debt'(B')=0$, and for every bin $\hat B\neq B'$, we set $\debt'(\hat B)=\debt(\hat B)$.

Since $(\alpha_0+1)/\beta\leq 1$, $x'_e\geq 0$ for every new edge $e$, and $\sum_{e\in\delta_H(y)}x'_e=1$, so Property~\ref{ledger:level-item} continues to hold. Since $\gap'(B')=(\alpha_0+1)/\beta$ and $w_{B'}=1$, Property~\ref{ledger:level-bin} holds for $B'$. For the bin $B$, $\gap'(B)=\gap(B)-(\alpha_0+1)/\beta$, and Property~\ref{ledger:level-bin} follows from Inequality~\eqref{eq:level-zero-peeling}. Note that, for each of the two bins $B$ and $B'$, the left-hand side of the inequality in Property~\ref{ledger:level-bin} exceeds its right-hand side by at least $1/\beta$; the implementation of the data structure $\DS_0$ relies on this. Property~\ref{ledger:level-bin} clearly continues to hold for all remaining bins. Altogether, in case of a reserve peeling action, $\Phi'_0=\Phi_0$. As before, the number of reports is $O(1)$ and we can produce them in $\tilde O(1)$ time. Given the boundary edge $(v,y)$ satisfying~\eqref{eq:level-zero-peeling}, the peeling action of Section~\ref{subsec: bin-reserve} moves $y$ and $z$ out of the reserve and inspects only their incident edges. Thus the peeling action and the updates to all ledgers take $\tilde O(1)$ time.
\subsubsection{Cleanup Procedure, Post-Cleanup Purge, and the Ledger Update}
\label{subsubsec cleanup and purge}
After a phase action, the total debt $\Phi_j$ of some ledger $\Lambda_j$ with $j\ge1$ may have reached or exceeded its threshold $\tau_j$. In this case, we select the smallest such index $j$ and call a \emph{cleanup procedure}, denoted by $\proccleanup(j)$. The procedure recomputes ledgers $\Lambda_j,\ldots,\Lambda_L$ with zero debt. It may also select a set $X$ of bins to purge; let $I(X)\subseteq I$ denote the set of items matched to $X$ in $M_H$. The new ledgers $\Lambda_j,\ldots,\Lambda_L$ are defined with respect to the new graph $H'$ obtained from $H$ after deleting the vertices in $X\cup I(X)$. We then perform the purge, that we call a \emph{post-cleanup purge}, and update the ledgers $\Lambda_0,\ldots,\Lambda_{j-1}$ accordingly. In this case the purge is slightly different than what was considered so far: it is possible that $|X|>|I(X)|$, so we may not have a perfect matching over the purged vertices. In such a case, we may add some vertices to the set $D$ of discarded vertices  (one for each unmatched bin of $X$).  We will ensure that $|D|\leq \Delta/2$ holds over the entire algorithm. For all vertices in the reserve $R$ we will maintain a perfect matching $M^R$ at all times. 

Intuitively, the cleanup procedure initially replaces ledger $\Lambda_j$ with the level-$(j-1)$ ledger $\Lambda_{j-1}$, and then performs some limited number of ``fixes'' to this ledger, thereby changing the values $x^j_e$ of only a small number of edges; we denote the set of all such edges by $\Gamma$; the purpose of these fixes is to eliminate the debt of every bin. After that, for all $j<j'\leq L$, it sets $x^{j'}_e=x^j_e$ for all $e\in E(H')$. Note that, following this procedure, it is possible that the ledger values $x^{j}_e$ may be changed for many edges $e\in E(H')$, and we cannot afford to report all these changes. However, except for the small number of edges $\Gamma$, we simply copy the ledger values from the level-$(j-1)$ ledger. (For $j=1$, instead of starting from $\Lambda_0$, we start from the valid level-$0$ ledger defined by $M_H$, as described above.) Therefore, the procedure only reports the collection $\Gamma$ of edges, together with the values $x^j_e$ for edges $e\in \Gamma$.

We now define the cleanup procedure formally, and state the guarantees of the algorithm that implements it. We then describe the post-cleanup purge.

\begin{definition}[Cleanup Procedure]\label{def: cleanup proc}
The input to procedure $\proccleanup$ is an index $1\leq j\leq L$. The procedure is given access to the matching oracle for $M_H$ and to the ledger value oracle for each $\Lambda_i$ with $1\leq i<j$. Immediately before the call to the procedure, $M_H$ must match every item, and, for all $0\leq i<j$, the ledger $\Lambda_i$ must satisfy Properties~\ref{ledger:level-item}--\ref{ledger:threshold}.

The procedure returns a set $X\subseteq\bset$ of bins to purge, which may be empty. If $X\neq\emptyset$, then $h(X)<\alpha_j w(X)/\beta$ must hold. Let $I(X)\subseteq I$ be the set of items matched to the bins in $X$ by $M_H$, and let $H'$ be the graph obtained from $H$ by deleting the vertices of $X\cup I(X)$. The procedure computes the ledgers $\Lambda_j,\ldots,\Lambda_L$, so that, for all $j\leq i\leq L$, the ledger $\Lambda_i$ satisfies Properties~\ref{ledger:level-item} and~\ref{ledger:level-bin} with respect to the graph $H'$, and the level-$i$ debt of every bin is $0$; in particular, $\Phi_j=\cdots=\Phi_L=0$, so Property~\ref{ledger:threshold} holds for these ledgers as well. The procedure does not modify any other ledgers.
For every edge $e\in E(H')$ and all $j\leq i\leq L$, $x_e^i=x_e^j$ must hold.
The procedure returns a subset $\Gamma\subseteq E(H')$ of at most $\beta\tau_j\cdot n^{o(1)}$ edges $e\in E(H')$, together with values $x_e^j$ for all $e\in \Gamma$. For all remaining edges $e\in E(H')\setminus\Gamma$, if $j>1$, then $x_e^j=x_e^{j-1}$ must hold, and if $j=1$, $x_e^j=1$ if $e\in M_H$ and $x_e^j=0$ otherwise.
\end{definition}

For intuition, we note that, whenever $\proccleanup(j)$ returns a non-empty set $X$, it has found a sparse directed cut in the graph $N$. Indeed, by \Cref{clm:flow-cuts}, exactly $h(X)<\alpha_j w(X)/\beta$ edges leave $X\cup\aset(X)$. The set $X\cup I(X)$ that we purge has at most $2h(X)$ outgoing edges: only the free bins in $X$ and the items in $I(X)\setminus\aset(X)$ can send an edge out of this set; together they number $h(X)$, and each has at most two outgoing edges. After the purge, the new level-$j$ ledger has zero debt. By the argument in the proof of \Cref{claim: ledger}, it certifies that $h(Y)\geq\alpha_j w(Y)/\beta$ for every set $Y$ of bins in the remaining graph $H'$.

The following theorem, whose proof is deferred to Section~\ref{sec:ledger-cleanup}, provides an efficient implementation of procedure $\proccleanup(j)$.
\begin{theorem}\label{thm: cleanup}
There is a deterministic algorithm for Procedure $\proccleanup(j)$, whose running time is $\beta\tau_j\cdot n^{o(1)}$.
\end{theorem}

\paragraph{Post-cleanup purge.}
Let $X$ be the set of bins returned by the cleanup procedure. If $X=\emptyset$ then no further updates are needed. Otherwise, we consider every bin $B\in X$ in turn. For each such bin $B$, we query the matching oracle for $M_H$ at $B$ to find the item matched to $B$, if one exists. Assume first that $B$ is matched by $M_H$ to an item that we denote by $u_B$. Let $u'_B\in B$ be the corresponding vertex with edge $(u_B,u'_B)\in E(G)$. We use the bin data structure to compute, in time $\tilde O(|B|)$, a $u'_B$-deficient $B$-matching $M^B$. We then move all vertices in $B\cup\set{u_B}$ to $R$, and add the edges of $M^B\cup\set{(u_B,u'_B)}$ to $M^R$. If $B$ is a free bin, we let $u'_B\in B$ be an arbitrary vertex, and we compute  a $u'_B$-deficient $B$-matching $M^B$ as before. We add $u'_B$ to the set $D$ of discarded vertices, and we insert the remaining vertices into $R$, adding the edges of $M^B$ to $M^R$. Once all bins in $X$ are processed,  $M^R$ remains a perfect matching over the set $R$. We denote by $D'$ the set of vertices added to $D$ in this purge. Since every item captured by $X$ is matched to a bin of $X$, $\aset(X)\subseteq I(X)$, and so:
\begin{equation}\label{eq:post-cleanup-discards}
 |D'|=|X|-|I(X)|\leq |X|-|\aset(X)|=h(X)<\alpha_j w(X)/\beta 
\end{equation}

(the last inequality follows from the definition of $\proccleanup$.) The purge reduces $|\bset|$ by $|X|$ and $|I|$ by $|I(X)|$, and it increases $|D|$ by $|D'|=|X|-|I(X)|$. Thus $|\bset|-|I|+|D|$ remains unchanged, and so does $|M^*|$.

We delete $X\cup I(X)$ from $H$, and delete the edges connecting them from $M_H$. Before deleting an edge $e$ of $H$, we read the values $x_e^i$ for all $0\leq i<j$. We now fix an index $0\leq i<j$, and show how to update the corresponding ledger $\Lambda_i$. As before, we denote by $x_e,x'_e$ the ledger values $x_e^i$ before and after the update, respectively. As in the gain-and-purge action, for every item $u\in I\setminus I(X)$ we denote by $q_u$ the sum of the values $x_e$ over all edges that connected $u$ to $X$ before the purge. Let $e_u=(u,B)\in M_H$ be the unique matching edge incident to $u$. We set $x'_{e_u}=x_{e_u}+q_u$, and increase the level-$i$ debt of $B$ by $q_u$. For every other surviving edge $e$ of $H$, we set $x'_e=x_e$. As before, every remaining item still sends one unit to its neighboring bins, and for each surviving bin $B$, the increase in $\load^i(B)$ is bounded by the increase in $\debt^i(B)$. Therefore, Properties~\ref{ledger:level-item} and~\ref{ledger:level-bin} continue to hold, and, if $i\geq 1$, all ledger values remain integral multiples of $1/\beta$.

Before the purge, $\load(X)=|X|-\gap(X)$ held by definition, and every item in $\aset(X)$ contributed $1$ to $\load(X)$. Therefore:

\[\sum_{u\in I\setminus I(X)}q_u\leq \load(X)-|\aset(X)|=|X|-\gap(X)-|\aset(X)|= h(X)-\gap(X).\] 

By summing Property~\ref{ledger:level-bin} over all bins in $X$, we get that, prior to the update:

\[\sum_{B\in X}\debt^i(B)\geq \frac{\alpha_i\cdot w(X)}{\beta}-\gap(X).\]

Notice that after the update, the bins in $X$ no longer contribute to the level-$i$ debt, while the total debt of the remaining bins grew by at most $\sum_{u\in I\setminus I(X)}q_u\leq h(X)-\gap(X)$. Therefore:

\begin{equation}\label{eq:ledger-purge-debt}
 \Phi'_i-\Phi_i=\sum_{u\in I\setminus I(X)}q_u-\debt(X)\leq h(X)-\alpha_i w(X)/\beta .
\end{equation}

Since, from the definition of \proccleanup,  $h(X)<\alpha_j w(X)/\beta$ and $\alpha_i-\alpha_j=j-i$, we obtain
\begin{equation}\label{eq:post-cleanup-debt-drop}
 \Phi_i-\Phi'_i>(j-i)w(X)/\beta .
\end{equation}
As in the gain-and-purge action, for each $0\leq i<j$, we compute the sums $q_u$ by inspecting every edge $\hat e$ connecting a bin in $X$ to an item $u\in I\setminus I(X)$ and reading its value $x_{\hat e}$ from the ledger value oracle before the edge is deleted. We report to $\DS_i$ the deletion of every edge of $H$ incident to $X\cup I(X)$, followed by the deletion of the vertices of $X\cup I(X)$. For each item $u$ with $q_u>0$, we query the matching oracle for $M_H$ at $u$ to obtain $e_u=(u,B)$, and we report to $\DS_i$ the new value $x^i_{e_u}$ of the edge $e_u$ once, after all the deletions above have been reported.

Thus, if $k$ edges are deleted from $H$, at most $k$ items have $q_u>0$, and the number of reports at each level $0\leq i<j$ is $O(k+|X|)$, since $|I(X)|\leq |X|$. There are at most $2w(X)$ vertices in the purged bins and at most $|X|$ purged items. Since $G$ has maximum degree three, these vertices are incident to $O(w(X))$ edges of $G$, so $k=O(w(X))$. The time required to update the $i$th ledger and produce its reports is therefore $\tilde O(w(X))$. Including the matching queries and the time to compute the matchings $M^B$ by \Cref{claim: deficient matching}, the purge takes $\tilde O(jw(X))$ time. Checking whether any $\Phi_i$ has reached its threshold takes $O(L)$ time. Thus the bounds in Section~\ref{subsec:ledger-action-updates} cover the given phase action and the accounting update, with an additional $\beta\tau_j n^{o(1)}+\tilde O(jw(X))$ time if $\proccleanup(j)$ is called and returns $X$, by \Cref{thm: cleanup} and the purge bound above.

\subsection{Data Structures \texorpdfstring{$\DS_i$ for $i>0$}{DS(i) for i>0} and the Forest Update Step}\label{subsubsec: forest update step}

In order to implement data structures $\DS_i$, for $i>0$, we will use a forest family data structure that we define next. 

\begin{unnumbereddefinition}[Forest family data structure]
The data structure maintains a family $\fset_1,\ldots,\fset_L$ of initially empty forests. Each forest has at most $n$ vertices, and every vertex of each forest is either a bin or an item. For each $1\leq i\leq L$, every edge $e\in E(\fset_i)$ connects an item to a bin and is associated with a cost $c_i(e)$. We denote by $\hat\fset_i$ the forest obtained from $\fset_i$ by deleting the edges incident to items of degree $3$ in $\fset_i$. An isolated vertex is its own root, and every other tree is rooted at a bin. Every tree of $\hat \fset_i$ that contains a bin is rooted at the bin with the smallest identifier.

The data structure supports the following operations, for a given forest $\fset_i$:
\begin{itemize}
\item Insert or delete an isolated vertex.
\item Insert an edge $e=(u,B)$ of given cost, where the item $u$ and the bin $B$ lie in distinct trees of $\fset_i$. The new tree retains the root of the tree that contained $B$.
\item Delete an edge $e$ from $\fset_i$. Let $T\in\fset_i$ be the tree that initially contained $e$, and let $r(T)$ be its root. Let $T'$ and $T''$ be the resulting trees, with $T'$ containing $r(T)$. The root of $T'$ remains $r(T)$. If $T''$ contains a bin, then we select the bin of $T''$ with smallest identifier as its root; otherwise, $T''$ consists of a single item, which becomes its root.
\item Given an edge $e$, test whether $e$ lies in $\fset_i$ and, if so, read or change its cost. 

\item Given a vertex $v$, test whether $v$ lies in $\fset_i$ and, if so, list all edges of $\fset_i$ incident to $v$.
\item Given a vertex $v\in V(\fset_i)$, return the root of the tree of $\fset_i$ containing $v$, and, if it is different from $v$, return the parent-edge of $v$ in the tree. 

\item Given a bin $B$ in $\fset_i$, re-root its tree at $B$.

\item Given two bins, test whether they lie in the same tree of $\hat\fset_i$ and, if so, return the root of that tree.

\item Given an item $u$ and a bin $B$ that lie in the same tree of $\fset_i$, let $P$ be the path from $u$ to $B$. An edge in the directed path $P$ is \emph{odd} if it connects an item to a bin and \emph{even} if it connects a bin to an item. Return a minimum-cost even edge of $P$ and its cost, if such an edge exists. Add a given amount to the costs of all even edges and another given amount to the costs of all odd edges of $P$.

\item Given an integer $1\leq j\leq L$ with $j\neq i$, replace $\fset_i$ by a copy of $\fset_j$, including its edge costs and designated roots. This also replaces $\hat\fset_i$ by a copy of $\hat\fset_j$.

\item Save a copy of $\fset_i$, including its edge costs and designated roots, together with the corresponding copy of $\hat\fset_i$. A forest $\fset_j$ of the family can later be replaced by a saved copy. All copies support all operations independently, including saving further copies.
\end{itemize}

\end{unnumbereddefinition}

\begin{samepage}
\begin{lemma}\label{lem: forest data structure}
There is a deterministic algorithm that implements the forest family data structure with $O(L)$ initialization time and $\tilde O(1)$ worst-case time per operation, plus $O(1)$ time per reported edge when listing the edges incident to a given vertex.
\end{lemma}
\end{samepage}

We prove \Cref{lem: forest data structure} in Appendix~\ref{subsec:ledger-top-trees}. In the remainder of this subsection, we use the forest family data structure to implement the data structures $\DS_i$ for $1\leq i\leq L$.

\paragraph{Data structure $\DS_i$ and the ledger value oracle.}
Fix an index $1\leq i\leq L$. Data structure $\DS_i$ maintains the forest $\fset_i$ of the forest family data structure. At the beginning of every phase, $\fset_i$ is the forest from Property~\ref{ledger:level-forest}, and $c_i(e)=x^i_e$ holds for every edge $e\in E(\fset_i)$.

Recall that, over the course of the phase action and the accounting update step, the algorithm reports to $\DS_i$ every change to the graph $H$ and every explicit change to a ledger value $x^i_e$. We process the reports without changing the vertices, edges or costs of $\fset_i$. Instead, $\DS_i$ maintains a \emph{dictionary of reports} that contains one record for each vertex or edge reported in the current phase. The record indicates whether the vertex or edge currently lies in $H$. For a vertex, we also record whether it has been deleted at any point during the phase. For an edge currently in $H$, we store its endpoints and current ledger value. Upon each report, we update the corresponding record, creating one if necessary. An edge insertion replaces any previous record and initializes the ledger value to $0$ unless otherwise specified. A deletion marks the
vertex or edge as deleted from $H$.

Recall that, at the beginning of the phase, every edge of $H$ whose ledger value is positive belongs to $\fset_i$, and that every subsequent change to $H$ or to a ledger value $x^i_e$ is reported to $\DS_i$. Therefore, at all times, the ledger value $x^i_e$ of an edge $e\in E(H)$ can be computed as follows: if the dictionary of reports contains a record for $e$, then $x^i_e$ is the value stored in this record; otherwise, if $e\in E(\fset_i)$, then $x^i_e=c_i(e)$; and otherwise $x^i_e=0$.

Additionally, $\DS_i$ maintains a \emph{dictionary of loads}, that stores the value $\load^i(B)$ for every bin $B\in\bset$. When the insertion of a bin is reported, its load is set to $0$. When a report inserts an edge $e=(u,B)$, deletes it, or assigns a new value to it, we update $\load^i(B)$ by the resulting change in the ledger value of $e$; if the edge is deleted or is assigned a new value, then we first compute its ledger value before the report, as described above. Lastly, $\DS_i$ maintains the value $\Phi_i$, and a \emph{dictionary of debts} storing $\debt^i(B)$ for every bin $B\in\bset$ with $\debt^i(B)>0$; if a bin has no entry in this dictionary, then its debt is $0$. We update the dictionary and $\Phi_i$ whenever a debt changes, subtracting the debt of a deleted bin from $\Phi_i$.

All dictionaries are implemented via balanced binary search trees, that are updated via the path-copying technique described in Appendix~\ref{subsec:ledger-top-trees}. To copy a dictionary we only copy its root pointer. Each report or query takes $\tilde O(1)$ time, except that listing the $k$ bins of positive debt takes $O(1+k)$ time by traversing the dictionary of debts.

Recall that $\DS_L$ must additionally support the operations from Property~\ref{ledger: forest}, and the queries used by the efficient implementation of the bin-bin action in \Cref{subsec: efficient bin-bin}. We use $\fset_L$ to re-root trees, answer root and parent-edge queries, and list the forest edges incident to a given vertex. We use $\hat \fset_L$ for the connectivity
queries of Procedure \procpc. To find the root of the tree in $\hat \fset_L$ that contains a bin $B$, we perform a connectivity query for the pair $(B,B)$. For an item $u$ of degree 1 or 2 in $\fset_L$, we use an incident forest edge to identify a bin in the same tree of $\hat \fset_L$ as $u$ and find the root as above; an item of degree 3 in $\fset_L$ is an isolated vertex in $\hat \fset_L$.

\paragraph{Restoring the forest at a single level.}
For every edge $e\in E(H)$, we denote by $x'_e$ its ledger value $x^i_e$ immediately after the last report. We assume that Property~\ref{ledger:level-item} holds, and all values $x_e'$ are nonnegative integral multiples of $1/\beta$.

The algorithm first deletes from $\fset_i$ every edge with a record in the dictionary of reports. Next, every vertex of $\fset_i$ whose record indicates that it was deleted from $H$ is deleted from $\fset_i$; note that every such vertex is now isolated, since all its incident edges were reported. Every vertex in $V(H)\setminus V(\fset_i)$ is then inserted into $\fset_i$ as an isolated vertex. We now have $V(\fset_i)=V(H)$ and $E(\fset_i)\subseteq E(H)$. Let $E'$ be the set of edges $e\in E(H)$ with $x'_e>0$ that have a record in the dictionary of reports. Observe that currently no edge of $E'$ lies in $\fset_i$, while every edge $e\in E(H)\setminus E'$ with $x'_e>0$ lies in $\fset_i$. We discard all records except those of the edges of $E'$.

The algorithm then processes the edges of $E'$ one by one. Consider an edge $e=(u,B)\in E'$, where $u$ is an item and $B$ is a bin. If $u$ and $B$ lie in different trees of $\fset_i$, then we insert $e$ into $\fset_i$ with cost $x'_e$. Assume now that $u$ and $B$ lie in the same tree of $\fset_i$, and let $P$ be the path from $u$ to $B$ in this tree. Recall that an edge of $P$ is even if $P$ traverses it from a bin to an item, and odd otherwise. Let $\eta$ be the minimum of $x'_e$ and the costs of all even edges of $P$; if $P$ contains no even edges, then $\eta=x'_e$. We decrease the cost of every even edge of $P$ by $\eta$, increase the cost of every odd edge of $P$ by $\eta$, and set the value in the record of $e$ to $x_e'-\eta$. If $x'_e-\eta=0$, then the edge $e$ is not inserted into $\fset_i$. Otherwise, $\eta$ is the cost of some even edge $e'$ of $P$, whose cost is now $0$. We delete $e'$ from $\fset_i$ and insert $e$ with cost $x'_e-\eta$; other edges whose cost became $0$ remain in $\fset_i$. Finally, in all cases, we delete the record of $e$ from the dictionary of reports.

Since $P$ starts and ends with an odd edge, the changes alternate in sign around $P\cup \{e\}$. Thus every item still sends one unit, and the load of every bin remains unchanged. By the choice of $\eta$, all values remain nonnegative integral multiples of $1/\beta$.

Throughout the algorithm, the unprocessed edges of $E'$ are precisely the edges of positive ledger value outside $\fset_i$, and each such edge $e$ retains its original ledger value $x_e'$. Indeed, this holds initially by the discussion above. Processing an edge $e$ affects only $e$ and forest edges, and removes only edges of value $0$ from the forest. Thus, once all edges of $E'$ are processed, every edge of positive ledger value lies in $\fset_i$, with cost equal to its ledger value. By Property~\ref{ledger:level-item}, every item is incident to such an edge, so every tree contains a bin and is rooted at a bin. This proves Property~\ref{ledger:level-forest}.

The above \emph{forest restoration algorithm} uses $O(1)$ forest operations per record. By \Cref{lem: forest data structure}, processing $s$ reports and restoring the forest takes $\tilde O(1+s)$ time.

\paragraph{Forest updates after the accounting update.}
We now describe the forest update step. If the cleanup procedure was not called in the current phase, then we apply the forest restoration algorithm to $\DS_i$ for each $1\leq i\leq L$ separately. Assume now that Procedure $\proccleanup(j)$ was called and returned $X$ and $\Gamma$. Recall that the new ledgers $\Lambda_j,\dots,\Lambda_L$ are identical. We construct a single \emph{common data structure} for them on $H'=H\setminus (X\cup I(X))$ during the accounting update.
\begin{itemize}
    \item If $j>1$, we copy $\DS_{j-1}$, including its forest and dictionaries, \emph{after} the post-cleanup purge reports all deletions and \emph{before} it reports any increases in the values of the matching edges $e_u$ (see \Cref{subsubsec cleanup and purge}). If $X= \emptyset$, we copy $\DS_{j-1}$ when the cleanup procedure returns. The copy therefore retains the ledger value $x_e^{j-1}$ for every $e\in E(H')$ before the post-cleanup purge.
    \item If $j=1$, we start with a copy of the empty forest saved at initialization and insert all vertices of $H'$.  For each remaining item, we query the matching oracle for $M_H$ and insert its matching edge with cost $1$. The matched bins have load $1$ and all other bins have load $0$.
\end{itemize}

In either case, we report to the common data structure the values $x_e^j$ returned for all $e\in \Gamma$. We use an empty dictionary of debts, and set the total debt to $0$. From \Cref{def: cleanup proc}, the common data structure now implements the ledger value oracle for levels $j,\dots,L$.

In the forest update step, we restore $\fset_i$ for every $1\leq i<j$ using all reports that $\DS_i$ received in the current phase, including the reports of the post-cleanup purge. For levels $j,\dots,L$, we restore the forest of the common data structure once and replace $\DS_j,\dots,\DS_L$ by independent copies of the resulting common data structure. Thus, the ledgers $\Lambda_j,\dots,\Lambda_L$ remain identical after the forest update step, and $\Phi_i=0$ for every $j\leq i\leq L$.

\paragraph{Matching oracle for $M_H$.} \label{subsec:matching-oracle}

Recall that $\fset=\fset_L$ defines $M_H$ at the beginning of a phase as described in Section~\ref{subsec:ledger-uses}: every item selects the edge of $\fset$ connecting it to a child-vertex that appears first in the fixed ordering of the edges of $H$. A \emph{forest query} returns the edge of this matching incident to a given vertex $v$. If $v$ is an item, then we compute its parent-edge, and we inspect the at most three edges of $\fset$ incident to $v$. The edges other than the parent-edge connect $v$ to its child-vertices; among them, we return the one that appears first in the fixed ordering. If $v$ is a bin, we report that $v$ is free if it is the root; otherwise, we compute the edge selected by its parent item, returning the edge if it is incident to $v$, and reporting that $v$ is free otherwise.

Procedure \procpc performs all re-rootings before explicitly reassigning any item, so the forest queries account for all re-rootings. We record subsequent changes in a dictionary $\rho$, initially empty at the beginning of each phase. Whenever we explicitly match $u$ to $B'$ via an edge $e$, we set $\rho(u)=\rho(B')=e$. This covers both a reserve peeling, where $e$ corresponds to the edge removed from $M^R$, and a reassignment in Procedure \procpc, where we additionally set $\rho(B)=\bot$ for the bin $B$ that becomes unmatched.

When a consolidation creates a new bin $B^*$, we set $\rho(B^*)=\bot$. Indeed, let $B$ be the bin that became free when its tree was re-rooted, and let $(J,J')$ be the cut that Procedure $\procpc$ returned. Since $(B,t)$ is the only edge leaving $J$, every bin of $J$ other than $B$ is matched to an item that the consolidation absorbs into $B^*$, so $B^*$ is a free bin. A gain removes two free bins, and a post-cleanup purge removes bins together with the items matched to them, so neither requires an update to $\rho$.

When the phase action is completed, we save a copy $\fset^*$ of $\fset$, together with the roots of its trees. To answer a query at a vertex $v$ of the current graph $H$, we return $\rho(v)$ if it exists. Otherwise, we perform the forest query at $v$: during the phase action, the forest query is performed in the forest $\fset$ with its current roots, and after the phase action it is performed in the forest $\fset^*$. After a purge, we determine the parent of a bin and the edge selected by that parent in $\fset^*$ even if the parent was purged. If Procedure $\proccleanup(1)$ is called,  then we keep the dictionary $\rho$ and the forest $\fset^*$ available while the initial forest of the common data structure is constructed. Once the forest update step is completed, we discard the dictionary $\rho$ and the forest $\fset^*$, and the new forest $\fset_L$ defines $M_H$ for the next phase.

Each query uses one dictionary lookup and $O(1)$ forest operations, which takes $\tilde O(1)$ worst-case time by \Cref{lem: forest data structure}. The time required for the re-rootings and the updates of the dictionary $\rho$ is charged to the phase action.

\paragraph{Running time in one phase.}
Let $p$ be the maximum number of reports sent to any $\DS_i$ for $1\leq i\leq L$ before the cleanup procedure is called. If Procedure $\proccleanup(j)$ is called, let $p'$ be the number of the deletions of vertices and edges that the post-cleanup purge performs, plus the maximum number of assignments that the purge reports at any single level $1\leq i<j$; if $j=1$, then only the deletions contribute to $p'$. If the cleanup procedure is not called in the phase, we set $p'=0$ and $\Gamma=\emptyset$.

The phase action and the post-cleanup purge contribute at most $O(p+p')$ reports to the data structure of each level. If the cleanup procedure is called at level $j$, the common data structure inherits $O(p+p')$ report records and receives $O(|\Gamma|)$ further reports. Restoring its forest once takes $\tilde O (1+p+p'+|\Gamma|)$ time, and copying the data structure takes $O(1)$ time per level. Thus the total time to process the reports and perform the forest update step in a single phase is

\begin{equation}\label{eq: forest update time per phase}
\tilde O\bigl(L(1+p+p')+|\Gamma|\bigr),
\end{equation}
with an additional $\tilde O(n)$ time if $j=1$ to construct the initial forest.

\subsection{Implementing Data Structure \texorpdfstring{$\DS_0$}{DS(0)}}\label{subsec:ledger-rebalancing-interface}

The proof of the following theorem is deferred to Section~\ref{sec:ledger-rebalance}.

\begin{theorem}[Data structure $\DS_0$]\label{thm:ledger-rebalance}
There is a deterministic implementation of $\DS_0$, including Procedure $\mathsf{ProcRebalance}$, with the following guarantees throughout the execution of our algorithm. Let $P$ denote the number of updates that were reported to $\DS_0$ so far. As long as $P\leq n^2$ and $\Phi_0<\tau_0$ hold, the ledger $\Lambda_0$ that $\DS_0$ maintains satisfies Properties~\ref{ledger:level-item} and~\ref{ledger:level-bin} after every ledger update and after every call to $\mathsf{ProcRebalance}$, and the total running time of $\DS_0$, including initialization, ledger value queries and all calls to $\mathsf{ProcRebalance}$, is $(P+n)\cdot n^{o(1)}$.
\end{theorem}

\paragraph{Why a permitted edge can be obtained.} Recall that reserve peeling along a permitted edge does not increase $\Phi_0$. In the remainder of this subsection we show that a permitted edge can always be obtained when it is needed; the first step of the argument, Inequality~\eqref{eq:boundary-surplus}, is also used in the proof of \Cref{thm:ledger-rebalance} in Section~\ref{sec:ledger-rebalance}, and the remainder is only provided for intuition.

Suppose that $\deficit(M)\geq\Delta$, that there is no bin-bin edge, and that $|M^*|-|M|<\floor{n/(4\beta)}$. Recall that $|D|\leq\Delta/2$. We show that some boundary edge can be made permitted by rebalancing the top ledger.

Let $T$ be the set of bins incident to a boundary edge. We first show that every set $X$ of bins containing $T$ has large Hall surplus. Fix a maximum matching in $G$. Every bin outside $X$ is odd and has no edge to the reserve or to another bin. Therefore, the matching either leaves a vertex of the bin exposed or matches a vertex of the bin to a vertex in $D$ or to an item outside $\aset(X)$. Distinct bins account for distinct vertices. Since the matching leaves $n-2\nu(G)$ vertices exposed, we get
\[
  |\bset|-|X|\leq n-2\nu(G)+|D|+|I|-|\aset(X)|.
\]
Rearranging and using \eqref{eq:deficit}, we obtain
\begin{equation}\label{eq:boundary-surplus}
  h(X)\geq |\bset|-|I|-(n-2\nu(G))-|D|
  =2\deficit(M^*)-2|D|
  \geq \Delta-2(|M^*|-|M|).
\end{equation}
Since $|M^*|-|M|<n/(4\beta)$, $w(X)+2|T|\leq 3n$, and $\alpha_0=\ceil{\sqrt{\log n}}+1$, the choice of $c$ in \eqref{eq:augmentation-budget} gives $\beta h(X)\geq\beta (\Delta-2(|M^*|-|M|))>\alpha_0(w(X)+2|T|)$. In particular, $T\neq\emptyset$, since otherwise we could take $X=\emptyset$.

Keep the level-$0$ debts fixed. By Property~\ref{ledger:level-bin}, the maximum allowed load of each bin $B$ is $C_B=1+\debt^0(B)-\alpha_0 w_B/\beta$. Our goal is to make enough room for a peel at some bin in $T$, with the freedom to choose the bin after rebalancing. To exploit this flexibility, we add an auxiliary item of demand $2\alpha_0|T|/\beta$ adjacent to all bins in $T$. By max-flow min-cut, the item demands can be assigned fractionally to the bins if, for every set $X$ of bins, the total demand of the items captured by $X$ is at most $\sum_{B\in X}C_B$. The current ledger already guarantees this for the original items. The auxiliary item is captured only when $T\subseteq X$, in which case our bound on $h(X)$ gives
\[
  |\aset(X)|+\frac{2\alpha_0|T|}{\beta}\leq |X|-\frac{\alpha_0w(X)}{\beta}  \leq\sum_{B\in X}C_B.
\]
Thus, such an assignment exists, in which some bin $B\in T$ receives at least $2\alpha_0/\beta$ from the auxiliary item. Removing that item leaves a valid top ledger with $\gap^0(B)+\debt^0(B)\geq\alpha_0(w_B+2)/\beta\geq \alpha_0w_B/\beta+(\alpha_0+2)/\beta$, so every boundary edge incident to $B$ is permitted.

The residual network of the current ledger describes how to make room at a bin of $T$. Along a residual path, each item redirects the same amount of flow from the preceding bin to the next. This frees capacity at the first bin and consumes spare capacity at the last, while leaving all intermediate bin loads unchanged.

Computing a feasible assignment from scratch in every call to $\mathsf{ProcRebalance}$ would be too expensive. Instead, the data structure $\DS_0$ maintains the top ledger together with a potential function over its flow values and the unused capacities of the bins. It repeatedly shifts load along combinations of residual paths and cycles that increase the potential, until enough room is created at some bin of $T$. In Section~\ref{sec:ledger-rebalance}, we use \eqref{eq:boundary-surplus} to show that if no such progress is possible while no bin of $T$ has enough room, then either $\deficit(M)<\Delta$ or the gain target \eqref{eq:gain-target} has been reached.

\subsection{The Algorithm and Running Time Analysis}\label{subsec:entire-ledger-algorithm}

We are now ready to complete the description of the algorithm for \Cref{thm: main technical}. Recall that we have already handled the case $\Delta\leq 8c\sqrt{\log n}$. As in the algorithm from Section~\ref{sec: inefficient}, we initialize the set $\bset$ to contain, for every vertex $v$ that is exposed in $M$, a singleton bin $\set{v}$, and we set $I=D=\emptyset$. All remaining vertices are added to $R$, and we let $M^R=M$. We initialize the ledgers and the forests $\fset_1,\ldots,\fset_L$ in time $\tilde O(n)$, as described at the beginning of this section. The time to initialize $\DS_0$ is included in the bound of \Cref{thm:ledger-rebalance}.
Over the course of the algorithm, we maintain a list $E^*$ of all bin-bin edges, that is, of all edges of $G$ whose endpoints lie in distinct bins. For each edge of $G$, we store a pointer to its entry in the doubly linked list $E^*$, or a null pointer if it does not lie in $E^*$. We initialize the list by inspecting every edge of $G$ in $O(n)$
time (since $G$ has maximum degree three). We then perform phases, as long as $|M^*|<|M|+\floor{\frac{n}{4\beta}}$.
We now provide the description of a single phase.

Assume first that $E^*\neq\emptyset$ holds at the beginning of the phase. Let $e\in E^*$ be any bin-bin edge, and let $B,B'\in \bset$ be the two corresponding bins. We delete $e$ from $E^*$, and then perform the corresponding bin-bin action.

If the action is gain-and-purge, then $B$ and $B'$ are both deleted from $\bset$; we delete all their incident edges from $E^*$ as well, in time $\tilde O(|B|+|B'|)$. If $|M^*|\geq |M|+\floor{n/(4\beta)}$ holds after the gain, we terminate the algorithm and return $M^*$. Otherwise, we update the ledgers as described in Section~\ref{subsec:ledger-action-updates}.

If the action is consolidation, and $X$ is the corresponding set of bins, with $B_{\max}\in X$ a maximum-cardinality bin and $B^*$ the new bin obtained after the consolidation, then we inspect the vertices of $B^*\setminus B_{\max}$ and their incident edges in $G$, and update $E^*$ as needed. This can be done in time $\tilde O(|B^*\setminus B_{\max}|)$. We then update the ledgers as described in Section~\ref{subsec:ledger-action-updates}.

Assume now that, at the beginning of the phase, $E^*=\emptyset$ held. Then we call the operation $\mathsf{ProcRebalance}$ of $\DS_0$. If the procedure returns ``FAIL'', we terminate the algorithm and return $M^*$. Otherwise, let $(v,y)$ be the boundary edge that the procedure returns, with $v\in S$ and $y\in R$, and let $(y,z)\in M^R$ be the corresponding matching edge. We perform the reserve peeling action via $(v,y)$, that adds the bin $\set{z}$ to $\bset$. We then inspect all edges incident to $z$ in $G$ and update $E^*$ as needed; the latter can be done in $\tilde O(1)$ time.  We then update the ledgers as described in Section~\ref{subsec:ledger-action-updates}.

As our next step we check whether, for some $0<i\leq L$, $\Phi_i\geq\tau_i$ holds. If so, we let $j$ be the smallest such index. We call Procedure $\proccleanup(j)$, whose running time, from \Cref{thm: cleanup}, is $\beta\tau_j\cdot n^{o(1)}$. We then perform a post-cleanup purge, together with the update to ledgers $\Lambda_0,\ldots,\Lambda_{j-1}$ as described in \Cref{subsubsec cleanup and purge}. Let $X$ denote the set of bins that Procedure $\proccleanup(j)$ returns and let $I(X)$ be the corresponding set of their matched items; recall that all bins in $X$ and all items in $I(X)$ are purged. For every bin $B\in X$, we delete all edges incident to $B$ from $E^*$; this can be done in time $\tilde O(\sum_{B\in X}|B|) = \tilde O(w(X))$. From the analysis in  \Cref{subsubsec cleanup and purge}, the total running time of this step, excluding the running time of Procedure $\proccleanup(j)$, is $\tilde O(1+w(X))$.

Lastly, we perform the forest update step, as described in
Section~\ref{subsubsec: forest update step}. 

 Recall the parameters $p$ and $p'$ from Section~\ref{subsubsec: forest update step}: $p$ is the largest number of reports that are sent to a data structure $\DS_i$ with $1\leq i\leq L$ during the ledger update that follows the phase action, before any call to $\proccleanup$, and $p'$ is the corresponding number for the post-cleanup purge. Recall also that, if Procedure $\proccleanup(j)$ was called, then $X$ is the set of bins and $\Gamma$ is the set of edges that it returned, and that $p'\leq O(w(X))$. If Procedure $\proccleanup$ was not called, then we set $p'=0$, $\Gamma=\emptyset$, and $X=\emptyset$.

From the analysis in Section \ref{subsubsec: forest update step} (see Equation~\eqref{eq: forest update time per phase}), the total running time of the forest update step is
$\tilde O\bigl(1+p+p'+|\Gamma|\bigr)$, with an additional
$\tilde O(n)$ time if Procedure $\proccleanup(1)$ was called.
From the discussion in Section~\ref{subsec:ledger-action-updates}, $p\leq O(1)$ if the phase action is a reserve peeling, $p\leq O(\beta)$ if it is a gain-and-purge, and $p\leq O(|B^*\setminus B_{\max}|)$ if it is a consolidation.

\paragraph{Running time of a single phase.}
We now summarize the running time of a single phase, excluding the time required to maintain $\DS_0$ and the time to compute $M^*$ if the algorithm terminates. With these exclusions, a phase in which $\mathsf{ProcRebalance}$ returns ``FAIL'' takes $O(1)$ time. From the above discussion, and from the analysis in Section~\ref{subsec:ledger-action-updates}, if Procedure $\proccleanup$ is not called in the phase, then the running time of the phase is bounded by:

\begin{itemize}
	\item $\tilde O(1)$, if the phase action is a reserve peeling;
	\item $\tilde O(\beta)$, if the phase action is a gain-and-purge; and
	\item $\tilde O(|B^*\setminus B_{\max}|)$, if the phase action is a consolidation.
\end{itemize}

If Procedure $\proccleanup(j)$ is called in the phase, and $X$ is the set of bins that it returns, then the running time of the phase increases by $\beta\tau_j\cdot n^{o(1)}+\tilde O(w(X))$; this includes the running time of the procedure itself, of the post-cleanup purge, and of the resulting additional work in the forest update step. Indeed, from Definition~\ref{def: cleanup proc}, $|\Gamma|\leq\beta\tau_j n^{o(1)}$, and, if $j=1$, then the additional $\tilde O(n)$ time to construct the initial forest is also bounded by $\beta\tau_1 n^{o(1)}$, since $\beta\tau_1\geq n^{1-1/L}$ and $n^{1/L}=n^{o(1)}$.

\paragraph{Running time of the algorithm.}
We denote by $\ngain$ and $\npeel$ the total numbers of gain-and-purge and reserve peeling actions performed by the algorithm, respectively. We say that a vertex of $G$ is \emph{purged} whenever it is moved from $S\cup I$ to $R\cup D$. We denote by $\npurge$ the total number of vertices purged over the course of the algorithm, counting repetitions. For all $1\leq i\leq L$, we denote by $N_c^i$ the total number of calls to $\proccleanup(i)$.

Consider a consolidation that creates a bin $B^*$, and let $B_{\max}$ be a bin of largest cardinality among the bins being consolidated. We define the \emph{cost} of the consolidation to be $|B^*\setminus B_{\max}|$, and we denote by $C$ the sum of the costs of all consolidations.

Whenever a post-cleanup purge is performed with a set $X$ of bins, all vertices in the bins of $X$ are purged. Since $w(X)\leq\sum_{B\in X}|B|$, the sum of the values $w(X)$ over all such purges is at most $\npurge$. Apart from initializing $\DS_0$, the initialization of the algorithm takes time $\tilde O(n)$. 

When the algorithm terminates, we compute the final matching $M^*$ as described in Section~\ref{sec: combinatorial DS}. For every item $u\in I$, we query the matching oracle for an edge of $M_H$ incident to $u$ and let $e_u$ be the corresponding edge of $G$. For every bin $B\in \bset$, we compute the matching $M^B$ in time $\tilde O(|B|)$ via the algorithm from \Cref{claim: deficient matching}. Since each query takes $\tilde O(1)$ time and the bins are disjoint, computing and returning the matching $M^*=M^R\cup\{e_u\mid u\in I\}\cup\bigcup_{B\in\bset}M^B$ takes $\tilde O(n)$ time.

Let $P$ be the total number of updates reported to $\DS_0$. The argument in Section~\ref{subsec:ledger-action-updates} shows that a gain produces $O(\beta)$ reports, a reserve peeling produces $O(1)$ reports, and a consolidation produces $O(|B^*\setminus B_{\max}|)$ reports. From the analysis of the post-cleanup purge operation in Section~\ref{subsubsec cleanup and purge}, the number of reports it produces for $\DS_0$ is bounded by $O(w(X))$, where $X$ is the set of bins purged by the operation. Since the sum of $w(X)$ over all such purges is at most $\npurge$, we get
\[
 P=O\bigl(\beta\ngain+\npeel+C+\npurge\bigr).
\]
Each level-$0$ ledger value query in these updates reads the value of an edge that is about to be deleted or assigned a new value. Each call to $\mathsf{ProcRebalance}$ is followed by a reserve peeling, except possibly the final call. It follows from \Cref{thm:ledger-rebalance} that the total time required to maintain $\DS_0$ is $(P+n)\cdot n^{o(1)}$. Altogether, the total running time of the algorithm is at most
\begin{equation}\label{eq: runtime by operations}
 (P+n)\cdot n^{o(1)}+\tilde O\bigl(\beta\ngain+\npeel+\npurge+C\bigr)
 + n^{o(1)}\sum_{j=1}^L N_c^j\,\beta\tau_j.
\end{equation}

We next bound the parameters in Equation~\eqref{eq: runtime by operations}, starting with $\ngain$.

\begin{observation}\label{obs: number of gains}
$\ngain\leq n/(4\beta)$.
\end{observation}
\begin{proof}
Initially $M^*=M$. Every gain increases $|M^*|$ by $1$, and no other operation changes $|M^*|$. The bound follows from the stopping rule~\eqref{eq:gain-target}.
\end{proof}

The following theorem, whose proof is deferred to \Cref{subsubsec:ledger-accounting}, bounds $\npurge$.
\begin{theorem}\label{thm: purged vertices}
$\npurge\leq 2n$.
\end{theorem}

We obtain the following immediate corollary of \Cref{thm: purged vertices}.

\begin{corollary}\label{cor: number of peels}
$\npeel\leq (n+\npurge)/2=O(n)$, and for all $1\leq j\leq L$, $N_c^j\leq O\left(\frac{\alpha_j n}{\beta\tau_j}\right)$.
\end{corollary}
\begin{proof}
We start by bounding $\npeel$. Initially, $|R|\leq n$. Subsequently, a vertex may only be added to $R$ when it is purged. Since every reserve peeling action deletes two vertices from $R$, the total number of such actions is at most $(n+\npurge)/2\leq O(n)$ from \Cref{thm: purged vertices}. 

We now fix a level $1\leq j\leq L$ and bound $N_c^j$. Recall that initially, $\Phi_j=0$ holds. Each gain followed by a ledger update increases $\Phi_j$ by at most $2$. By \Cref{obs: number of gains}, their total contribution to the increase in $\Phi_j$ is at most $2\ngain\leq n/(2\beta)$. Every reserve peeling action increases $\Phi_j$ by $\alpha_j/\beta$, so the total increase to $\Phi_j$ over the course of the algorithm due to reserve peeling is bounded by $\alpha_j\cdot \npeel/\beta\leq O(\alpha_j\cdot n/\beta)$. A consolidation leaves $\Phi_j$ unchanged. Neither Procedure $\mathsf{ProcRebalance}$ nor the forest update step changes the level-$j$ debt of any bin. 

Consider now a call to Procedure $\proccleanup(j')$, for some $1\leq j'\leq L$, together with the post-cleanup purge that follows it. If $j'\leq j$, then the procedure sets $\Phi_j=0$, and the post-cleanup purge does not modify the ledger $\Lambda_j$. Otherwise, the procedure does not modify the ledger $\Lambda_j$, and, from Inequality~\eqref{eq:post-cleanup-debt-drop}, the post-cleanup purge does not increase $\Phi_j$. 
Altogether,  the total increase in the value of $\Phi_j$ over the course of the entire algorithm is bounded by 
$O(\alpha_j\cdot n/\beta)$.

At the same time,  each call to $\proccleanup(j)$ reduces it from at least $\tau_j$ to zero. Therefore $N_c^j\leq O\left(\frac{\alpha_j\cdot n}{\beta\cdot \tau_j}\right )$, as required.
\end{proof}

\begin{corollary}\label{cor: consolidation cost}
The total cost $C$ of all consolidations is $O(n\log n)$.
\end{corollary}
\begin{proof}
	Consider any vertex $v\in V(G)$. Let $\iset(v)$ be a collection of disjoint intervals of the time line defined as follows: for every maximal time interval $J$ during which $v$ lay in $I\cup S$, we add $J$ to $\iset(v)$. Note that $|\iset(v)|$ is bounded by the number of times that $v$ was purged, plus $2$. For every interval $J\in \iset(v)$, we view the vertex $v$ that lay in $I\cup S$ during $J$ as a distinct copy of $v$, that we denote by $v^J$. Consider now the collection $Z=\set{v^J\mid v\in V(G),J\in \iset(v)}$ of all such copies. From our discussion and from \Cref{thm: purged vertices}, $|Z|\leq 2n+\npurge\leq O(n)$.

	Consider now a single consolidation action performed on a set $X$ of bins. As before, we let $B_{\max}\in X$ denote the largest cardinality bin, and we denote by $B^*$ the new consolidated bin. Recall that the cost of the action is $|B^*\setminus B_{\max}|$; for every vertex $v\in B^*\setminus B_{\max}$ we \emph{charge} the current copy of $v$ (that is, copy $v^J$ where $J$ contains the time slot when the consolidation action is executed) one unit for this action. Clearly, $C$ is the total charge to all vertices of $Z$. We now show that, for every vertex $v^J\in Z$, the total charge to $v^J$ is bounded by $O(\log n)$. It will then follow that $C\leq O(n\log n)$.
	
	From now on we fix a vertex $v^J\in Z$. During the time interval $J$, whenever $v^J$ was charged one unit, it participated in a consolidation action, following which the cardinality of the bin to which it belonged increased by at least a factor $2$ (except for the first time, where it may have lain in $I$ and joined a newly consolidated bin). It is then easy to verify that the total charge to $v^J$ is at most $O(\log n)$.
\end{proof}

These bounds also give $P=O(n\log n)$, so $(P+n)\cdot n^{o(1)}=n^{1+o(1)}$; in particular, since $n\geq 2\Delta>16c$ and $c$ is a sufficiently large constant, $P\leq n^2$ holds, as required by \Cref{thm:ledger-rebalance}. Substituting the bounds of \Cref{obs: number of gains}, \Cref{thm: purged vertices}, \Cref{cor: number of peels} and \Cref{cor: consolidation cost} into Equation~\eqref{eq: runtime by operations}, we obtain a total running time of
\[
 n^{1+o(1)}+\tilde O\bigl(n/4+n+n\log n\bigr)
 +n^{o(1)}\cdot O\biggl(n\sum_{j=1}^L\alpha_j\biggr)
 =n^{1+o(1)},
\]
since $\sum_{j=1}^L\alpha_j\leq L^2=O(\log n)$.

\subsubsection{Bounding the Discarded Set and Completing the Proof}\label{subsubsec:ledger-accounting}

\begin{claim}\label{claim: top ledger debt}
Throughout the algorithm, $\Phi_0<\tau_0$ and $|D|\leq\Delta/2$ hold. The total weight of the bins purged by post-cleanup purges, counting repetitions, is less than $n/2$.
\end{claim}
\begin{proof}
	We start by showing that, throughout the algorithm,  $\Phi_0<\tau_0$ holds. Recall that initially, $\Phi_0=0$. From our discussion in Section~\ref{subsec:ledger-action-updates}, the ledger update following a gain-and-purge action increases $\Phi_0$ by at most $2$, while a consolidation and a reserve peeling leave $\Phi_0$ unchanged. Procedures $\mathsf{ProcRebalance}$, $\proccleanup$, and the forest update do not change the level-$0$ debts of the bins and therefore they do not change $\Phi_0$.

Recall that, by Inequality~\eqref{eq:post-cleanup-debt-drop}, a post-cleanup purge of a non-empty set $X$ of bins decreases $\Phi_0$ by more than $w(X)/\beta$. Therefore, the total increase in $\Phi_0$, over the course of the entire algorithm, is at most $2\ngain\leq n/(2\beta)$  (from \Cref{obs: number of gains}), and so $\Phi_0\leq n/(2\beta)<\tau_0$ holds throughout the algorithm. 

Next, we show that the total weight of the bins purged by post-cleanup purges, counting repetitions, is less than $n/2$.
Since $\Phi_0$ is nonnegative, its total decrease over the course of the algorithm is also bounded by $n/(2\beta)$. Since, as noted already, a post-cleanup purge of a non-empty set $X$ of bins decreases $\Phi_0$ by more than $w(X)/\beta$, the sum of the weights $w(X)$ over all sets $X$ of bins that were purged via post-cleanup purges is less than $n/2$.

We now show that $|D|\le \Delta/2$ always holds. Recall that initially $D=\emptyset$, and only post-cleanup purges add vertices to $D$. By Inequality~\eqref{eq:post-cleanup-discards}, a purge at level $j$ with a set $X$ of bins adds at most $\alpha_j w(X)/\beta\leq Lw(X)/\beta$ vertices to $D$. Summing over all such purges gives $|D|\leq Ln/(2\beta)\leq\Delta/2$, since  $\beta=\ceil{\frac{cn\sqrt{\log n}}{\Delta}}$ and $L=\ceil{\sqrt{\log n}}$.
\end{proof}

We are now ready to complete the proof of \Cref{thm: purged vertices}.

\begin{proofof}{\Cref{thm: purged vertices}}
	Recall that a vertex may only be purged via a gain-and-purge action, or via a post-cleanup purge. Consider first a gain-and-purge action on bins $B$ and $B'$. It moves all vertices of $B\cup B'$ into the reserve and purges no items. From \Cref{obs:ledger-degree-weight}, $w_B,w_{B'}\leq\beta$ at the beginning of the phase, so this action purges $|B|+|B'|<4\beta$ vertices. Since $\ngain\leq n/(4\beta)$ by \Cref{obs: number of gains}, at most $n$ vertices are purged by all gain-and-purge actions combined.
	
	Consider now a post-cleanup purge with a set $X$ of bins. Since, for every bin $B\in \bset$, $|B|=2w_B-1$, the total number of vertices lying in the bins of $X$ is at most $2w(X)-|X|$. In addition, the purge removes the items matched to the bins of $X$, whose number is bounded by $|X|$. Therefore, this purge moves at most $2w(X)$ vertices from $S\cup I$ to $R\cup D$. By \Cref{claim: top ledger debt}, the sum of $w(X)$ over all post-cleanup purges is less than $n/2$, so these purges account for at most $n$ vertices. Together the two bounds give $\npurge\leq 2n$, counting repetitions.
\end{proofof}

\paragraph{Completing the proof of Theorem~\ref{thm: main technical}.} It is now immediate to verify that, at the beginning of every phase, all ledgers are perfect. Indeed, initially all ledgers are perfect. Suppose they are perfect at the beginning of a phase. Then the ledger values of $\Lambda_L$ define a valid ledger for $H$, as defined in Section~\ref{subsec:ledger-uses}, and so the Main Invariant holds, as required by the bin-bin action. If $\mathsf{ProcRebalance}$ is called, then $\Lambda_0$ is valid, no bin-bin edge is available, and $|D|\leq\Delta/2$, as required. If the phase continues after its action, $M_H$ matches every item, and the ledger update restores Properties~\ref{ledger:level-item} and~\ref{ledger:level-bin} at every level; for the top ledger $\Lambda_0$, whose values $\DS_0$ may perturb, this is guaranteed by \Cref{thm:ledger-rebalance}. If $\proccleanup(j)$ is called, then $\Phi_0<\tau_0$ and the choice of $j$ ensure that $\Lambda_0,\ldots,\Lambda_{j-1}$ are valid, as required by \Cref{def: cleanup proc}. The cleanup and post-cleanup purge leave all ledgers valid by Section~\ref{subsubsec cleanup and purge}. If no cleanup is needed, all ledgers are already valid. The forest update then makes all ledgers perfect for the next phase. Lastly, recall that \Cref{thm:ledger-rebalance} requires that $\Phi_0<\tau_0$ and $P\leq n^2$ hold. The proofs of \Cref{claim: top ledger debt} and of the bound $P=O(n\log n)$ only rely on the validity of the ledgers before each update that the algorithm performs, so these two requirements hold by induction as well.

The algorithm terminates either when Condition~\eqref{eq:gain-target} holds after a gain or when Procedure $\mathsf{ProcRebalance}$ returns ``FAIL''. If $\deficit(M)\geq\Delta$, the definition of $\mathsf{ProcRebalance}$ allows it to return ``FAIL'' only when this condition holds. Thus in this case the matching $M^*$ returned by the algorithm has the cardinality required by \Cref{thm: main technical}.

\section{Potential-Increasing Steps}\label{sec:ipm}

The proofs of \Cref{thm:ledger-rebalance} and of \Cref{thm: cleanup}, that are provided in Sections~\ref{sec:ledger-rebalance} and~\ref{sec:ledger-cleanup}, respectively, both rely on the $\ell_1$ interior-point method ($\ell_1$-IPM). This section presents the $\ell_1$-IPM framework in the form used in these two sections. The potential function consists of logarithmic barriers and reward terms. Each IPM step either increases the potential by augmenting the flow along an approximate min-ratio cycle, or it fails, in which case no sufficiently good cycle exists. The guarantees of the data structure that performs the steps are summarized in \Cref{lem:logstep}. Its proof, that relies on the deterministic data structure of \cite{KMPS26} for maintaining approximate min-ratio cycles in dynamic graphs, is deferred to \Cref{sec:ipm-implementation}; Sections~\ref{sec:ledger-rebalance} and~\ref{sec:ledger-cleanup} can be read without it.

The $\ell_1$-IPM, that underlies the recent almost-linear time algorithms for minimum-cost flow, was introduced by Chen, Kyng, Liu, Peng, Probst Gutenberg, and Sachdeva~\cite{CKL+22}. In each iteration, the method augments the flow along an approximate \emph{min-ratio cycle}. Subsequent work~\cite{CKL+24} developed a deterministic dynamic min-ratio cycle data structure that supports arbitrary adaptive update sequences with subpolynomial amortized update time. More recently, \cite{KMPS26} obtained a simpler and faster deterministic min-ratio cycle data structure, building on the dynamic distance oracle of~\cite{KMPG24}.

\paragraph{Setting.}
Let $N$ be a sufficiently large power of two that upper bounds the size of the network, and let $\epsilon = N^{-20}$ and $\delta=N^{-10}$. (In this section and in Sections~\ref{sec:ledger-rebalance}--\ref{sec:ipm-implementation}, $N$ always denotes this parameter, rather than the directed graph defined in \Cref{sec: actions}, which is not used in these sections.) We say that a number is on the $\epsilon$-grid if it is an integer multiple of $\epsilon$. For $x\in \mathbb{R}$, define $x_+ = \max\{x,0\}$ and $p(x)=\max\{x,\delta\}$. Let $\phi:\mathbb{R}\to\mathbb{R}$ be the function that agrees with the natural logarithm $\ln x$ on $[\delta,\infty)$ and with its tangent at $\delta$ on $(-\infty,\delta)$. Thus, $\phi$ is concave and $\phi'(x)=1/p(x)$.

We consider a network, that is a directed multigraph with vertex set $V$ and edge set $E$, together with a flow $f\in\mathbb{R}^{E}$. There are two types of edges: A capacitated edge $e$ has a lower capacity $u_e^-$ and an upper capacity $u_e^+$, at least one of which is finite, where $u_e^-=-\infty$ or $u_e^+=\infty$ indicates the absence of the corresponding capacity constraint. A reward edge $e$ has an integer weight $w_e\geq 1$ and a target $u_e$.

The potential function is defined as
\[
\Psi(f) = \sum_{e \text{ capacitated}} (\phi(f_e-u_e^-)+\phi(u_e^+-f_e)) - \sum_{e \text{ reward}} w_e \phi(u_e-f_e).
\]
The first sum consists of barrier terms associated with the residual capacities $f_e-u_e^-$ and $u_e^+-f_e$. Whenever a lower or upper capacity bound is infinite, the corresponding barrier term is omitted from the sum, and the same convention applies to the definitions below. The second sum consists of reward terms, which grow as $f_e$ approaches the target $u_e$.

The gradients $g=\nabla \Psi(f)$ and the lengths $\ell\in\mathbb{R}_{\geq 0}^E$ of the edges are
\[
g_e=\frac{1}{p(f_e-u_e^-)} - \frac{1}{p(u_e^+-f_e)}, \quad\ell_e=\frac{1}{p(f_e-u_e^-)} + \frac{1}{p(u_e^+-f_e)}
\]
for each capacitated edge $e$ and
\[
g_e=\ell_e=\frac{w_e}{p(u_e-f_e)}
\]
for each reward edge $e$. Note that $|g_e|\leq\ell_e$ for every edge $e\in E$.

Finally, we define the total capacity \emph{violation} as
\[
\nu =\sum_{e \text{ capacitated}} ((u_e^--f_e)_++(f_e-u_e^+)_+).
\]

\paragraph{Interface.}
The data structure maintains a network under the following operations:
\begin{itemize}
    \item \emph{Steps}: When a step is requested, the data structure either finds a circulation and augments the flow along it, or reports failure.
    \item \emph{Flow queries}: Return the exact flow value on a given edge.
    \item \emph{Edge updates}: Modify the flow value, lower capacity, or upper capacity of an edge.
    \item \emph{Insertions and deletions}: Insert or delete a vertex or an edge. An edge is inserted together with its flow value and its capacities (or its weight and target, if it is a reward edge).
\end{itemize}
The data structure also maintains an approximate flow $\hat f$. We say that an edge $e$ is \emph{refreshed} when $\hat f_e$ is set to the exact current flow value $f_e$. This happens whenever $e$ is inserted or updated, or the data structure reports that $f_e$ may have deviated sufficiently from $\hat f_e$.

Throughout, we assume that all flow values, finite capacities, weights, and targets lie on the $\epsilon$-grid and have absolute value at most $N^2$.

\begin{lemma}\label{lem:logstep}
Suppose that, at all times, the network has at most $N$ vertices and at most $N$ edges. For some $q=N^{-o(1)}$, there is a deterministic data structure with the following guarantees:
\begin{enumerate}
  \item\label{item:step} A step either adds to $f$ a circulation $h$ with entries on the $\epsilon$-grid and
    \[
       \sum_e\ell_e|h_e|\le\frac{q}{100},
       \quad
       \Psi(f+h)-\Psi(f)\ge\frac{q^2}{2000};
    \]
    or it fails, in which case there is no circulation $h\neq 0$ such that $g^{\top}h/\sum_e\ell_e|h_e|\geq 1/2$.
  \item\label{item:approx} After every operation, the approximate flow $\hat f$ satisfies
  \[
  \ell_e(\hat f_e)\cdot |f_e-\hat f_e|\leq \frac{q}{100}
  \]
  for every edge $e$, where $\ell_e(\hat f_e)$ is the length of $e$ at the flow value $\hat f_e$. Every refresh is reported, and over $P$ successful steps, the total number of edge refreshes, excluding those caused by insertions and updates of edges, is at most $PN^{o(1)}$.
  \item\label{item:time} Initialization takes $N^{1+o(1)}$ time, and every operation takes $N^{o(1)}$ amortized time.
\end{enumerate}
\end{lemma}

We will use the following simple consequence of \Cref{lem:logstep}. Consider a capacitated edge $e$ with $u_e^-=0$. Since $\ell_e\geq 1/p(f_e)$, a single step changes $f_e$ by at most $(q/100)\cdot p(f_e)$, and, after every operation,
\begin{equation}\label{eq:approx-flow}
|f_e-\hat f_e|\leq \frac{q}{100}\cdot \max\set{\hat f_e,\delta}.
\end{equation}

The next lemma describes how the potential and the violation change under a step or an update.

\begin{lemma}\label{lem:contlog}
Let $h\in\mathbb{R}^{E}$ and $\ell(h)=\sum_e\ell_e|h_e|$. If $\ell(h)\leq 1/2$, then adding $h$ to $f$ increases $\nu$ by at most $\delta\cdot \ell(h)$ and $\Psi$ by at least $g^\top h-\ell(h)^2$. Moreover, any update that changes $k$ residual capacities of magnitudes $\poly(N)$ without increasing $\nu$ decreases $\Psi$ by at most $O(k\log N)$, provided that the reward terms remain unchanged.
\end{lemma}

\begin{proof}
For real numbers $x$ and $y$ with $|y|/p(x)\le 1/2$, we have
\[
   (-(x+y))_+\leq (-x)_+ + \frac{\delta |y|}{p(x)},
   \qquad
   \phi(x+y)\geq \phi(x)+\frac{y}{p(x)}-\left(\frac{y}{p(x)}\right)^2.
\]
The first inequality holds because $x+y>0$ if $x\geq \delta$ and $p(x)=\delta$ otherwise. For the second inequality, given any $|z|\leq p(x)/2$, since $p$ is $1$-Lipschitz, we have
\[
   \left|\frac{1}{p(x+z)}-\frac{1}{p(x)}\right| \leq \frac{2|z|}{p(x)^2}.
\]
Integrating this bound over $z$ from $0$ to $y$ yields the desired inequality.

Adding $h$ to $f$ changes the residual capacities $f_e-u_e^-$ and $u_e^+-f_e$ of each capacitated edge by $h_e$ and $-h_e$, respectively. By the first inequality, the increase in $\nu$ is at most
\[
 \sum_{e \text{ capacitated}} \delta \left(\frac{|h_e|}{p(f_e-u_e^-)} + \frac{|h_e|}{p(u_e^+-f_e)}\right) \leq \sum_e \delta \ell_e|h_e| = \delta\cdot \ell(h).
\]
By the second inequality, the change in the barrier terms of each capacitated edge $e$ is at least
\[
\frac{h_e}{p(f_e-u_e^-)} -\frac{h_e}{p(u_e^+-f_e)} -\left(\frac{h_e}{p(f_e-u_e^-)}\right)^2 -\left(\frac{h_e}{p(u_e^+-f_e)}\right)^2 \geq g_eh_e-(\ell_e|h_e|)^2.
\]
For each reward edge $e$, since $\phi$ is concave, $\phi(u_e-f_e-h_e)\leq \phi(u_e-f_e)-h_e/p(u_e-f_e)$, so the change in its reward term is at least $g_eh_e$. Summing over all edges, the increase in $\Psi$ is at least $g^{\top}h-\sum_e(\ell_e|h_e|)^2 \geq g^{\top}h-\ell(h)^2$.

For the last claim, note that $\phi(x)=\phi(x_+)-(-x)_+/\delta$. For residual capacities of magnitude $\poly(N)$, each $\phi(x_+)$ term has absolute value $O(\log N)$. Thus, changing $k$ residual capacities decreases the sum of these terms by at most $O(k\log N)$. Since $\nu$ does not increase, the potential $\Psi$ decreases by at most $O(k\log N)$.
\end{proof}

In particular, by \Cref{lem:logstep} and \Cref{lem:contlog}, every successful step increases the violation $\nu$ by at most $\delta q/100$, so over the course of any $N^3$ steps, the violation grows by at most $N^{-7}$.

\section{Data Structure \texorpdfstring{$\DS_0$}{DS(0)}: Proof of Theorem~\ref{thm:ledger-rebalance}}\label{sec:ledger-rebalance}

In this section we describe the data structure $\DS_0$, that maintains the top ledger $\Lambda_0$ and implements Procedure $\mathsf{ProcRebalance}$, and we prove \Cref{thm:ledger-rebalance}. For the level-$0$ ledger, we define the \emph{slack} of a bin $B\in\bset$ as
\begin{equation} \label{eq:slack}
    \slack(B)=\gap^0(B)+\debt^0(B)-\alpha_0\cdot w_B/\beta.
\end{equation}
Property~\ref{ledger:level-bin} of $\Lambda_0$ requires that the slack of every bin is non-negative, and a boundary edge that is incident to a bin $B$ is permitted with respect to $\Lambda_0$ if and only if $\slack(B)\geq (\alpha_0+2)/\beta$ (see \eqref{eq:level-zero-peeling}). The main goal of this section is to show how to reallocate the flow in the level-$0$ ledger, so that some bin that is incident to a boundary edge obtains this much slack. If this fails, we establish that either $\deficit(M)<\Delta$, or $|M^*|\geq |M|+\floor{n/(4\beta)}$ holds. Throughout this section, we denote by $P$ the number of updates that were reported to $\DS_0$ so far, and we assume that $P\leq n^2$ and $\Phi_0<\tau_0$ hold, as in the statement of \Cref{thm:ledger-rebalance}.

\paragraph{The network.} We invoke \Cref{lem:logstep} with a sufficiently large power of two $N=\Theta(n)$ with $N\geq 8n$. Let $\xi = 1/(8N)$ be a shifting parameter. We let
\[
f_e= \beta x_e^0-\xi \;\text{ for every $e\in E(H)$,} \quad s_B = \beta \slack(B)+\xi\deg_H(B)-1 \;\text{ for every $B\in \bset$}.
\]
Since $\deg_H(B)\leq 3n$, we have $3/4\leq \beta \slack(B)-s_B\leq 1$. Intuitively, we decrease the flow on each edge by $\xi$, thus increasing the slack of each bin $B$ by $\xi\deg_H(B)$. We then subtract $1$ from the resulting slack to
obtain $s_B$. The purpose of this shifting is to ensure that $x_e^0$ and $\slack(B)$ remain positive throughout the algorithm, even if $f_e$ and $s_B$ may become slightly negative.

Consider the network obtained from $H$ by adding a new vertex $t$. Each edge $e=(u,B)\in E(H)$ with $u\in I$ and $B\in \bset$ carries flow $f_e$. For every $B\in \bset$, we add an edge $(t,B)$ carrying flow $s_B$. All edges have a lower capacity bound of zero and no upper capacity bound. Data structure $\DS_0$ maintains this network via \Cref{lem:logstep}, and it stores the ledger $\Lambda_0$ implicitly: the ledger values are $x^0_e=(f_e+\xi)/\beta$, so a ledger value query is answered with a single flow value query. Any circulation $h$ in this network induces a reallocation of the ledger values. Specifically, performing the signed updates $f_e\gets f_e+h_e$ and $x_e^0\gets x_e^0+h_e/\beta$ for every $e\in E(H)$, and $s_B\gets s_B+h_{(t,B)}$ for every $B\in \bset$, preserves Property~\ref{ledger:level-item} and increases $\slack(B)$ by $h_{(t,B)}/\beta$ for every bin $B$. Thus the relations between $f$, $s$ and the ledger are preserved, while the debts of the bins remain unchanged. It is immediate to verify that all flow values remain on the $\epsilon$-grid under the steps and the updates described below, since $\xi$ lies on this grid.

\paragraph{Marked bins and Procedure $\mathsf{ProcRebalance}$.} On this network, \Cref{lem:logstep} maintains an approximate flow value $\widehat s_B$ for every $B\in \bset$. We mark a bin $B$ if $\widehat s_B\geq 2(\alpha_0+1)$. By \eqref{eq:approx-flow}, $|s_B-\widehat s_B|\leq(q/100)\max\{\widehat s_B,\delta\}$. Thus, every marked bin has $\slack(B)\geq (s_B+3/4)/\beta\geq (\alpha_0+2)/\beta$ and every unmarked bin has $s_B\leq 3(\alpha_0+1)$. Therefore, every boundary edge that is incident to a marked bin is permitted with respect to $\Lambda_0$.

For every bin, we maintain the list of the boundary edges that are incident to its vertices. Recall that, whenever the algorithm moves a vertex between the sets $S$, $I$, $R$ and $D$, it inspects all edges of $G$ that are incident to this vertex, and that a consolidation inspects all vertices of $B^*\setminus B_{\max}$. We update the lists accordingly, and we concatenate the lists of the bins that are consolidated; this does not increase the asymptotic running time of the corresponding actions. We also maintain a list of the marked bins that are incident to boundary edges. We update this list whenever some approximate flow value $\widehat s_B$ is refreshed and reported by \Cref{lem:logstep}, or the list of the boundary edges of a bin changes.

Upon a call to $\mathsf{ProcRebalance}$, if the list is non-empty, we return a boundary edge incident to a bin in the list. Otherwise, we repeatedly request a step of \Cref{lem:logstep}, until either the list becomes non-empty or a step fails. In the latter case, we return ``FAIL''.

\paragraph{Processing updates.} We now describe how to handle the updates that are reported to $\DS_0$, while ensuring that the total capacity violation $\nu=\sum_e(-f_e)_++\sum_B(-s_B)_+$ of this network (see \Cref{sec:ipm}) is less than $\xi$. In each case we modify the network so that the relations $f_e=\beta x^0_e-\xi$ and $s_B=\beta\slack(B)+\xi\deg_H(B)-1$ continue to hold, using $O(1)$ flow queries and edge updates per report.

When a new edge $e$ incident to an item $u\in I$ is inserted into $H$ with $x^0_e=0$, we cannot simply insert it into the network, since then $f_e=-\xi$ whereas we want to maintain $\nu<\xi$. Instead, we perform the perturbation described in \Cref{sec:ledger-maintenance}: we choose an existing edge $e'$ incident to $u$ with the largest value of $x_{e'}^0$. Since $u$ has degree at most $3$, we have $x_{e'}^0\geq 1/3$. We then set $x_e^0=\xi/\beta$ and decrease $x^0_{e'}$ by $\xi/\beta$. Thus $f_e=0$, while $f_{e'}$ decreases by $\xi$ and remains positive. Let $B$ and $B'$ be the bins incident to $e$ and $e'$, respectively. If $B=B'$, the slack of $B$ remains unchanged while its degree increases by one, so $s_B$ increases by $\xi$. Otherwise, $s_{B'}$ increases by $\xi$, while the slack of $B$ decreases by $\xi/\beta$ and its degree increases by $1$, so $s_B$ does not change. Hence, the insertion introduces no capacity violation.

For consolidating a tight set $X\subseteq\bset$ of bins into a new
bin $B^*$, recall that the edges incident to the items in $\aset(X)$ are deleted, while every other edge incident to a bin in $X$ becomes incident to $B^*$ and retains its value. We have $\slack(B^*)=\sum_{B\in X}\slack(B)$ and $|\aset(X)|=|X|-1$, and hence
\[
s_{B^*}=\sum_{B\in X}s_B+\sum_{u\in\aset(X)}(1-\deg_H(u)\xi)\geq \sum_{B\in X}s_B.
\]
Therefore, $(-s_{B^*})_+\leq\sum_{B\in X}(-s_B)_+$, so the consolidation does not increase $\nu$. The new edges that the consolidation inserts into $H$ with value $0$ are then handled as described above.

For a reserve peeling via a boundary edge $(v,y)$, let $B$ be the bin that contains $v$, and let $B'$ be the new singleton bin, that contains the vertex that was matched to $y$ in the reserve $R$. Let $e=(y,B)$ and $e'=(y,B')$. Recall that we set $x_e^0=(\alpha_0+1)/\beta$ and $x_{e'}^0=1-x_e^0$, both of which are at least $\xi/\beta$, so $f_e,f_{e'}\geq 0$. Moreover, since $\slack(B')=1/\beta$ and $\deg_H(B')=1$, we have $s_{B'}=\xi$. Recall that the algorithm only performs a peel via a boundary edge that $\mathsf{ProcRebalance}$ returned in the same phase, so the bin $B$ is marked. Therefore, $\slack(B)\geq(\alpha_0+2)/\beta$ and hence $s_B\geq \alpha_0+1$ hold before the peel, which ensures that $s_B\geq \xi$ after the peel. The remaining edges that the peel inserts into $H$ have value $0$, and they are handled as described above.

Now consider a purge, that is performed either by a gain-and-purge action or after a cleanup. For each deleted edge $e$, we recover $x_e^0=(f_e+\xi)/\beta$. If $e$ is incident to a surviving item $u$, recall that we transfer its allocation to the matching edge of $u$ and increase the debt of the matched bin by the same amount. This increases the flow on the matching edge by $f_e+\xi$, and it does not change the slack of the matched bin. For each surviving bin $B$, deleting an incident edge $e$ whose item is purged increases $\slack(B)$ by $x_e^0$ and increases $s_B$ by $f_e$. If $f_e\geq 0$, this introduces no additional capacity violation. Otherwise, the removal of the violation $(-f_e)_+$ pays for any increase in $(-s_B)_+$. Therefore, the total capacity violation $\nu$ does not increase.

Overall, none of the updates increases $\nu$. Initially, $H$ has no edges and $s_B=\beta-\alpha_0-1\geq 1$ for every bin $B$ (recall that $\Delta\leq n/2$, so $\beta\geq 2c\sqrt{\log n}\geq \alpha_0+2$), so $\nu=0$. By \Cref{lem:contlog}, over at most $N^{3}$ steps of \Cref{lem:logstep}, the total capacity violation satisfies $\nu\leq N^3\delta q/100<\xi$ (we show below that the number of steps is less than $N^3$; formally, the two bounds are proved together by induction). Hence, we always have
\[
f_e\geq -\nu>-\xi, \quad x_e^0 = (f_e+\xi)/\beta>0 \quad \text{for every }e\in E(H),
\]
and
\[
s_B\geq -\nu>-\xi, \quad  \slack(B)\geq (s_B+3/4)/\beta>0 \quad \text{for every }B\in \bset.
\]
Thus, both the flow assignments and the bin slacks in the level-$0$ ledger remain positive throughout. In particular, $\Lambda_0$ satisfies Properties~\ref{ledger:level-item} and~\ref{ledger:level-bin} after every update and after every call to $\mathsf{ProcRebalance}$, and the procedure does not modify the debts of the bins. Moreover, since $\Phi_0<\tau_0$, we get that $x^0_e\leq 1$ for every edge $e\in E(H)$ and $\slack(B)\leq 1+\tau_0$ for every bin $B\in \bset$, so all flow values are at most $\beta(1+\tau_0)\leq N^2$, as required by \Cref{lem:logstep}.

\paragraph{Failure.}
Assume that $\mathsf{ProcRebalance}$ returns ``FAIL''. We show that either $\deficit(M)<\Delta$ or $|M^*|\geq |M|+\floor{n/(4\beta)}$ holds. Assume otherwise, so $\deficit(M)\geq \Delta$ and $|M^*|-|M|<n/(4\beta)$. Let $T$ be the set of bins that are incident to boundary edges. Recall that there are no edges between bins and we have $|D|\leq \Delta/2$. By Inequality~\eqref{eq:boundary-surplus}, that was established in Section~\ref{subsec:ledger-rebalancing-interface} under exactly these assumptions, and since $\beta\Delta\geq cn\sqrt{\log n}$, every set $X$ of bins with $T\subseteq X$ satisfies
\begin{equation}\label{eq:fail-surplus}
\beta\cdot h(X)\geq \beta\bigl(\Delta-2(|M^*|-|M|)\bigr)>cn\sqrt{\log n}-n/2 .
\end{equation}

Let $\eta =3(\alpha_0+1)$. Since no bin of $T$ is marked, every bin $B\in T$ has $s_B\leq \eta $. We reach a contradiction by constructing a circulation $h$ with $g^{\top}h>\frac{1}{2}\sum_e\ell_e|h_e|$, that shifts a large amount of flow to the edges $(t,B)$ with $B\in T$, without decreasing the flow on any edge below $0$. To this end, consider the following auxiliary flow network on the vertex set $V(H)\cup\set{s,t}$. For every bin $B\in T$, we add an edge $(s,B)$ of infinite capacity. For every bin $B\in \bset\setminus T$, we add an edge $(B,t)$ of capacity $(s_B)_+$. For every edge $e=(u,B)\in E(H)$, we add an edge $(u,B)$ with capacity interval $[-(f_e)_+,\infty)$. Let $y$ be a maximum $s$-$t$ flow in this network, and let $F$ be its value.

We first show that $F>9\eta n$. By the max-flow min-cut theorem, there is a minimum cut $(Z,Z')$ of capacity $F$ with $s\in Z$ and $t\in Z'$. Let $X$ and $Y$ be the sets of all bins and of all items that lie in $Z$, respectively. Since no arc of infinite capacity leaves $Z$, we have $T\subseteq X$, and every bin adjacent in $H$ to an item in $Y$ belongs to $X$. Thus $Y\subseteq \aset(X)$ and $h(X)\leq |X|-|Y|$. Let $E'$ be the set of edges of $H$ connecting bins in $X$ to items in $I\setminus Y$. The capacity of the cut is then given by $F=\sum_{B\in X\setminus T}(s_B)_+ +\sum_{e\in E'}(f_e)_+$. We have
\begin{align*}
    \sum_{B\in X}s_B &= \sum_{B\in X} \left(\beta(1-\load^0(B)+\debt^0(B))-\alpha_0w_B+\xi\deg_H(B)-1\right)\\
    & \geq \beta|X|-\beta \load^0(X) - \alpha_0w(X)+\xi\deg_H(X)-|X| \tag*{$(\debt^0(X)\geq 0)$}\\
    & = \beta|X|-\beta|Y|-\beta \sum_{e\in E'} x_e^0- \alpha_0w(X)+\xi\deg_H(X)-|X| \tag*{$(\load^0(X)=|Y|+\sum_{e\in E'}x^0_e)$}\\
    & \geq \beta |X|-\beta |Y| - \sum_{e\in E'}f_e- \alpha_0w(X) - |X|.  \tag*{$(f_e=\beta x_e^0-\xi \text{ and } |E'|\leq \deg_H(X))$}
\end{align*}
Rearranging and using the expression for $F$, we obtain
\begin{align*}
    \beta h(X) & \leq \beta (|X|-|Y|)\\
    & \leq \sum_{B\in X}s_B +\sum_{e\in E'} f_e+ \alpha_0w(X)+|X|\\
    & \leq   F+\eta|T|+(\alpha_0+1)n \tag*{($s_B\leq \eta$ for each $B\in T$)}\\
    & \leq F+4(\alpha_0+1)n.
\end{align*}
On the other hand, since $\alpha_0+1\leq 4\sqrt{\log n}$ and $c$ is a sufficiently large constant, \eqref{eq:fail-surplus} gives $\beta\cdot h(X)>31(\alpha_0+1)n$. Therefore, $F>27(\alpha_0+1)n=9\eta n$.

Next, we construct a circulation $h$ in the network maintained by $\DS_0$ by setting $h_e=y_e$ for every edge $e=(u,B)\in E(H)$, $h_{(t,B)}=y_{(s,B)}$ for every bin $B\in T$, and $h_{(t,B)}=-y_{(B,t)}$ for every bin $B\in\bset\setminus T$. Since $y$ is a flow of value $F$, it is immediate to verify that $h$ is indeed a circulation, and that $\sum_{B\in T}h_{(t,B)}=F$. Recall that all edges have lower capacity $0$ and no upper capacity, and hence $g_e=\ell_e=1/p(f_e)$ for every edge $e\in E(H)$, and $g_{(t,B)}=\ell_{(t,B)}=1/p(s_B)$ for every bin $B\in\bset$. Thus, every edge with $h_e\geq 0$ contributes a non-negative amount to $g^\top h-\frac{1}{2}\sum_e\ell_e|h_e|$. On the other hand, by the capacities of the auxiliary network, $|h_e|\leq(f_e)_+\leq p(f_e)$ for every edge $e\in E(H)$ with $h_e<0$, and $|h_{(t,B)}|\leq(s_B)_+\leq p(s_B)$ for every bin $B\in\bset\setminus T$. Hence, every edge with $h_e<0$ contributes at least $-3/2$. Moreover, since $p(s_B)\leq\eta$ for every $B\in T$, the edges $(t,B)$ with $B\in T$ contribute at least
\[
    \sum_{B\in T}\frac{h_{(t,B)}}{2p(s_B)}
    \geq \frac{F}{2\eta}.
\]
Since the network contains $|\bset|+|E(H)|\leq 3n$ edges, we obtain
\[
    g^\top h-\frac{1}{2}\sum_e\ell_e|h_e| \geq \frac{F}{2\eta}-\frac{9n}{2}>0,
\]
where the last inequality follows from $F>9\eta n$. Thus, $g^{\top}h/\sum_e\ell_e|h_e|>1/2$, contradicting \Cref{lem:logstep} since the last step has failed.

\paragraph{Running time.}
Initially, the potential function $\Psi=\sum_e \phi(f_e)+\sum_B \phi(s_B)$ satisfies $\Psi \geq 0$, and throughout the algorithm we have $\Psi\leq O(N\log N)$ since all flow values are at most $N^2$. The updates change $O(P)$ residual capacities in total, and as shown above, they do not increase $\nu$, so the total decrease in the potential due to the updates is at most $O(P\log N)$ by \Cref{lem:contlog}. On the other hand, every successful step increases the potential by at least $q^2/2000$. Therefore, the total number of successful steps is at most $O(q^{-2}(N+P)\log N)=(P+n)\cdot n^{o(1)}$; in particular, it is less than $N^3$. Only the last call to $\mathsf{ProcRebalance}$ may contain a failed step. Since every other call is followed by a peel, there are at most $P+1$ calls in total. The number of the ledger value queries is $O(P)$, since each of them reads the value of an edge that is about to be deleted or assigned a new value. All these operations are supported by \Cref{lem:logstep} in $N^{o(1)}$ amortized time. The total number of reported refreshes is at most $(P+n)\cdot n^{o(1)}$, and each refresh is processed in $\tilde O(1)$ time. Therefore, the total running time is $(P+n)\cdot n^{o(1)}$. This completes the proof of \Cref{thm:ledger-rebalance}.

\section{Procedure \texorpdfstring{$\mathsf{ProcCleanup}$}{ProcCleanup}: Proof of Theorem~\ref{thm: cleanup}}
\label{sec:ledger-cleanup}

The goal of $\proccleanup$ is to compute, for a given index $j$, a new level-$j$ ledger $\Lambda_j$ with zero debt $\Phi_j=0$. We then copy $\Lambda_j$ to the ledgers $\Lambda_{j+1},\dots,\Lambda_L$, so that they also have
zero debt; since $\alpha_{j}>\alpha_{j'}$ for all $j'>j$, each such copy satisfies Properties~\ref{ledger:level-item} and~\ref{ledger:level-bin} of its level. We proceed in three steps: we formulate the task as a maximum flow problem; we show that this problem can be solved by exploring only a small part of the flow network (\Cref{lem:local}); and we then use the resulting flow in order to compute either the new ledger, or a set $X$ of bins to purge together with a new ledger for the remaining graph.

Consider a level-$j$ ledger $\Lambda$, with values $x_e$ for $e\in E(H)$ and $\debt(B)$ for $B\in \bset$, whose debt we aim to clean up.  If $j=1$, we initialize $\Lambda$ by setting $x_e=\mathbf{1}[e\in M_H]$ for every $e\in E(H)$ and $\debt(B)=(L+1)w_B/\beta$ for every $B\in\bset$. If $j>1$, we initialize $\Lambda=\Lambda_{j-1}$. We do not construct $\Lambda$ explicitly: we access its values via the matching oracle for $M_H$ if $j=1$, and via the ledger value oracle for $\Lambda_{j-1}$ if $j>1$, in $\tilde O(1)$ time per query; recall that the latter oracle also returns the load and the debt of a given bin, and that it lists the bins whose debt is positive. As before, we denote $\load(B)=\sum_{e\in \delta_H(B)}x_e$ and $\gap(B)=1-\load(B)$. The following claim summarizes the properties of the initial ledger.

\begin{claim} \label{clm:init-ledger}
In either case, all values $x_e$ and $\debt(B)$ of the initial ledger $\Lambda$ are non-negative integral multiples of $1/\beta$, and $\Lambda$ satisfies the following properties:
\begin{itemize}
    \item Property~\ref{ledger:level-item}: for every item $u\in I$, $\sum_{e\in \delta_H(u)} x_e=1$.
    \item Stronger Property~\ref{ledger:level-bin}: for every bin $B\in \bset$, $\gap(B)+\debt(B)\geq (\alpha_j+1) w_B/\beta$.
    \item The total debt $P:=\sum_{B\in\bset} \debt(B) \leq \tau_j\cdot n^{o(1)}$.
\end{itemize}
\end{claim}
\begin{proof}
First, consider the case $j=1$. The first property holds since every item is matched in $M_H$. The second property follows from our initialization $\debt(B)=(L+1)w_B/\beta=(\alpha_1+1)w_B/\beta$. For the third property, observe that
\[
\sum_{B\in\bset} \debt(B) = \frac{L+1}{\beta} \sum_{B\in \bset} w_B \leq  \frac{(L+1)n}{\beta},
\]
while $\tau_1 \geq n^{1-1/L}/\beta$ and $n^{1/L}=n^{o(1)}$.

Now consider the case $j>1$. The three properties follow directly from  Properties~\ref{ledger:level-item}, \ref{ledger:level-bin},  and~\ref{ledger:threshold} of $\Lambda_{j-1}$, together with the facts that $\alpha_{j-1}=\alpha_j+1$ and $\tau_{j-1}\leq O(n^{1/L})\cdot \tau_{j}=\tau_j\cdot n^{o(1)}$.
\end{proof}

If $P=0$, then $\Lambda$ is already a level-$j$ ledger with zero debt, and we return $X=\emptyset$ and $\Gamma=\emptyset$. We assume from now on that $P>0$, so $\beta P\geq 1$ is an integer.

\paragraph{The maximum flow formulation.} To clean up the debt of $\Lambda$, we formulate the reallocation problem  as a maximum flow problem on the following network with vertex set $V(H)\cup \{s,t\}$. For every bin $B\in \bset$, we add an edge $(s,B)$ of capacity $\beta \debt(B)$ and an edge $(B,t)$ of capacity $\min\{r_B,\beta P+1\}$ where $r_B=\beta (\gap(B)+\debt(B)-\alpha_j\cdot w_B/\beta)$; by \Cref{clm:init-ledger}, $r_B\geq w_B\geq 1$. For every edge $e=(u,B)\in E(H)$ with $u\in I,B\in \bset$, we add an edge $(u,B)$ with capacity interval $[-\min\{\beta x_e,\beta P+1\},\beta P+1]$. All capacities are integral. Since the value of every $s$-$t$ flow is at most $\beta P$, a capacity of $\beta P+1$ is effectively infinite. An integral flow $f$ in this network induces a new allocation by setting $x_e'=x_e+f_e/\beta\geq 0$ for every $e\in E(H)$. Flow conservation at each item $u\in I$ ensures that it continues to allocate exactly 1 unit. Let $F^*\leq \beta P$ be the maximum flow value in the network. If $F^*=\beta P$, then a maximum flow $f$ saturates all edges leaving $s$. In this case, flow conservation at each bin $B$ gives
\[
\load'(B)-\load(B)=(f_{(B,t)}-\beta\debt(B))/\beta\leq (r_B-\beta \debt(B))/\beta =  \gap(B)-\alpha_jw_B/\beta,
\]
and thus $\gap'(B)=1-\load'(B) \geq \alpha_jw_B/\beta$. Therefore, the new allocation, together with zero debts, is a valid level-$j$ ledger with zero debt.

\paragraph{The local flow network.} Constructing the entire flow network and computing maximum flow is too expensive. The key idea is to identify a local region of size $O(\beta P)$ such that computing maximum flow in this region suffices. To this end, we maintain a \emph{local flow network}. Initially, it contains only $s$, $t$, and the bins  $B\in\bset$ with $\debt(B)>0$, together with their incident edges to $s$ and $t$. Note that all incident edges of $s$ with positive capacity are retained in the initial network. Moreover, since all debts  are $1/\beta$-integral, the initial network has size $O(\beta P)$.

We gradually grow the local network by \emph{expanding} existing bins. To expand a bin $B$, we scan all its neighbors in $H$. Whenever we discover an item not yet present in the local network, we insert the item together with all its incident edges, with capacities as specified above. These edges may lead to new bins, which we also insert into the local network together with their incident edges to
$s$ and $t$. Expanding a bin $B$ takes $\tilde O(w_B)$ time. A bin of the local network that has not yet been expanded is called an \emph{unexpanded bin}.

We consider two maximum flow values associated with the local network. The true flow value $F_{\mathrm{true}}$ is the maximum flow value in the local network with the original capacities. The optimistic flow value $F_{\mathrm{optimistic}}$ is the maximum flow value obtained by replacing the capacity of the sink edge $(B,t)$ of every unexpanded bin $B$ with $\beta P+1$. We observe that
\[
F_{\mathrm{true}} \leq F^* \leq F_{\mathrm{optimistic}}.
\]
The first inequality holds because the local network is a subgraph  of the entire network. The second inequality holds because any flow entering the unexplored region must go through an unexpanded bin, where the optimistic network allows it to be sent directly to $t$.

\begin{lemma} \label{lem:local}
In $\beta P\cdot n^{o(1)}$ time, we can find a local flow network of size $O(\beta P)$ such that $F_{\mathrm{true}}=F_{\mathrm{optimistic}}$.
\end{lemma}
\begin{proof}
We perform a binary search over integer values $F\in[1,\beta P+1]$, testing whether $F^*\geq F$. To this end, we invoke \Cref{lem:logstep} with a sufficiently large power of two $N=\Theta(\beta P)$, starting from the initial local network. All edges in the  local flow network are capacitated edges, with capacities as in the optimistic version. We add an additional reward edge $(t,s)$ with weight $W=12N$ and target $F$. Initially, the flow on all edges is zero. Let $z$ denote the flow on the edge $(t,s)$, which equals the value of the $s$-$t$ flow in the local network.

In each iteration, we proceed as follows. First, we request a step from \Cref{lem:logstep}. If the step fails, we return failure. Otherwise, we read the exact value of $z$ and return success if $z\geq F-1/4$. Whenever the data structure reports a refresh of the approximate flow value $\hat f_{(B,t)}$ of an unexpanded bin $B$ (which occurs when the flow value may have changed sufficiently since its last refresh), we check whether $\hat f_{(B,t)}\geq r_B/2$. If so, we expand $B$ and change the capacity interval of the edge $(B,t)$ to $[r_B/4,\min\{r_B,\beta P+1\}]$. The iteration ends once all reported refreshes are processed, so $\hat f_{(B,t)}<r_B/2$ holds for every unexpanded bin $B$ at the end of every iteration.

Consider a bin $B$ that is expanded in this iteration. By \eqref{eq:approx-flow}, $|f_{(B,t)}-\hat f_{(B,t)}|\leq (q/100) \max\{\hat f_{(B,t)},\delta\}$. Using $r_B\geq 1$, we obtain $f_{(B,t)}\geq 0.49 r_B$ when $\hat f_{(B,t)}\geq r_B/2$. Moreover, since $B$ has not been expanded before, we have $\hat f_{(B,t)}<r_B/2$ right before the current iteration, and hence $f_{(B,t)}<0.51r_B$ at that point. Since a single step of \Cref{lem:logstep} changes $f_{(B,t)}$ by at most $(q/100) \max\{f_{(B,t)},\delta\}$, the flow on $(B,t)$ after the step is at most $0.52r_B$, and it does not change during the expansions. Therefore, changing the capacity interval of $(B,t)$ to $[r_B/4,\min\{r_B,\beta P+1\}]$ does not introduce any capacity violation.

We now show that the total size of the region explored by the above procedure is $O(\beta P)$. Since the total capacity of the edges leaving $s$ is $\beta P$, throughout the procedure, we have $z\leq\beta P+\nu$, where $\nu$ denotes the total capacity violation introduced by \Cref{lem:logstep}. By \Cref{lem:contlog}, each step introduces a capacity violation of at most $\delta q/100$. Over at most $N^3$ steps, the total violation is therefore bounded by $1/100$ (we show below that the number of steps is less than $N^3$; formally, the two bounds are proved together by induction). Since the total flow entering $t$ equals $z$, and the sink edge of each expanded bin $B$ has lower capacity bound $r_B/4$, we have
\[
    \sum_{B\text{ expanded}} r_B/4
    \leq z+\nu
    \leq \beta P+2\nu \leq \beta P+0.02.
\]
Since $r_B\geq w_B$, we conclude that the total weight of all expanded bins is $O(\beta P)$. Since a bin $B$ is incident to $O(w_B)$ edges of $H$, and every item is incident to at most three edges, the total size of the explored region is $O(\beta P)$, and all capacities of its edges in the optimistic version are $O(\beta P)$. In particular, the requirements of \Cref{lem:logstep} are satisfied.

Next, we establish the correctness of the procedure. First, observe that the maintained flow in the local network always respects the true capacities, up to a total capacity violation of at most $\nu$; indeed, as shown above, $f_{(B,t)}<0.52r_B<r_B$ and $f_{(B,t)}\leq z+\nu<\beta P+1$ hold for every unexpanded bin $B$. Thus, when the procedure returns success, we have $z\geq F-1/4$ and $F_{\mathrm{true}}\geq z-\nu\geq F-1/4-1/100>F-1$. Since $F_{\mathrm{true}}$ is integral and $F^*\geq F_{\mathrm{true}}$, we conclude that $F^*\geq F$.

When a step of \Cref{lem:logstep} fails, every circulation $h$ satisfies $g^{\top} h\leq \frac{1}{2}\sum_e \ell_e|h_e|$. Recall that $z<F-1/4$ holds at this time. We show that $F_{\mathrm{optimistic}}<F$, which is immediate if $F_{\mathrm{optimistic}}\leq z$. Assume now that $F_{\mathrm{optimistic}}>z$, and let $f^*$ be a maximum flow in the optimistic local network after setting the lower capacity bounds of all sink edges to zero. We decompose $f^*-f$ into simple $s$-$t$ paths and cycles, discard the cycles, and add $F_{\mathrm{optimistic}}-z$ units of flow along the $(t,s)$ edge to obtain a circulation $h$. Consider a capacitated edge $e$. If $h_e>0$, then $h_e\leq f^*_e-f_e\leq u_e^+-f_e$, and if $h_e<0$, then $|h_e|\leq f_e-f^*_e\leq f_e-u_e^-$; in the latter case, $e$ is not a sink edge, since no simple $s$-$t$ path traverses a sink edge $(B,t)$ backwards. It is straightforward to verify that, for the gradients and lengths defined in \Cref{sec:ipm}, we have $g_eh_e-\frac{1}{2}\ell_e|h_e|\geq -3/2$ for every capacitated edge $e$. Since there are at most $N$ capacitated edges, and the edge $(t,s)$ has gradient and length $W/(F-z)$, we obtain
\[
0\geq g^{\top}h-\frac{1}{2}\sum_{e} \ell_e|h_e|\geq \frac{W(F_{\mathrm{optimistic}}-z)}{2(F-z)} - \frac{3N}{2}.
\]
Substituting $W=12N$, this implies $F_{\mathrm{optimistic}}-z\leq (F-z)/4$. Since $z<F$, we have $F_{\mathrm{optimistic}}<F$, and thus $F^*\leq F_{\mathrm{optimistic}}<F$.

The preceding analysis shows that the binary search correctly determines $F^*$. We then perform one final test with $F=F^*+1$ and use the region explored during this test as the desired local flow network. Since this test returns failure, we have $F^*\leq F_{\mathrm{optimistic}}<F^*+1$. By integrality, $F_{\mathrm{optimistic}}=F^*$. Moreover, the preceding analysis gives $F_{\mathrm{optimistic}}-z\leq (F-z)/4$, which implies $F^*-z\leq(F^*+1-z)/4$. Rearranging gives $F^*-z\leq 1/3$. Therefore, $F_{\mathrm{true}}\geq z-\nu\geq F^*-1/3-1/100>F^*-1$. By integrality and the fact that $F_{\mathrm{true}}\leq F^*$, we conclude that $F_{\mathrm{true}}=F^*$, as desired.

Finally, we analyze the running time of each test. Initially, the potential function satisfies $\Psi(f)\geq -O(N\log N)$. Before every step of \Cref{lem:logstep}, $\Psi(f)\leq O(N\log N)$. Indeed, for the capacitated edges, the flow on each edge is at most its capacity plus $\nu$. For the reward edge, this follows from the stopping condition, which ensures that $F-z>1/4$ before each step. Expanding bins and introducing lower capacity bounds may decrease the potential. By \Cref{lem:contlog}, each such update decreases the potential by at most $O(\log N)$ per edge update. Since there are only $O(N)$ such updates, the total decrease in potential due to updates is at most $O(N\log N)$. On the other hand, every successful step increases the potential by at least $q^2/2000$. Therefore, the total number of successful steps is at most $O(q^{-2}N\log N)=N^{1+o(1)}$, which is less than $N^3$. All these operations are supported by \Cref{lem:logstep} in $N^{o(1)}$ amortized time, and the number of refreshes that it reports is $N^{1+o(1)}$. The total time spent on expanding bins is $\tilde O(N)$. Therefore, the total running time is $N^{1+o(1)}=\beta P\cdot n^{o(1)}$. Summing over the $O(\log (\beta P))$ tests yields the claimed running time.
\end{proof}

\paragraph{Computing the new ledger.} We now compute an exact integral maximum flow $f$ in the resulting local flow network, with the original capacities, using the deterministic almost-linear time algorithm of \cite{vdBCK+23}; this takes $\beta P\cdot n^{o(1)}$ time. By \Cref{lem:local}, this flow has value $F^*$, and hence, after setting $f_e=0$ for every edge $e$ outside the local network, it is a maximum flow in the entire network. If $F^*=\beta P$, then as shown above, we clean up all debt in the ledger $\Lambda$ by setting $x_e\gets x_e+f_e/\beta$ for every $e\in E(H)$ and $\debt(B)\gets 0$ for every $B\in\bset$. This yields the desired zero-debt level-$j$ ledger, and we return $X=\emptyset$.

\paragraph{The set of bins to purge.} It remains to consider the case $F^*<\beta P$. In this case, we return a set $X\subseteq \bset$ of bins to purge, such that $\beta h(X)< \alpha_j w(X)$. To find such a set, we compute a minimum cut $(Z,Z')$ in the \emph{optimistic version} of the resulting local flow network with $s\in Z$ and $t\in Z'$. By \Cref{lem:local}, $F_{\mathrm{optimistic}}=F_{\mathrm{true}}=F^*$, so $f$ is a maximum flow in the optimistic version as well, and we can let $Z$ be the set of all vertices that are reachable from $s$ in the residual network; the cut has capacity $F^*$.

We first argue that $(Z,Z')$ is also a minimum cut in the entire flow network. Since every unexpanded bin has an edge to $t$ of capacity $\beta P+1$, no such bin can belong to $Z$. Thus, every bin in $Z$ is expanded. Therefore, every edge of the entire flow network that crosses $Z$ is either present in the local flow network with the same capacity, or it is an edge $(s,B)$ with $\debt(B)=0$ whose capacity is $0$. We conclude that the capacity of $Z$ in the entire flow network is $F^*$ as well.

Now we let $X\subseteq \bset$ be the set of bins in $Z$, and let $Y\subseteq I$ be the set of items in $Z$. We claim that $Y=\aset(X)$. Indeed, if there is some $u\in \aset(X)\setminus Y$, adding $u$ to $Z$ decreases the cut capacity by $\sum_{e\in \delta_H(u)}\min\{\beta x_e,\beta P+1\}>0$. If there is some $u\in Y\setminus \aset(X)$, then $u$ has a neighbor outside $X$, so an edge of capacity $\beta P+1>F^*$ leaves $Z$. Both contradict the minimality of the cut. Thus, $Y=\aset(X)$. Similarly, every edge $e=(u,B)\in E(H)$ with $u\notin \aset(X)$ and $B\in X$ that enters $Z$ has $\beta x_e<\beta P+1$, and every bin $B\in X$ has $r_B<\beta P+1$. The capacity of $(Z,Z')$ is therefore
\[
\underbrace{\beta P-\beta \sum_{B\in X} \debt (B)}_{\text{source edges}} + \underbrace{\sum_{B\in X} (\beta \gap(B)+\beta\debt(B)-\alpha_jw_B)}_{\text{sink edges}} + \underbrace{\beta\sum_{B\in X}\load (B) - \beta|\aset(X)|}_{\text{edges of } H}.
\]
This simplifies to $\beta P +\beta h(X)-\alpha_j w(X)$. Since it is less than $\beta P$, we conclude that $X\neq\emptyset$ and $\beta h(X)<\alpha_j w(X)$, as desired.

Recall that $I(X)\supseteq \aset(X)$ is the set of items matched to the bins of $X$ by $M_H$. Let $H'$ be the graph obtained from $H$ by deleting $X\cup I(X)$, and restrict the ledger $\Lambda$ to $H'$. We then clean up all debt in $\Lambda$ using the flow solution by setting $x_e\gets x_e+f_e/\beta$ for every $e\in E(H')$ and $\debt(B)\gets 0$ for every $B\in\bset\setminus X$. Since $f$ is a maximum flow and $(Z,Z')$ is a minimum cut, $f$ saturates every edge leaving $Z$, and $f_e=-\beta x_e$ for every edge $e$ of $H$ entering $Z$. Therefore, every item of $H'$ still allocates exactly $1$ unit to the bins of $H'$, and every bin $B\in \bset\setminus X$ has $\gap'(B)\geq \alpha_jw_B/\beta$ as before (deleting the edges that connect $B$ to the items of $I(X)$ may only decrease its load). This yields the desired zero-debt level-$j$ ledger for $H'$.

In both cases, we let $\Gamma$ be the set of all edges $e\in E(H')$ with $f_e\neq 0$ (where $H'=H$ if $X=\emptyset$), and we return it together with the new values $x_e$ of its edges. All values of the resulting ledger are non-negative integral multiples of $1/\beta$. Moreover, $|\Gamma|=O(\beta P)\leq \beta\tau_j\cdot n^{o(1)}$ and the total running time is $\beta P\cdot n^{o(1)}\leq \beta\tau_j\cdot n^{o(1)}$ by \Cref{clm:init-ledger}. This completes the proof of \Cref{thm: cleanup}.

\section{Implementing the Steps: Proof of Lemma~\ref{lem:logstep}}\label{sec:ipm-implementation}

In this section we prove \Cref{lem:logstep}. We start with a deterministic data structure for maintaining approximate min-ratio cycles in dynamic graphs, that is based on \cite{KMPS26}, and then use it to establish the lemma.

\paragraph{Min-ratio cycles.}
Let $K$ be a graph whose edges have fixed orientations, positive lengths $\ell_e$ and gradients $g_e$. A circulation $h$ has the gradient $g^\top h$ and length $\sum_e\ell_e|h_e|$. Let
\[
    \rho=\max_{h\neq 0:\,h\text{ is a circulation}}
    \frac{|g^\top h|}{\sum_e\ell_e|h_e|},
\]
with $\rho=0$ if no nonzero circulation exists. Thus, $-\rho$ is the minimum ratio. We use the deterministic data structure of \cite{KMPS26}, which maintains approximate min-ratio cycles under fully dynamic graph updates.

In \cite{KMPS26}, cycles are represented using a forest whose edges are copies of edges of $K$, which keep their orientations, lengths and gradients. An oriented path of the forest projects onto $K$ as the signed sum of the original edges
corresponding to the copies it traverses. Given a list of forest paths and single edges of $K$, let $h$ denote their combined signed projection onto $K$. Its gradient is $g^{\top} h$, and its \emph{traversal length} $U$ is defined as the total length of all traversed edge copies and single edges. In particular, $U$ accounts for traversals that cancel in the projection, and hence $U\geq \sum_e\ell_e|h_e|$.

\begin{lemma}\label{lem:cycles}
Let $K$ be a dynamic connected simple graph of size $m$ that undergoes edge insertions and deletions and has at any time maximum degree $3$. Suppose that the lengths are positive integers and the gradients are integers, both of magnitude $\poly(m)$. For some $\gamma=m^{o(1)}$, there exists a deterministic data structure with the following guarantees:

\begin{itemize}
    \item The data structure explicitly maintains a forest containing at most $\gamma$ copies of each edge of $K$.

    \item A query returns a list of at most $\gamma$ oriented forest paths and single edges of $K$ whose projections onto $K$ sum to a circulation $h$. If $\rho>0$, the list has gradient $g^{\top} h>0$ and traversal length $U$ with $g^{\top}h/U\geq\rho/\gamma$; if $\rho=0$, the list may be empty.

    \item Initialization takes $m\gamma$ time, and each update and query takes $\gamma$ amortized time.
\end{itemize}

Moreover, the forest supports computing the total gradients and lengths of a path, adding signed flow along a path, reading the flow of an edge, and detecting edges for which the product of the accumulated unsigned flow and an assigned length has reached a specified threshold, all in $\tilde O(1)$ amortized time per operation and per detection.
\end{lemma}

\begin{proof}
Let
\[
\lambda=O(\log^{1/21}m), \quad \chi=\exp(O(\log^{20/21}m\log\log m)).
\]
We use the dynamic min-ratio cycle data structure of \cite[Theorems 4.4 and 4.5]{KMPS26}, which maintains a hierarchy of graphs $K_0=K,K_1,\ldots,K_\lambda$, where $\ell_i$ and $g_i$ denote the lengths and gradients in $K_i$. If $\rho>0$, the data structure returns a cycle $C$ supported on some graph $K_i$ consisting of $\tilde O(\chi)$ edges, which satisfies $g_i^{\top} \mathbf 1_C/\ell_i(C) \geq \rho/\chi$ after orienting it appropriately.

By \cite[Lemma 5.4]{KMPS26}, the data structure additionally maintains a forest $\fset$ containing at most $\chi^{O(1)}$ copies of each edge of $K$, together with a representation of every edge $e\in E(K_i)$ by a list $\pset(e)$ of $O(\lambda)$ oriented forest paths and single edges of $K$. This representation preserves endpoints under projection and satisfies\footnote{We use the corrected direction of the length inequality in \cite[Lemma 5.4]{KMPS26}, as is evident from their Definition 3.11 and \cite[Lemma 3.21]{KMPG24}.}
\[
\sum_{Q\in\pset(e)} g(Q)= g_i(e),\quad \sum_{Q\in\pset(e)}\ell(Q)\leq\ell_i(e).
\]

To answer a query, we concatenate the representations of the edges of $C$, respecting their orientations. This produces a list of $\chi^{O(1)}$ oriented forest paths and single edges of $K$. Since the representations preserve endpoints under projection, their projections sum to a circulation $h$ in $K$. By gradient preservation, $g^{\top} h = g_i^{\top}\mathbf 1_C$. Moreover, the traversal length $U$ satisfies
\[
U=\sum_{e\in C}\sum_{Q\in\pset(e)} \ell(Q) \leq\sum_{e\in C}\ell_i(e) =\ell_i(C).
\]
Consequently,
\[
\frac{g^{\top} h}{U} \geq \frac{g_i^{\top}\mathbf 1_C}{\ell_i(C)} \geq \frac{\rho}{\chi},
\]
as required. If the data structure returns no candidate of positive gradient, we return an empty list. The approximation guarantee implies that $\rho=0$ in this case.

By \cite[Theorems 4.4 and 4.5 and Lemma 5.4]{KMPS26}, initialization takes $m\chi^{O(1)}$ time, and each update and query takes $\chi^{O(1)}$ amortized time, including the time required to maintain $\fset$. The magnitudes of all lengths
and gradients across the hierarchy are quasipolynomially bounded in $m$, incurring only a subpolynomial overhead.

Finally, we use the dynamic tree data structure of \cite[Lemma 2.7]{CKL+24} (based on \cite{ST83}) on $\fset$, which supports the required operations within the desired time bounds. Taking a sufficiently large $\gamma=\chi^{O(1)}=m^{o(1)}$ completes the proof.
\end{proof}

\begin{proofof}{\Cref{lem:logstep}}
Let $\gamma=N^{o(1)}$ be an integer upper bound on the parameter of \Cref{lem:cycles} for graphs of size $\Theta(N)$, and let $q=1/(8\gamma)$, $\theta=q/(1000(\gamma+1))$ and $\kappa=N^{5}$.

\emph{Approximate lengths and gradients.}
When an edge $e$ is refreshed, we set $\hat f_e=f_e$ and store the integers $\tilde \ell_e=\lceil \kappa\ell_e(\hat f_e)\rceil$ and $\tilde g_e=\lceil \kappa g_e(\hat f_e) \rceil$. We write $\bar\ell_e=\tilde \ell_e/\kappa$. By the magnitude assumption, $\ell_e(\hat f_e)\geq 1/(2N^2)$. On the other hand, we have $\ell_e(\hat f_e)\leq (2+N^2)/\delta\le 2N^{12}$. Hence $N^2\leq \tilde \ell_e\leq 2N^{17}$ and $|\tilde g_e|\leq \tilde \ell_e$.

\emph{Degree reduction.}
\Cref{lem:cycles} requires a connected simple graph of maximum
degree $3$ on a fixed vertex set. We therefore construct an auxiliary graph $K$ on vertices $x_i,y_i,z_i$ for $1\leq i\leq 4N$. It always contains a cycle through $z_1,\dots,z_{4N}$ and the edges $(y_i,z_i)$, all of length $N^{20}$, as well as \emph{slots} $(x_i,y_i)$ of length $1$. Each network edge incidence is assigned to a distinct slot, and the slots of each vertex $v$ of the network are connected by a path in their allocation order: if slot $i$ follows slot $j$, then we insert $(y_j,x_i)$ of length $1$. A network edge $e$ whose tail and head incidences are assigned to slots $i$ and $j$ is represented by a \emph{real edge} $(x_i,x_j)$ of length $\tilde \ell_e$ and gradient $\tilde g_e$. All other edges have gradient $0$.

By construction, $K$ is connected and simple. It has $\Theta(N)$ edges, maximum degree $3$, and integer lengths and gradients of magnitude at most $N^{20}$. Slots of deleted edges remain in their paths, and length and gradient changes are implemented by deleting and reinserting the corresponding real edges. We rebuild $K$ every $N$ operations, so $4N$ slots suffice.

Any circulation on $K$ avoiding the edges of length $N^{20}$ corresponds to a circulation in the network. Conversely, any simple cycle of the network lifts to a cycle of $K$ with at most $8N$ additional edges of length one per real edge.

\emph{Implicit flow and refreshes.}
We invoke \Cref{lem:cycles} on $K$ and keep the flow implicitly on its forest $\fset$, as in~\cite{CKL+22}. For each network edge $e$, let $C_e$ be the set of copies of its real edge in $\fset$, so $|C_e|\leq \gamma$. For every copy $c\in C_e$, the dynamic tree maintains the signed flow $\sigma_c$ and the unsigned flow $\sigma'_c\geq|\sigma_c|$ added since the copy was created or most recently reset, and the assigned length of $c$ is $\bar\ell_e$. All other forest edges have the assigned length $0$. We also maintain a scalar $\zeta_e$ that records the flow sent through $e$ as a single edge and the signed flows of its removed copies. Then
\[
f_e=\hat f_e+\zeta_e+\sum_{c\in C_e}\sigma_c,
\]
which allows us to answer exact flow queries by reading $O(\gamma)$ stored values.

A refresh of $e$ reads $f_e$, or uses the flow value supplied by an update, sets $\hat f_e=f_e$ and $\zeta_e=0$, and resets the copies in $C_e$ by cutting and relinking them in the dynamic tree. We then recompute $\tilde \ell_e$ and $\tilde g_e$, replace the real edge, and report $e$. An update to $e$ modifies $K$ accordingly and refreshes $e$. We queue an edge $e$ for refresh whenever $\bar\ell_e|\zeta_e|\geq \theta$ or $\bar\ell_e \sigma_c'\ge\theta$ for some $c\in C_e$. At the end of each operation, we refresh all queued edges, including those newly queued through the forest changes induced by these refreshes. Since $|C_e|\leq \gamma$, between operations we have
\begin{equation}\label{eq:stale}
   \bar\ell_e|f_e-\hat f_e|<(\gamma+1)\theta=\frac{q}{1000}.
\end{equation}

\emph{Stability.}
Each term of $\ell_e(\hat f_e)$ has the form $a/p(\hat x)$ with $a\geq 1$, and its counterpart in $\ell_e(f_e)$ is $a/p(x)$ with $|x-\hat x|=|f_e-\hat f_e|$. Since $\bar\ell_e\geq\ell_e(\hat f_e)\geq 1/p(\hat x)$, \eqref{eq:stale} implies $|x-\hat x|/p(\hat x)\leq q/1000$. Since $p$ is $1$-Lipschitz, each term changes by at most a $q/999$ fraction. As the terms of $g_e$ coincide with those of $\ell_e$ up to sign, both $\ell_e$ and $g_e$ change by at most $(q/999)\bar\ell_e$. Accounting for the rounding errors in $\bar\ell_e$ and $\tilde g_e/\kappa$, each at most $1/\kappa\leq N^{-2}\bar\ell_e=o(q\bar\ell_e)$, we obtain the length and gradient stability
\begin{equation}\label{eq:prices}
    0.9\bar\ell_e\leq \ell_e\leq 1.1\bar\ell_e,\qquad
    \left|g_e-\frac{\tilde g_e}{\kappa}\right|
    \leq \frac{q}{100}\bar\ell_e.
\end{equation}

\emph{A step.}
We invoke \Cref{lem:cycles}, which returns a list projecting to a circulation in $K$; let $h$ be the vector that it defines, via the real edges, on the edges of the network. Using path sums, we compute its gradient $\tilde g^{\top}h$ and traversal length $U$. We accept the list if $U>0$ and $\tilde g^{\top}h/U\geq 2q$; otherwise, the step fails. Since each forest path traverses each copy at most once, the list makes $O(N\gamma^2)$ traversals in total and hence $\tilde g^{\top}h\leq N^{17}\cdot O(N\gamma^2)$. An accepted list therefore avoids the edges of length $N^{20}$, which would force $\tilde g^{\top}h/U<2q$, and so $h$ is a circulation in the network.

We choose a power of two $\mu$ such that $q/400\leq \mu U/\kappa\leq q/200$, send $\mu$ units of flow along the list, and then process the queue. The resulting circulation is $h'=\mu h$. Since $\mu\geq q\kappa/(400U)=\Omega(N^{-13}\gamma^{-3})\geq N^{-14}$ is a multiple of $\epsilon$, the entries of $h'$ are on the $\epsilon$-grid. By~\eqref{eq:prices},
\[
   \sum_e\ell_e|h'_e|\leq 1.1 \frac{\mu U}{\kappa}\leq \frac{1.1 q}{200},
   \quad
   g^\top h'\geq \frac{\mu \tilde g^{\top}h}{\kappa}-\frac{q}{100}\cdot \frac{\mu U}{\kappa}\geq \left(2-\frac{1}{100}\right)q\cdot \frac{\mu U}{\kappa}\geq \frac{1.99 q^2}{400},
\]
and \Cref{lem:contlog} gives
\[
\Psi(f+h')-\Psi(f)\geq \frac{1.99 q^2}{400} -\left(\frac{1.1 q}{200}\right)^2\geq \frac{q^2}{2000}.
\]

\emph{A failed step.}
Suppose that there exists a circulation $h$ in the network satisfying $g^\top h\geq \frac{1}{2}\sum_e\ell_e|h_e|>0$. A sign-consistent decomposition yields a simple cycle $C$ with the same property. By \eqref{eq:prices}, its lift to $K$ has gradient at least $(0.45-q/100)\sum_{e\in C}\tilde \ell_e$ and length at most $(1+8N/N^{2})\sum_{e\in C}\tilde \ell_e$. It follows that $\rho\geq (0.45-q/100)/(1+8N/N^{2})>1/3$. The query therefore returns a list whose projected circulation $\tilde h$ and traversal length $\tilde U$ satisfy $\tilde g^{\top}\tilde h/\tilde U\geq \rho/\gamma>1/(3\gamma)>2q$, which is accepted. Hence no such $h$ exists when a step fails.

\emph{Refreshes and running time.}
The bound in Item~\ref{item:approx} of \Cref{lem:logstep} follows from~\eqref{eq:stale}, as $\ell_e(\hat f_e)\leq \bar\ell_e$. Sending $\mu$ units once over $e$ incurs a scaled flow
change of $\mu \bar\ell_e$. Thus, each successful step incurs a total
scaled flow change of at most $\mu U/\kappa\leq q/200$. A refresh of $e$ that is triggered neither by the insertion nor by an update of $e$ happens only when $e$ is queued, which requires a scaled flow change of at least $\theta$ on $e$ since its previous refresh. Therefore, $P$ successful steps cause at most $Pq/(200 \theta)=5(\gamma+1)P$ such refreshes. The same accounting also bounds the number of detections of copies. A flow query or a refresh accesses $O(\gamma)$ stored values, and each refresh causes $O(1)$ updates to the data structure of \Cref{lem:cycles}.

Since the derivatives at $\epsilon$-grid values are rationals, we can compute
$\ell_e$ and $g_e$ exactly. After every $N$ operations we rebuild the structure by reading all current flow values, reconstructing $K$ and the data structure of \Cref{lem:cycles} using the current $\tilde\ell_e$ and $\tilde g_e$, and setting $\zeta_e=f_e-\hat f_e$, as if all copies are removed. This preserves \eqref{eq:stale} and refreshes only edges that are queued, so the count above holds. The rebuild also
clears the dynamic trees. Therefore, all flow values and flow counters are integral multiples of $\epsilon$ with magnitude at most $\poly(N)$. All other numerical quantities maintained outside the data structure of \Cref{lem:cycles} can be represented as rationals with polynomially bounded numerators and denominators. Thus, all these quantities can be represented using $O(\log N)$ bits, and all arithmetic operations and comparisons can be performed exactly in $\tilde O(1)$ time.

By \Cref{lem:cycles}, initialization and a rebuild take $N^{1+o(1)}$ time, and the remaining work takes amortized $N^{o(1)}$ per operation, per refresh and per detection. Combining these bounds yields $N^{o(1)}$ amortized time per operation.
\end{proofof}

\section{AI Disclosure}
During the preparation of this work, the authors used OpenAI's ChatGPT (GPT-6 Astra through GPT-6.3 Astra) and Anthropic's
Claude Fable 5.2 to better understand parts of the OpenAI manuscript, to edit our exposition for clarity, and to check the text for consistency. The authors reviewed and revised all resulting text, verified all mathematical content, and take full responsibility for the contents of this paper.

\newpage
\appendix
\section{Freeability and Cuts: Proof of Claim~\ref{clm:flow-cuts}}\label{app:hall-surplus}

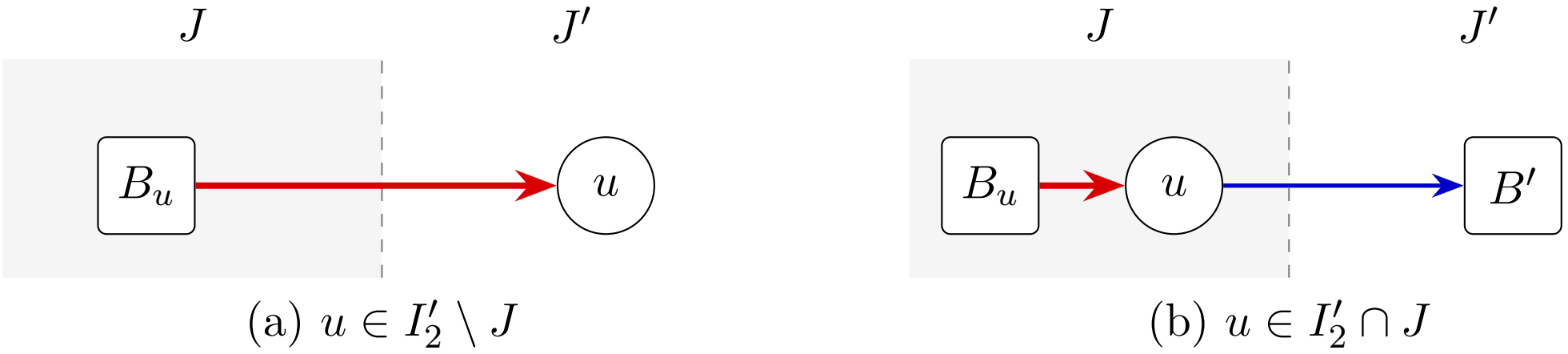
\begin{figure}[htbp]
\centering
\begin{tikzpicture}[x=.95cm,y=.95cm,>=Stealth,
  bin/.style={draw,rectangle,rounded corners=2pt,minimum size=8mm,fill=white},
  item/.style={draw,circle,minimum size=8mm,fill=white},
  matching/.style={->,red!85!black,line width=1.5pt},
  nonmatching/.style={->,blue!80!black,line width=1pt}]
\begin{scope}
  \fill[black!4] (0,-.8) rectangle (3.3,1.1);
  \draw[dashed,gray] (3.3,-.8)--(3.3,1.1);
  \node at (1.65,1.4) {$J$};
  \node at (4.95,1.4) {$J'$};
  \node[bin] (b1) at (1.25,0) {$B_u$};
  \node[item] (u1) at (5.25,0) {$u$};
  \draw[matching] (b1)--(u1);
  \node at (3.3,-1.2) {(a) $u\in I'_2\setminus J$};
\end{scope}
\begin{scope}[xshift=7.5cm]
  \fill[black!4] (0,-.8) rectangle (3.3,1.1);
  \draw[dashed,gray] (3.3,-.8)--(3.3,1.1);
  \node at (1.65,1.4) {$J$};
  \node at (4.95,1.4) {$J'$};
  \node[bin] (b2) at (.7,0) {$B_u$};
  \node[item] (u2) at (2.3,0) {$u$};
  \node[bin] (b3) at (5.25,0) {$B'$};
  \draw[matching] (b2)--(u2);
  \draw[nonmatching] (u2)--(b3);
  \node at (3.3,-1.2) {(b) $u\in I'_2\cap J$};
\end{scope}
\end{tikzpicture}
\caption{Each item $u\in I'_2$ contributes an edge to $E_N(J,J')$.
In (a), its matching edge crosses the cut. In (b), $u\notin\items(X)$,
so it has a non-matching edge to a bin $B'\notin X$; this edge crosses the cut.
Red edges are matching edges and blue edges are non-matching edges.
Distinct items contribute distinct edges.}
\label{fig:hall-cut-charging}
\end{figure}

\paragraph{First assertion.}
	 Consider a non-empty
	collection $X\subseteq \bset$ of bins, and a cut $(J,J')$ in $N$ with $t\in J'$ and $\bset\cap J= X$. 
	Let $I'$ be the collection of all items that are matched to the bins of $X$ by $M_H$; notice that $\aset(X)\subseteq I'$ and $|I'|=|X|-|X\cap F|$. We partition $I'$ into two subsets: $I'_1=\aset(X)\cap J$ and $I'_2=I'\setminus I'_1$. We claim that $|E_N(J,J')|\geq |I'_2|$. Indeed, consider an item $u\in I'_2$, and let $B=B_u\in X$ be the bin to which it is matched.  If $u\not\in J$, then edge $(B,u)\in E_N(J,J')$. Otherwise, $u\in J\setminus\aset(X)$, but then $u$ has an edge connecting it to some bin that lies outside of $X$ and hence outside $J$, and that edge contributes to $E_N(J,J')$. Therefore, every item of $I'_2$ contributes a distinct edge to $E_N(J,J')$ (see Figure~\ref{fig:hall-cut-charging}). In addition, every free bin in $X$ contributes an edge connecting its corresponding vertex to $t$. Therefore:
\[\begin{split} 
|E_N(J,J')|&\geq |I'_2|+|X\cap F|\\
&=|I'|-|I'_1|+|X\cap F|\\
&=|X|-|\items(X)\cap J|\\
&\geq h(X). \end{split}\] 

(We have used the fact that  $|I'|=|X|-|X\cap F|$ and $I'_1=\aset(X)\cap J$).

Consider now the cut $(J,J')$ where $J=X\cup \aset(X)$ and $J'=V(N)\setminus J$. Every item in $\aset(X)$ is matched to a bin in $X$. Exactly $|X|-|\aset(X)|$ bins in $X$ are either free or matched to items outside $J$. Each contributes one outgoing edge: to $t$ if it is free, and to its matched item otherwise. These are all the edges in $E_N(J,J')$, so $|E_N(J,J')|=h(X)$.

\paragraph{Freeability and matchings.}
We show that the bins of a collection $Z\subseteq\bset$ are simultaneously freeable if and only if there is a matching in $H$ that covers all items of $I$ and leaves every bin of $Z$ free. In particular, this property does not depend on the choice of the matching $M_H$.

If the bins of $Z$ are simultaneously freeable, then, as observed in \Cref{sec: actions}, modifying $M_H$ along the corresponding paths gives such a matching. Conversely, let $M'$ be a matching in $H$ that covers all items and leaves every bin of $Z$ free. Every item is incident to either zero or two edges of the symmetric difference of $M_H$ and $M'$, so every connected component of this symmetric difference is a cycle, or a path whose two endpoints are bins. Consider a bin $B\in Z\setminus F$. Since $B$ is matched by $M_H$ and free in $M'$, it is an endpoint of such a path, whose edges alternate between $M_H$ and $M'$, starting with an edge of $M_H$. The path has an even number of edges, so its last edge lies in $M'$, and its other endpoint is a bin $\hat B$ that is matched by $M'$ and free in $M_H$; in particular, $\hat B\in F\setminus Z$. From the definition of $N$, the path is directed from $B$ to $\hat B$ in $N$, and appending the edge $(\hat B,t)$ gives a directed path connecting $B$ to $t$. For every bin of $Z\cap F$, we use its edge to $t$. The resulting paths are vertex-disjoint except for $t$: the paths of distinct bins of $Z\setminus F$ are distinct connected components of the symmetric difference, and a bin of $Z\cap F$ is free in both matchings, so it lies on none of them.

\paragraph{Second assertion.}
Assume first that Invariant \ref{inv: hall} does not hold. Then there is a non-empty subset $X$ of bins with $h(X)=0$, so $|X|=|\aset(X)|$. Since all vertices of $\aset(X)$ are matched to bins of $X$, every bin in $X$ must be matched. But then the cut $(J,J')$ in $N$ with $J=X\cup \aset(X)$ has $t\in J'$ and $|E_N(J,J')|=0$. Therefore, no bin $B\in X$ can reach $t$ in $N$, and $B$ is not freeable. 

Alternatively, if some bin $B\in \bset$ is not freeable, then no path connects $B$ to $t$ in $N$. We let $J$ be the set of all vertices of $N$ reachable from $B$, $X=\bset\cap J$ and $J'=V(N)\setminus J$. Then cut $(J,J')$ has capacity $0$, so it must be a minimum cut with $X=\bset\cap J$ and $t\in J'$. From the first assertion, $h(X)=0$ must hold.

\paragraph{Third assertion.}
Assume that Invariant~\ref{inv: hall} holds, let $X\subseteq \bset$ be a non-empty subset of bins, and let $(J,J')$ be a cut in $N$ with $t\in J'$ and $X=J\cap \bset$ such that $|E_N(J,J')|=1$ and $|J|$ is minimized among all such cuts. By combining the first assertion with Invariant  \ref{inv: hall}, we get that $|E_N(J,J')|\geq h(X)\geq 1$ holds, so $h(X)=1$ must hold. Moreover, from the proof of the first assertion:
\[
1=|E_N(J,J')|\geq |X|-|\items(X)\cap J|
=h(X)+|\items(X)\setminus J|=1+|\items(X)\setminus J|.
\]

We conclude that $\items(X)\subseteq J$ must hold. Therefore, if we denote by $J_0=X\cup\items(X)$, then $J_0\subseteq J$.
By the first assertion, the cut $(J_0,V(N)\setminus J_0)$ also has capacity $1$, so from minimality of $|J|$, it must be the case that $J=J_0$.

\section{Implementing the Forest Family Data Structure: Proof of Lemma \ref{lem: forest data structure}}\label{subsec:ledger-top-trees}

In this section we prove \Cref{lem: forest data structure}. We use the top trees of Alstrup, Holm, de Lichtenberg and Thorup~\cite{alstrup2005top}.

\paragraph{Top trees.}
Let $T$ be a tree that contains at least one edge, and let $\partial T$ be a set of at most two vertices of $T$, that we call the \emph{external boundary vertices} of $T$. Consider a connected subgraph $C$ of $T$ that contains at least one edge. A vertex $v\in V(C)$ is a \emph{boundary vertex} of $C$ if $v\in\partial T$, or $v$ is incident to an edge of $T$ that does not lie in $C$. If $C$ has at most two boundary vertices, then we say that it is a \emph{cluster}; if it has exactly two boundary vertices, then the path connecting them in $T$ is the \emph{cluster path} of $C$. A \emph{top tree} of $T$ is a rooted binary tree, whose nodes are clusters of $T$, with the following properties: the root is the cluster $T$, that we call the \emph{root cluster}; the leaves are the clusters that consist of a single edge of $T$, with one leaf for every edge of $T$; and, if $C'$ and $C''$ are the two children of a cluster $C$, then $C'$ and $C''$ share exactly one vertex, and $C=C'\cup C''$.

Consider now a forest $F$ that undergoes \emph{link} operations, that insert an edge connecting two different trees of $F$, and \emph{cut} operations, that delete an edge from $F$. The algorithm of~\cite{alstrup2005top} maintains a top tree of every tree of $F$ that contains at least one edge. It also supports an \emph{expose} operation: given one or two vertices that lie in the same tree $T$ of $F$, it makes them the external boundary vertices of $T$, and returns the root cluster of the resulting top tree of $T$. In particular, if two vertices $u$ and $v$ are exposed, then the cluster path of the returned root cluster is the path connecting $u$ to $v$ in $T$.

The algorithm only modifies the top trees via the following four \emph{cluster operations}. A \emph{create} operation creates a top tree that consists of a single cluster, containing a single edge, and a \emph{destroy} operation deletes such a top tree. A \emph{join} operation is applied to two clusters that are the roots of their top trees and share exactly one vertex; it creates a new cluster, the union of the two clusters, that becomes their parent. A \emph{split} operation deletes the root cluster of a top tree, so that each of its two children becomes the root of its own top tree. A cluster is never changed between the time when it is created and the time when it is deleted; in particular, its boundary vertices remain the same.

\begin{theorem}[Theorem 2.1 in \cite{alstrup2005top}]\label{thm: top trees}
There is an algorithm that maintains, for a dynamic forest, top trees of height $O(\log n)$, where every link, cut and expose operation is implemented via a sequence of $O(1)$ create and destroy operations and $O(\log n)$ join and split operations; here, $n$ is an upper bound on the number of vertices of the trees that participate in the operation. This sequence of cluster operations is computed in worst-case time $O(\log n)$, and the space used by the top trees is linear in the size of the forest.\footnote{The statement of Theorem 2.1 in~\cite{alstrup2005top} does not say explicitly that the time bound is worst-case; this follows from its proof via topology trees~\cite{Fre97} (see Sections 6.2, 6.3 and 7 of~\cite{alstrup2005top}).}
\end{theorem}

\begin{proofof}{\Cref{lem: forest data structure}}
We fix an index $1\leq i\leq L$ and maintain top trees of $\fset_i$, and separately, of $\hat\fset_i$. We first describe how to support all operations except for the last two, in which we copy forests.

\paragraph{Vertices and edges.}
We maintain dictionaries of the vertices and the edges of $\fset_i$, keyed by their unique identifiers. We store the endpoints of every edge, and, for every vertex $v\in V(\fset_i)$, its degrees in both forests and a pointer to a tree $\tau(v)$ of its incident edges in $\fset_i$, keyed by their identifiers.  We implement all dictionaries and all trees $\tau(v)$ by balanced binary search trees, so membership tests and updates take $O(\log n)$ time. All edges of $\fset_i$ incident to a given vertex $v$ can be reported by traversing $\tau(v)$, in time $O(1)$ per reported edge.

\paragraph{Path operations.}
We adapt the algorithms for path queries and updates from Theorems 2.2 and 2.3 of~\cite{alstrup2005top}. For every cluster $C$ of a top tree of $\fset_i$ with two boundary vertices, we direct its cluster path $P(C)$ arbitrarily and store its first and last vertices and edges. The \emph{first class} of $C$ consists of the edges the directed path $P(C)$ traverses from an item to a bin, and the \emph{second class}  consists of the edges that it traverses from a bin to an item. The advantage of this definition is that concatenating directed paths preserves the class of every edge, while reversing a path simply interchanges its two classes.

With every leaf cluster that consists of a single edge $e$, we store a number that we call the \emph{stored cost} of $e$. When an edge $e$ is inserted into $\fset_i$, we record its cost in the dictionary of edges. Whenever a leaf that consists of $e$ is created, the stored cost of $e$ is read from this record, and whenever the leaf is destroyed, the stored cost of $e$ is written back to the record. For each class of a non-leaf cluster, we maintain a \emph{pending addition}.

For every $e\in E(C)$, the cost of $e$ in $C$ is its stored cost plus the pending additions for all classes containing $e$ in the subtree rooted at $C$. We maintain that the cost of $e$ in the root cluster is $c_i(e)$ at all times. For each class of $C$, we store its minimum cost, computed using the cost in $C$, together with an edge attaining it. If the class contains no edges, then its minimum cost is $+\infty$.

To add a given amount to all edges of a nonempty class, we add it to both the minimum cost and the pending addition of the class. The same edge still attains the minimum. At a leaf we simply add the amount to the stored cost, which itself serves as the minimum.

Consider a join creating a cluster $C$ with two boundary vertices. We say that a child cluster of $C$ is a \emph{path child} of $C$ if it shares at least one edge with $P(C)$. It is easy to verify that every path child of $C$ has two boundary vertices, and that $P(C)$ is the concatenation of the cluster paths of the path children of $C$ (see also Section 2.3 of~\cite{alstrup2005top}). Orienting these paths consistently with $P(C)$ determines the first and last edges of $P(C)$ and the correspondence between the classes of $C$ and those of its path children. For each class of $C$, we take the minimum of the corresponding minima of its path children and retain an edge attaining it, if one exists. We initialize both pending additions of $C$ to zero.

When splitting a cluster $C$ with two boundary vertices, we pass the pending addition of each class to the corresponding nonempty classes of its path children, updating the stored costs directly at leaves. Since every edge of $P(C)$ lies in exactly one path child, this preserves its cost and leaves all edges outside $P(C)$ unaffected.

Given an item $u$ and a bin $B$ in the same tree, we expose them and read the root cluster path $P$ in the direction from $u$ to $B$. The first and second classes are the odd and even edges of $P$, respectively. We return the minimum cost of the second class and an edge attaining it, or report that the class is empty. We then apply the prescribed addition to each nonempty class as described above. To read or change the cost of a given edge $e\in E(\fset_i)$, we expose its two endpoints so that the root cluster path consists of $e$ alone. We can then read $c_i(e)$ and change it to $c'$ by adding $c'-c_i(e)$.

\paragraph{Roots and parent-edges.}
Every cluster contains an edge and hence a bin. In both forests $\fset_i$ and $\hat \fset_i$, we store with each cluster the smallest identifier of a bin it contains. When a cluster is created by a join operation, this is the smaller of the two identifiers stored with its children. We denote by $\operatorname{id}(T)$ the identifier stored with the root cluster of the top tree of $T$, that is, the smallest identifier of a bin of $T$. Given a vertex $v\in V(T)$, the root cluster of the top tree of $T$, and hence $\operatorname{id}(T)$, can be computed in time $O(\log n)$ (see Section 2.4 of~\cite{alstrup2005top}). Thus we can test connectivity by comparing these tree identifiers. An isolated vertex has no top tree and is connected only to itself.

For $\fset_i$, we maintain a \emph{dictionary of roots} storing the root $r(T)$ of each tree $T$ that contains at least one edge, using $\operatorname{id}(T)$ as the key. To re-root $T$ at a bin $B$, we replace its root in the dictionary with $B$. Given a vertex $v$ in a nontrivial tree $T$, we look up $r(T)$ and, if $v\neq r(T)$, expose $v$ and $r(T)$. The parent-edge of $v$ is the first edge of the resulting root cluster path read in the direction from $v$ to $r(T)$.

Upon a link or a cut operation, we replace the dictionary entries of the affected trees with those of the resulting trees that contain at least one edge. When inserting an edge $(u,B)$, we retain the root of the tree that contained $B$. When deleting an edge of $T$, let $T'$ and $T''$ be the two resulting trees, with $T'$ containing $r(T)$. We use the above connectivity test to determine which endpoint of the deleted edge belongs to $T'$. The tree $T'$ retains the root $r(T)$, while $T''$, if it contains at least one edge, is rooted at the bin with identifier $\operatorname{id}(T'')$.

\paragraph{The forest $\hat\fset_i$.}
In $\hat\fset_i$, the connectivity test for two bins also gives their common root if they are connected, since it is the bin of smallest identifier in their tree. Recall that $\hat\fset_i$ is obtained from $\fset_i$ by deleting the edges that are incident to items whose degree in $\fset_i$ is $3$. We insert and delete isolated vertices in both forests. When inserting or deleting an edge $(u,B)$, the only item whose degree changes is $u$. If the degree of $u$ is different from $3$ both before and after the update, we perform the same update in $\hat \fset_i$. Otherwise, we inspect the $O(1)$ edges incident to $u$ before or after the update and perform the necessary links or cuts.

Each operation described so far uses $O(1)$ dictionary operations and $O(1)$ links, cuts and exposes. The additional work is $O(1)$ per join or split and $O(\log n)$ per create or destroy. By \Cref{thm: top trees}, this gives $O(\log n)$ worst-case time per operation, plus $O(1)$ per reported edge.

\paragraph{Copies of forests.}
We use the standard \emph{path-copying} technique (see, e.g.,~\cite{driscoll1989persistent}) for the dictionaries and the trees $\tau(v)$.  An update copies the nodes it modifies and their ancestors, sharing the unchanged subtrees. The update time remains $O(\log n)$, and the old root continues to represent the old tree.

The technique cannot be applied directly to the top trees, since their clusters store pointers to their parents. We therefore store the words of memory used by the top trees of $\fset_i$ and $\hat \fset_i$, including the cluster information, in a balanced binary search tree $\tau_i^*$, keyed by address. We read a word by
looking up its address in $\tau_i^*$ and write it by updating $\tau_i^*$ via path copying. We assign fresh addresses from a common counter and delete the entries of freed words. By \Cref{thm: top trees}, $\tau_i^*$ has $O(n)$ entries, so each access takes $O(\log n)$ worst-case time. The vertex and edge dictionaries store the addresses of the corresponding vertices and edges in the top trees. All such addresses, including the parent pointers within the top trees, are interpreted in the current copy of $\tau_i^*$. Therefore, every operation, including a query that modifies the top trees by exposing vertices, only affects the forest on which it is performed.

For every $1\leq i\leq L$, we store pointers to the roots of $\tau_i^*$ and of the dictionaries of vertices, edges and roots. The pointers determine both forests $\fset_i$ and $\hat \fset_i$ and all data structures described above. Saving a copy of $\fset_i$, or replacing $\fset_i$ by a copy of $\fset_j$ or by a saved copy, takes $O(1)$ time by copying these pointers. Every copy can be updated and copied again independently. We retain all search tree nodes, so the total space is bounded by the initialization time plus the total running time of the operations.

Initially all pointers are null, so initialization takes $O(L)$ time. Every operation takes $O(\log^2 n) = \tilde O(1)$ worst-case time, plus $O(1)$ per reported edge since we traverse $\tau(v)$ directly.

\end{proofof}

\bibliographystyle{alpha}
\bibliography{refs}

\end{document}